\documentclass[12pt,a4paper,final]{iopart}

\usepackage{graphicx}
\pdfoutput=1
\usepackage{amsfonts,amsmath,amsthm,amssymb,amsopn}
\usepackage{mathtools,bm,mathrsfs}
\usepackage{dsfont}
\usepackage{booktabs,array,enumitem,needspace,float}
\usepackage{cite}
\usepackage[dvipsnames]{xcolor}
\usepackage{tikz}
\usepackage[section]{placeins}
\usetikzlibrary{arrows.meta,positioning}
\definecolor{darkblue}{rgb}{0.,0.,0.5}
\definecolor{darkred}{rgb}{0.6,0.,0.}
\definecolor{darkgreen}{rgb}{0.,0.8,0.}
\definecolor{darkpink}{rgb}{1,0.08,0.5}
\usepackage[breaklinks=true,colorlinks=true,linkcolor=darkblue,urlcolor=magenta,citecolor=magenta]{hyperref}
\numberwithin{equation}{section}
\usepackage{cleveref}
\eqnobysec
\let\originaliopthebibliography\thebibliography
\renewcommand{\thebibliography}[1]{\section*{References}\originaliopthebibliography{#1}}

\usepackage{etoolbox}

\makeatletter
\newcommand{\AppendixTOCFormat}{%
  \patchcmd{\l@section}
    {\setlength\@tempdima{1.5em}}
    {\setlength\@tempdima{7em}}{}{}%
  \renewcommand{\l@subsection}
    {\@dottedtocline{2}{1.5em}{8em}}%
  \renewcommand{\l@subsubsection}
    {\@dottedtocline{3}{3em}{9em}}%
}
\makeatother

\newcommand{\id}{\mathds{1}}
\renewcommand{\tr}{\operatorname{Tr}}
\newcommand{\ket}[1]{\lvert #1\rangle}
\newcommand{\bra}[1]{\langle #1\rvert}
\newcommand{\dd}{\mathrm d}
\newcommand{\ii}{\mathrm i}
\newcommand{\supp}{\operatorname{supp}}

\newcommand{\op}[1]{{#1}}
\newcommand{\din}{d_{\mathrm{in}}}
\newcommand{\dout}{d_{\mathrm{out}}}

\definecolor{tnKet}{HTML}{DB745D}
\definecolor{tnBra}{HTML}{8E8BC3}
\definecolor{tnFold}{HTML}{3A9188}
\definecolor{tnWire}{HTML}{30343B}
\definecolor{tnSoft}{HTML}{EEF0F3}
\tikzset{
 tn wire/.style={draw=tnWire,line width=0.65pt},
 tn pair/.style={draw=tnWire,double=white,double distance=1.15pt,line width=0.55pt},
 tn tensor/.style={draw=tnWire,line width=0.65pt,rounded corners=1pt,
   minimum width=0.85cm,minimum height=0.64cm,inner sep=3pt},
 tn ket/.style={tn tensor,fill=tnKet!32},
 tn bra/.style={tn tensor,fill=tnBra!32},
 tn folded/.style={tn tensor,fill=tnFold!24},
 tn influence/.style={tn tensor,fill=tnSoft},
 tn boundary/.style={draw=tnWire,line width=0.65pt,fill=white,circle,
   minimum size=0.20cm,inner sep=0pt},
 tn label/.style={font=\small},
 tn small/.style={font=\footnotesize},
 tn panel/.style={font=\small\bfseries,anchor=west},
 tn guide/.style={draw=tnWire!45,line width=0.5pt,dashed},
 tn arrow/.style={draw=tnWire!70,line width=0.65pt,-{Stealth[length=1.7mm]}},
 tn link arrow/.style={draw=tnWire!85,line width=0.65pt,-{Stealth[length=1.25mm,width=1.0mm]}}
}

\newcommand{\tnRight}[2]{\draw[tn link arrow] ({#1-0.12},#2)--({#1+0.12},#2);}
\newcommand{\tnLeft}[2]{\draw[tn link arrow] ({#1+0.12},#2)--({#1-0.12},#2);}
\newcommand{\tnUp}[2]{\draw[tn link arrow] (#1,{#2-0.10})--(#1,{#2+0.10});}
\newcommand{\tnDown}[2]{\draw[tn link arrow] (#1,{#2+0.10})--(#1,{#2-0.10});}

\begin{document}
\title{Edge Fluctuations in Quantum Spin Chains}
\author{\v{Z}iga Krajnik}

\address{Faculty of Mathematics and Physics, University of Ljubljana, Jadranska 19, SI-1000 Ljubljana, Slovenia}

\begin{abstract}
We study edge fluctuations in the free expansion of a Bernoulli reservoir with particle density $0\leq\nu\leq1$ into the vacuum of the XXZ spin chain. We construct extended annihilation operators that reduce to Jordan--Wigner fermions in the free-fermion limit and retain one-particle dynamics in the presence of interactions. An inclusion--exclusion decomposition of edge counting probabilities in terms of these operators yields contour-integral formulas for the time-dependent decomposition coefficients. Exploiting the underlying integrable structure,
we express the static reservoir correlations in terms of a filling-dependent generalization of the Gaudin--Izergin--Korepin determinant. Asymptotic analysis of the resulting representation reveals two qualitatively distinct fluctuation regimes.
For partially filled reservoirs ($0<\nu<1$), typical edge fluctuations occur on the $t^{1/3}$ scale and are governed by a thinned Airy point process. Remarkably, the thinning parameter changes discontinuously from the mean $\nu$ of the initial Bernoulli occupations at the free-fermion point ($\Delta=0$) to their variance $\nu(1-\nu)$ for any fixed nonzero anisotropy. We resolve the crossover between the free and interacting thinning regimes on the time scale $t\sim\Delta^{-6}$ in terms of a weighted Airy kernel.
For the pure domain wall ($\nu=1$), interactions render the $t^{1/3}$ edge asymptotically empty. We derive a hierarchy of rare-particle fluctuations, whereby the probability of finding at least $n$ particles in this region decays as $t^{-n^2/3}$ with anisotropy-independent scaling functions. The rightmost particle instead exhibits ballistic-scale fluctuations, for which we obtain a Fredholm determinant representation on an outer interval of ballistic rays.
Our analytic edge predictions are corroborated by tensor-network simulations.
\end{abstract}

\maketitle
\pagestyle{empty}
\tableofcontents
\pagestyle{headings}
\flushbottom
\clearpage

\section{Introduction}
\label{sec:intro}

One of the most remarkable features of statistical
mechanics is the emergence of universality in the
fluctuations of macroscopic observables.
The paradigmatic example is the central limit theorem,
which establishes the emergence of Gaussian fluctuations
from the summation of independent random variables
under rather general conditions.
While Gaussian statistics persist under sufficiently
weak correlations, collective phenomena can give rise
to entirely different universal fluctuation laws.
A celebrated example is provided by the Tracy--Widom
distributions, governing extreme eigenvalue statistics
in random matrix theory \cite{TracyWidom1994} and
emerging in interacting particle systems and stochastic
interface growth in the Kardar--Parisi--Zhang (KPZ)
universality class
\cite{KardarParisiZhang1986,Johansson2000,
TracyWidomASEP2009}.
Universality thus extends beyond scaling exponents
to entire probability distributions.

A rich variety of fluctuations at propagating fronts in classical stochastic
particle systems.
Exact representations of particle and current
statistics have been obtained in exclusion processes
\cite{TracyWidomASEP2008,TracyWidomASEP2009,
TracyWidomBernoulli2009,DerridaGerschenfeld2009a,
DerridaGerschenfeld2009b,ImamuraMallickSasamoto2017},
and various fluctuation laws and crossovers have
been established in the asymmetric simple exclusion
process (ASEP) and related vertex models
\cite{CorwinQuastel2013,BorodinCorwinGorin2016,
Aggarwal2018,AggarwalBorodin2019,Dimitrov2020,
GorinLiechty2025}.
Related studies of extremal statistics include
branching random walks
\cite{BrunetDerrida2009,BrunetDerrida2011}
and diffusing particles \cite{LeDoussal2024}.
Algebraic approaches have also yielded exact
steady-state and current statistics in open
exclusion processes
\cite{DerridaEvansHakimPasquier1993,
LazarescuPasquier2014}.

The natural quantum counterpart
is provided by the free expansion of a many-body system
into vacuum, extensively studied in quantum spin
chains in the context of transport
\cite{AntalRaczRakosSchutz1999,
BertiniColluraDeNardisFagotti2016,
CastroAlvaredoDoyonYoshimura2016,
ColluraDeLucaViti2018,
MisguichPavloffPasquier2019}.
While generalized hydrodynamics describes the
emerging macroscopic profiles in integrable systems,
the statistics of the fastest particles probe
the dynamics beyond the Euler scale.
For the noninteracting XX chain, the propagating
front broadens on the subdiffusive scale $t^{1/3}$
\cite{HunyadiRaczSasvari2004,Fagotti2017}.
Its counting statistics are governed by the Airy
kernel and, for the pure domain wall, the position
of the rightmost particle follows the GUE
Tracy--Widom distribution \cite{EislerRacz2013}.
Whether these fluctuation statistics persist in
the presence of interactions remains a considerably
less understood problem.

Exact quantum counting statistics have been obtained
for noninteracting fermions and spin chains, notably
through determinantal representations
\cite{AbanovIvanov2009,AbanovIvanovQian2011,IvanovAbanov2013}.
More recently, attention has turned to dynamical fluctuations
of transport in one-dimensional many-body systems.
Following early indications of anomalous current statistics
in the easy-axis XXZ chain \cite{Znidaric2014},
non-Gaussian fluctuations have been identified in charged
single-file systems
\cite{KrajnikSingleFile2022,KrajnikSingleFile2024}
and various classical and quantum many-body systems
\cite{KrajnikMagnet2022,KrajnikMagnet2024,
KormosVorosZarand2022,KrajnikStochastic2025,
GopalakrishnanMorningstar2024,Valli2025}.
The characteristic distribution of the charged
single-file class has recently been derived
hydrodynamically in the easy-axis XXZ chain
\cite{YoshimuraXXZ2026} and microscopically in
related quantum models
\cite{FujimotoCurrent2026,Ishiyama2026}.
Motivated by anomalous hydrodynamic fluctuations
\cite{YoshimuraKrajnik2025,GopalakrishnanDirac2024,
McCulloch2025,YoshimuraKrajnik2026,
MollerNagyKormosTakacs2025,NagyKormosTakacs2026},
convective diffusion \cite{KrajnikConvective2026}
provides a mechanism for the coexistence of universal
non-Gaussian current fluctuations and Gaussian
relaxation of hydrodynamic modes.

Another illustration of the limitations of
universality classifications based on two-point
functions is given by superdiffusive spin
transport in isotropic integrable magnets.
Following the observation of superdiffusion in
the Heisenberg chain \cite{Ljubotina2017},
numerical investigations revealed KPZ scaling
in dynamical correlations of quantum
\cite{LjubotinaKPZ2019,Weiner2020,DupontMoore2020}
and classical
\cite{Das2019,KrajnikProsen2020,KrajnikMatrix2020}
integrable magnets, with profiles consistent
with the Pr\"ahofer--Spohn function
\cite{PrahoferSpohn2004}, and related phenomena
in other quantum systems
\cite{MocaHubbard2023,MocaFamilyVicsek2026}.
Despite the agreement of two-point quantities
with KPZ predictions \cite{Takeuchi2025},
higher-order fluctuations reveal departures from
KPZ statistics
\cite{KrajnikMagnet2022,KrajnikMagnet2024,
Rosenberg2024,Valli2025}. Evidence for superdiffusive scaling has also been obtained experimentally in magnetic materials \cite{Scheie2021}, quantum gases \cite{Wei2022}, and digital quantum simulations \cite{Keenan2023,Rosenberg2024,Lee2026}.

At the edge of an expanding quantum gas the particle density vanishes and one might therefore
expect interactions to become irrelevant, as occurs
at edges of certain interacting quantum
systems \cite{Stephan2019}.
However, studies of the XXZ
chain revealed cubic broadening of the fastest
front accompanied by a suppression of its particle
density for the pure domain wall
\cite{BK2019,Stephan2019}.
Exact representations of domain-wall observables
were subsequently obtained using integrability
\cite{Stephan2022,STW2022}, leaving the asymptotic
edge counting statistics unresolved.
Recently, the GUE Tracy--Widom distribution was
derived exactly in the folded XXZ model with an
alternating domain-wall initial state
\cite{FujimotoSasamoto2026}.

In the present work we derive the edge counting
statistics in the spin-$1/2$ XXZ chain starting from
a Bernoulli reservoir with particle density $\nu$
expanding into vacuum.
We find that fluctuations in the vicinity of the ballistic edge are remarkably sensitive to the presence of interactions and filling of the initial state.
At partial filling, the counting statistics are
those of a thinned Airy point process, with
interactions changing the thinning parameter from
$\nu$ to $\nu(1-\nu)$, independently of the interaction strength.
At the domain wall, the cubic edge becomes
asymptotically empty.
The remaining rare particles exhibit an anomalous
hierarchy of fluctuations, while fluctuations of the rightmost particle
instead occur on the ballistic scale.
We also resolve the singular crossover
between the free and interacting counting laws.

Our results follow from a microscopic construction
of extended annihilators with
one-particle time evolution despite interactions.
Their correlations admit an exact
determinant representation, whose analytic structure
provides a common explanation for the different
fluctuation regimes. For simplicity of presentation, we develop our
approach in continuous time. The same techniques
also apply to the integrable brickwork discretization
of the XXZ dynamics \cite{Vanicat2018,Ljubotina2019},
yielding analogous results at finite time step.
We use these results in the numerical tests of
Section~\ref{sec:numericaltests}.

\paragraph{Organization of the manuscript.} We start with a Summary that explains the main motivation of our approach, points out some related ideas in the literature and explains our main results. Towards the end of the Summary we discuss the remarkable universality of asymptotic fluctuations in the presence of interactions and compare our analytical predictions with numerical simulations. 

The summary is followed by the exposition of the core of our approach. We believe Sections~\ref{sec:model}, \ref{sec:evolution} and \ref{sec:static_correlations} contain the main new ideas that lead to the eventual solution. 

The appendices contain some additional technical results, derivations and a comparison with the conjecture of Ref.~\cite{STW2022}.

\subsection{Summary of results}
\label{sec:summary}

We study free expansion in the spin-$1/2$ XXZ chain
\begin{equation}
    H=\sum_{x\in\mathbb Z}
    \left(
        \sigma_x^1\sigma_{x+1}^1
        +\sigma_x^2\sigma_{x+1}^2
        +\Delta\sigma_x^3\sigma_{x+1}^3
    \right),
    \label{eq:H_def}
\end{equation}
where $\Delta \in \mathbb{R}$ is the anisotropy.  In Section~\ref{sec:model} we introduce a family
of bipartite initial states $\rho_\nu$, consisting
of an uncorrelated Bernoulli reservoir with
spin-up density $0<\nu\leq1$ to the left of the
origin and vacuum to its right.
The endpoint $\nu=1$ corresponds to the pure
domain wall, while at $\Delta=0$ the model
reduces to free fermions.\\
We are interested in the statistics of the
fastest propagating particles, particularly
in the vicinity of the ballistic ray $x=4t$.
Denoting the local occupation operator by
$n_x=\ket{\uparrow}_x\bra{\uparrow}_x$ and the
number of particles at or to the right of
site $x$ by $N_x=\sum_{y\geq x}n_y$, we
consider the counting probabilities
\begin{equation}
    \mathbb P_n(x,t)
    =
    \left\langle
        \mathds{1}_{\{N_x(t)=n\}}
    \right\rangle_\nu,
    \label{Pn_def}
\end{equation}
where $\langle \bullet \rangle_\nu=\tr(\rho_\nu \bullet)$,
and their counting generating function
\begin{equation}
    \mathcal Z_\nu(\zeta|x,t)
    =
    \langle\zeta^{N_x(t)}\rangle_\nu
    =
    \sum_{n\geq0}\zeta^n\mathbb P_n(x,t).
\end{equation}
The counting statistics encode the distributions
of the ordered particle positions
$X_1(t)>X_2(t)>\cdots$ through the cumulative
counting probabilities
$\mathcal Q_n(x,t)=\sum_{m\geq n}\mathbb P_m(x,t)
=\Pr\{X_n(t)\geq x\}$.
In particular, the empty-tail probability
$\mathbb P_0(x,t)=\Pr\{X_1(t)<x\}$ gives the
distribution function of the rightmost particle.
The empty-tail probability can thus be viewed as
a dynamical counterpart of the emptiness formation
probabilities studied in equilibrium spin chains
\cite{AbanovKorepin2002,FranchiniAbanov2005}.
This relation has been used in the analysis
of the free-fermion front in \cite{EislerRacz2013},
while exact representations of the empty-tail
probability for the interacting pure domain wall
were obtained in \cite{Stephan2022,STW2022}.\\

\noindent The starting point of our approach, developed
in Section~\ref{sec:countdecomposition}, is to
express the counting probabilities in terms of
particle-removal operations.
Introducing the projector onto the empty right
tail, $\Pi_x=\mathds{1}_{\{N_x=0\}}$, we observe
that the rightmost-particle remover
$r_x=\Pi_x\sigma_x^-$ removes a particle at site $x$
only if it is the rightmost particle.
Crucially, this operation can also be realized
by an extended annihilator $a_x$, provided that
\begin{equation}
    \Pi_x a_x=\Pi_x\sigma_x^-.
    \label{eq:summaryremoval}
\end{equation}
The freedom in choosing $a_x$ allows us to
seek annihilators whose time evolution closes
within their own family, despite the interacting
nature of the Hamiltonian.
By successively removing the rightmost particles
and iterating the resolution of the identity
$\id=\Pi_x+\sum_{y\geq x}a_y^\dagger\Pi_y a_y$,
we obtain the counting decomposition
\begin{equation}
    \mathbb P_n(x,t)
    =
    \sum_{m=0}^{r-1}(-1)^m C_{n,m}(x,t)
    +(-1)^r \mathcal E_{n,r}(x,t),
    \qquad
    0\leq \mathcal E_{n,r}(x,t)\leq C_{n,r}(x,t).
    \label{eq:alternating}
\end{equation}
The positive counting coefficients are given by
\begin{equation}
    C_{n,m}(x,t)
    =
    \sum_{\mathbf x,\mathbf y}
    \left\langle
        A_{\mathbf x,\mathbf y}^\dagger(t)
        A_{\mathbf x,\mathbf y}(t)
    \right\rangle_\nu,
\end{equation}
where
$A_{\mathbf x,\mathbf y}
=a_{y_m}\cdots a_{y_1}a_{x_n}\cdots a_{x_1}$,
and the positions are summed over
$x\leq x_n<\cdots<x_1$ and
$x\leq y_1\leq\cdots\leq y_m$.
The bound on the remainder allows us to
reconstruct the asymptotic counting probabilities
from the asymptotics of the individual coefficients.
For local annihilators, the coefficients reduce
to factorial moments,
$C_{n,m}^{\rm loc}
=\binom{n+m}{n}\langle\binom{N_x(t)}{n+m}\rangle_\nu$,
and \eqref{eq:alternating} recovers the usual
inclusion--exclusion expansion and its associated
Bonferroni inequalities \cite{Feller1968}.
Our decomposition thus constitutes a deformation
of the inclusion--exclusion expansion that
preserves its alternating structure and remainder
bounds, while allowing the coefficients to depend
on the choice of annihilators.

The strategy of introducing nonlocal objects
with a closed time evolution is reminiscent of
stochastic duality in integrable exclusion
processes \cite{Schutz1997,BorodinCorwinSasamoto2014}.
Here the construction is performed at the
level of quantum operators, and the projected
removal property \eqref{eq:summaryremoval}
provides the connection to physical particle
positions.
The decomposition itself does not rely on
integrability. The central challenge is therefore
to construct extended annihilators for which
the correlations entering $C_{n,m}$ can be
evaluated exactly.

\paragraph{\textbf{Extended annihilators and their time evolution.}}
In Section~\ref{sec:evolution} we construct extended
annihilators satisfying the projected removal property
\eqref{eq:summaryremoval} and exhibiting a closed
time evolution. The construction relies on the
algebraic structure of the six-vertex model
underlying the XXZ chain.\\

\noindent In Section~\ref{sec:folded} we introduce the
folded vertex
\begin{equation}
    V_{\alpha\beta;x}(z)
    =
    \frac{
        R_{\alpha x}(\lambda+\eta,\eta)
        R_{\beta x}(\lambda,\eta)
    }{
        \sinh\lambda\,\sinh(\lambda+2\eta)
    },
    \label{eq:summaryfoldedvertex}
\end{equation}
where $R$ is the six-vertex $R$-matrix,
$\Delta=\cosh\eta$ and
$z=\sinh(\lambda+\eta)/\sinh\lambda$.
The two auxiliary spaces are coupled at the
fusion separation $\eta$
\cite{KulishReshetikhinSklyanin1981,
KirillovReshetikhin1987}, resulting in a
triangular structure of the folded vertex
in the triplet--singlet decomposition.
In contrast to the conventional fusion
construction of higher-spin transfer matrices,
we retain both auxiliary sectors and the
conversion between them.
The normalization in \eqref{eq:summaryfoldedvertex}
renders the singlet sector transparent,
while propagation in the active triplet sector
is governed by the triplet propagation matrix $K_x(z)$ that vanishes
at $z=0$.\\

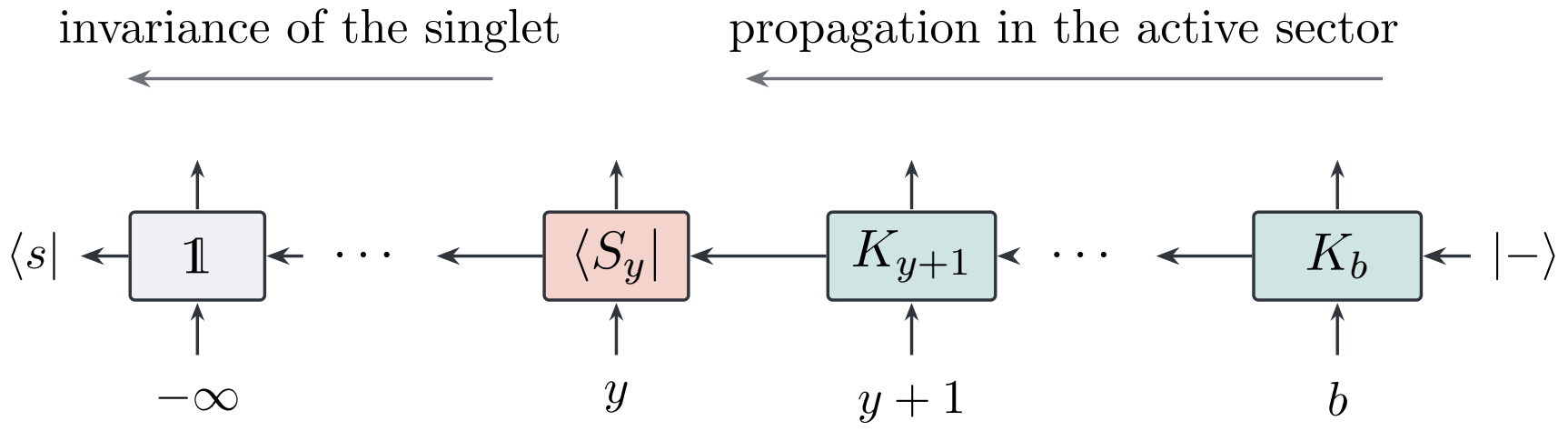
\begin{figure}[htbp]
\centering
\begin{tikzpicture}[x=1cm,y=1cm,font=\small,>=Stealth]
\node[tn influence,minimum width=0.98cm] (identity) at (1.45,0) {$\id$};
\node[tn ket,minimum width=1.05cm] (exit) at (4.50,0) {$\bra{S_y}$};
\node[tn folded,minimum width=1.22cm] (next) at (6.65,0) {$K_{y+1}$};
\node[tn folded,minimum width=1.22cm] (last) at (9.75,0) {$K_{b}$};
\node[tn small,anchor=east] (out) at (0.60,0) {$\bra{s}$};
\node[tn small,anchor=west] (in) at (10.72,0) {$\ket{-}$};
\draw[tn arrow,draw=tnWire] (identity.west) -- (out.east);
\draw[tn arrow,draw=tnWire] (2.22,0) -- (identity.east);
\node at (2.69,0) {$\cdots$};
\draw[tn arrow,draw=tnWire] (exit.west) -- (3.19,0);
\draw[tn arrow,draw=tnWire] (next.west) -- (exit.east);
\draw[tn arrow,draw=tnWire] (7.39,0) -- (next.east);
\node at (7.91,0) {$\cdots$};
\draw[tn arrow,draw=tnWire] (last.west) -- (8.43,0);
\draw[tn arrow,draw=tnWire] (in.west) -- (last.east);
\foreach \coord/\site in {1.45/-\infty,4.50/y,6.65/y+1,9.75/b}{
 \draw[tn wire,-{Stealth[length=1.3mm,width=1.0mm]}] (\coord,0.34)--(\coord,0.70);
 \draw[tn wire,-{Stealth[length=1.3mm,width=1.0mm]}] (\coord,-0.72)--(\coord,-0.34);
 \node[tn small,below] at (\coord,-0.77) {$\site$};
}
\draw[tn arrow] (3.60,1.29) -- (0.94,1.29);
\node[tn small,above] at (2.27,1.34) {invariance of the singlet};
\draw[tn arrow] (10.08,1.29) -- (5.44,1.29);
\node[tn small,above] at (7.76,1.34) {propagation in the active sector};
\end{tikzpicture}
\caption{Right-to-left propagation defining the generating function $G_b(z)$ \eqref{G_def}.
Vertical wires are physical spin inputs and outputs. The incoming state propagates in the auxiliary subspace with $K$ (green rectangles) until the bra $\bra{S_y}$ (red rectangle) converts it to the singlet subsector where it is invariant (grey rectangle) by the relation \eqref{eq:transparent}. Summing over all possible conversion sites
gives the decomposition \eqref{eq:exitsum}.}
\label{fig:singleconversion}
\end{figure}

\noindent In Section~\ref{sec:extendedannihilators} we exploit
this structure to construct the generating function
of extended annihilators,
\begin{equation}
    G_b(z)
    =
    \frac{1}{\sqrt{2}\,g(z)}
    \lim_{a\to-\infty}
    \bra{s}V_a(z)\cdots V_b(z)\ket{-}
    =
    \sum_{x\leq b}z^{b-x}a_x^{(b)},
    \label{eq:summarygenerating}
\end{equation}
where
$\ket{-}=\ket{\downarrow\downarrow}$ and
$\ket{s}$ is the auxiliary singlet.
The auxiliary state propagates from right to
left in the active sector until it is converted
into the transparent singlet, as illustrated
in Fig.~\ref{fig:singleconversion}.
Since the auxiliary boundary states differ
by one particle, $G_b(z)$ lowers the physical
particle number by one.

\noindent The vanishing of $K_x(z)$ at the spectral
origin ensures that the Taylor coefficient
$a_x^{(b)}$ is supported on the interval
$[x,b]$. Moreover, propagation of the auxiliary
state $\ket{-}$ through the vacuum carries
a scalar weight $z$, allowing the right
endpoint to be extended without changing
the action of the extracted operators.
We thus obtain the extended annihilators
$a_x=\lim_{b\to\infty}a_x^{(b)}$ on states
with finitely many particles in the right
tail and establish their projected removal
property \eqref{eq:summaryremoval}.
At the free-fermion point, these operators
reduce to the right-oriented Jordan--Wigner
fermions \cite{JordanWigner1928,LiebSchultzMattis1961}, $ a_x\big|_{\Delta=0}
    =
    \sigma_x^-\prod_{\ell>x}(1-2n_\ell).$
At nonzero anisotropy, additional transitions
within the active auxiliary sector generate
interaction-dependent many-body contributions.
The extended annihilators can therefore be
understood as an interacting deformation of
the Jordan--Wigner transformation.\\

\noindent The crucial property of this deformation is
established in Section~\ref{sec:annihilatorevolution},
where we use the Yang--Baxter equation to
determine the time evolution of the extended
annihilators. Differentiation of the Yang--Baxter
equation gives a local Sutherland relation
\cite{Sutherland1970,Prosen2015}, which reduces
the commutator of the Hamiltonian with the
folded monodromy to boundary terms.
This mechanism is also central to the
construction of exact matrix-product steady
states and quasilocal conservation laws
in integrable spin chains
\cite{Prosen2011,ProsenIlievski2013}.
In our construction, singlet transparency
eliminates one boundary contribution, while
vacuum propagation renders the other
proportional to the generating function itself.
Extracting its Taylor coefficients yields
the closed evolution equation
\begin{equation}
    [H,a_x]
    =
    -2(a_{x-1}+a_{x+1}-2\Delta a_x).
    \label{eq:summarylinearclosure}
\end{equation}
Remarkably, despite their interacting many-body
structure, the extended annihilators propagate
according to a scalar hopping equation with
the one-particle dispersion
$E(z)=2(z+z^{-1}-2\Delta)$.
The construction appears to be related to
infinite-volume formulations of the quantum
inverse scattering method and the description
of interacting excitations in terms of
creation and annihilation operators
\cite{Nakawaki1990,
DaviesFodaJimboMiwaNakayashiki1993}.
Here the additional projected removal property
of the extended annihilators provides a direct
connection to the statistics of physical
particle positions.\\

\noindent Finally, in Section~\ref{sec:countingcontours}
we use the linear propagation of the extended
annihilators to evaluate the counting
coefficients introduced in \eqref{eq:alternating}.
Since the right half-chain is initially empty,
the propagation formula can be restricted
to operators supported on the reservoir.
Writing $G(z)=G_{-1}(z)$, we obtain
\begin{equation}
    a_x(t)\Pi_0
    =
    \oint_\Gamma\frac{\dd z}{2\pi\ii}\,
    z^x e^{-\ii tE(z)}G(z)\Pi_0,
    \label{eq:summarypropagation}
\end{equation}
where $\Gamma$ is a sufficiently small circle
around the spectral origin.
Since $G(z)$ preserves the initially empty
right half-chain, this representation can be
applied successively to products of extended
annihilators.
Performing the resulting geometric sums
over particle positions, we arrive at the
exact contour representation
\begin{equation}
    C_{n,m}(x,t)
    ={}
    \oint_{\Gamma^{2k}}
    \prod_{i=1}^k
    \frac{\dd w_i\,\dd z_i}{(2\pi\ii)^2}\,
    e^{\ii t\sum_i[E(w_i)-E(z_i)]}
    \Sigma_{n,m}(x;\mathbf u)
    W_k(\mathbf w,\mathbf z),
    \label{eq:Ccontour1}
\end{equation}
where $k=n+m$, $u_i=w_i z_i$ and
$\Sigma_{n,m}$ is the geometric position
factor given in \eqref{eq:Sigma} and
we have introduced the static reservoir
correlation
\begin{equation}
    W_k(\mathbf w,\mathbf z)
    =
    \left\langle
        G^{\mathsf T}(w_1)\cdots G^{\mathsf T}(w_k)
        G(z_k)\cdots G(z_1)
    \right\rangle_\nu.
    \label{eq:summaryW}
\end{equation}
Equation~\eqref{eq:Ccontour1} achieves a separation
of the time evolution, the counting geometry and
the interacting many-body correlations.
Since the anisotropy-dependent contribution
to the dispersion cancels between the bra
and ket propagation phases, all dependence
on the interactions and the initial reservoir
filling is contained in $W_k$.
The original dynamical many-body problem
is thereby reduced to the evaluation of
a static correlation in a homogeneous
product state.

\begin{figure}[htbp]
\centering
\begin{minipage}[t]{0.46\linewidth}
\vspace{0pt}
\centering
\resizebox{\linewidth}{!}{
\begin{tikzpicture}[x=1cm,y=1cm,font=\small]

\node[tn panel] at (0.15,2.40) {(a)};

\node[tn bra,minimum width=2.1cm]
  (bra) at (4.2,1.1) {$\mathcal U_x^{\mathsf T}(\mathbf w)$};
\node[tn ket,minimum width=2.1cm]
  (ket) at (4.2,-1.1) {$\mathcal U_x(\mathbf z)$};

\node[tn influence,minimum width=0.75cm]
  (X) at (1.2,0) {$X$};
\node[tn influence,minimum width=1.25cm]
  (rho) at (7,0) {$\varrho_\nu$};

\draw[tn wire] (5.95,1.1)--(bra.east);
\draw[tn wire] (5.95,-1.1)--(ket.east);

\draw[tn wire]
  (bra.west)--(1.2,1.1)--(X.north);
\draw[tn wire]
  (ket.west)--(1.2,-1.1)--(X.south);

\draw[tn arrow] (5.26,1.1)--(5.72,1.1);
\draw[tn arrow] (2.2,1.1)--(2.7,1.1);
\draw[tn arrow] (5.72,-1.1)--(5.26,-1.1);
\draw[tn arrow] (2.7,-1.1)--(2.2,-1.1);

\draw[tn wire] (ket.north)--(bra.south);
\draw[tn arrow] (4.2,-0.25)--(4.2,0.25);

\draw[tn wire]
  (bra.north)--(4.2,2.05)--(7,2.05)--(rho.north);
\draw[tn wire]
  (rho.south)--(7,-2.05)--(4.2,-2.05)--(ket.south);

\draw[tn arrow] (4.2,1.58)--(4.2,1.88);
\draw[tn arrow] (5.55,2.05)--(6.05,2.05);
\draw[tn arrow] (7,1.03)--(7,0.58);
\draw[tn arrow] (7,-0.58)--(7,-1.03);
\draw[tn arrow] (6.05,-2.05)--(5.55,-2.05);
\draw[tn arrow] (4.2,-1.88)--(4.2,-1.58);

\draw[tn arrow] (1.25,-2.62)--(6.75,-2.62);
\node[tn small,anchor=north] at (4.0,-2.66) {spatial contraction};
\end{tikzpicture}
}
\end{minipage}\hfill
\begin{minipage}[t]{0.52\linewidth}
\vspace{0pt}
\centering
\resizebox{\linewidth}{!}{
\begin{tikzpicture}[x=1cm,y=1cm,font=\small]

\node[tn panel] at (0.15,1.05) {(b)};

\draw[tn guide] (2.10,0.42)--(2.10,-3.06);
\draw[tn guide] (3.45,0.42)--(3.45,-3.06);
\draw[tn guide] (4.80,0.42)--(4.80,-3.06);
\draw[tn guide] (6.15,0.42)--(6.15,-3.06);

\node[tn small] at (2.10,0.72) {$\upsilon_1^{(w)}$};
\node[tn small] at (3.45,0.72) {$\upsilon_2^{(w)}$};
\node[tn small] at (4.80,0.72) {$\upsilon_2^{(z)}$};
\node[tn small] at (6.15,0.72) {$\upsilon_1^{(z)}$};

\node[tn label,anchor=west] at (0.15,0) {$w_1$};
\node[tn label,anchor=west] at (0.15,-0.88) {$w_2$};
\node[tn label,anchor=west] at (0.15,-1.76) {$z_2$};
\node[tn label,anchor=west] at (0.15,-2.64) {$z_1$};

\node[tn small] at (1.05,0) {$s$};
\node[tn small] at (1.05,-0.88) {$s$};
\node[tn small] at (1.05,-1.76) {$s$};
\node[tn small] at (1.05,-2.64) {$s$};

\node[tn small] at (7.30,0) {$-$};
\node[tn small] at (7.30,-0.88) {$-$};
\node[tn small] at (7.30,-1.76) {$-$};
\node[tn small] at (7.30,-2.64) {$-$};

\draw[tn wire,draw=tnWire!35,line width=1.1pt]
  (1.25,0)--(2.10,0);
\draw[tn wire,draw=tnWire!35,line width=1.1pt]
  (1.25,-0.88)--(3.45,-0.88);
\draw[tn wire,draw=tnWire!35,line width=1.1pt]
  (1.25,-1.76)--(4.80,-1.76);
\draw[tn wire,draw=tnWire!35,line width=1.1pt]
  (1.25,-2.64)--(6.15,-2.64);

\draw[tn wire] (2.10,0)--(7.10,0);
\draw[tn wire] (3.45,-0.88)--(7.10,-0.88);
\draw[tn wire] (4.80,-1.76)--(7.10,-1.76);
\draw[tn wire] (6.15,-2.64)--(7.10,-2.64);

\node[tn folded,minimum width=1.05cm]
  at (2.10,0) {$V^{\mathsf T}(0)$};
\node[tn folded,minimum width=1.05cm]
  at (3.45,-0.88) {$V^{\mathsf T}(0)$};
\node[tn folded,minimum width=1.05cm]
  at (4.80,-1.76) {$V(0)$};
\node[tn folded,minimum width=1.05cm]
  at (6.15,-2.64) {$V(0)$};

\node[tn bra,minimum width=1.05cm]
  at (3.45,0) {$V^{\mathsf T}$};
\node[tn bra,minimum width=1.05cm]
  at (4.80,0) {$V^{\mathsf T}$};
\node[tn bra,minimum width=1.05cm]
  at (6.15,0) {$V^{\mathsf T}$};
\node[tn bra,minimum width=1.05cm]
  at (4.80,-0.88) {$V^{\mathsf T}$};
\node[tn bra,minimum width=1.05cm]
  at (6.15,-0.88) {$V^{\mathsf T}$};
\node[tn ket,minimum width=1.05cm]
  at (6.15,-1.76) {$V$};

\node[tn folded,minimum width=0.65cm,
      minimum height=0.38cm] at (1.20,-3.55) {};
\node[tn small,anchor=west] at (1.65,-3.55)
  {freezing};

\draw[tn wire,draw=tnWire!35,line width=1.1pt]
  (3.65,-3.55)--(4.30,-3.55);
\node[tn small,anchor=west] at (4.45,-3.55)
  {transparent singlet};

\foreach \x/\y in {1.55/0,2.77/0,4.12/0,5.47/0,6.87/0,
                    2.03/-0.88,4.12/-0.88,5.47/-0.88,6.87/-0.88}{
  \tnRight{\x}{\y}
}
\foreach \x/\y in {2.70/-1.76,5.47/-1.76,6.87/-1.76,
                    3.40/-2.64,6.87/-2.64}{
  \tnLeft{\x}{\y}
}
\end{tikzpicture}
}
\end{minipage}

\par\medskip

\caption{
(a) Spatial transfer map
$\mathcal T_{\mathbf w,\mathbf z}$ for the
reservoir correlation. The physical spin is
traced over the one-site density matrix
$\varrho_\nu$, leaving a map on the auxiliary
matrix $X$. Spatial contraction proceeds from left to right,
opposite to the auxiliary ket propagation in
figure~\ref{fig:singleconversion}. Iterating this map yields the
stationary auxiliary matrix \eqref{eq:summarytransferfixedpoint}.
(b) Finite reconstruction of the stationary
auxiliary matrix \eqref{eq:summaryfreezing}, illustrated
for $k=2$. Each column corresponds to a
spectral shift that freezes one folded vertex
into the singlet sector. In the direction of spatial
contraction, each auxiliary line is transparent up to
its freezing vertex. The physical
trace within each column is suppressed.
For each unordered pair of spectral parameters,
only one of the two vertices whose shifted arguments
depend on both parameters survives.}
\label{fig:spatialtransfer}
\end{figure}
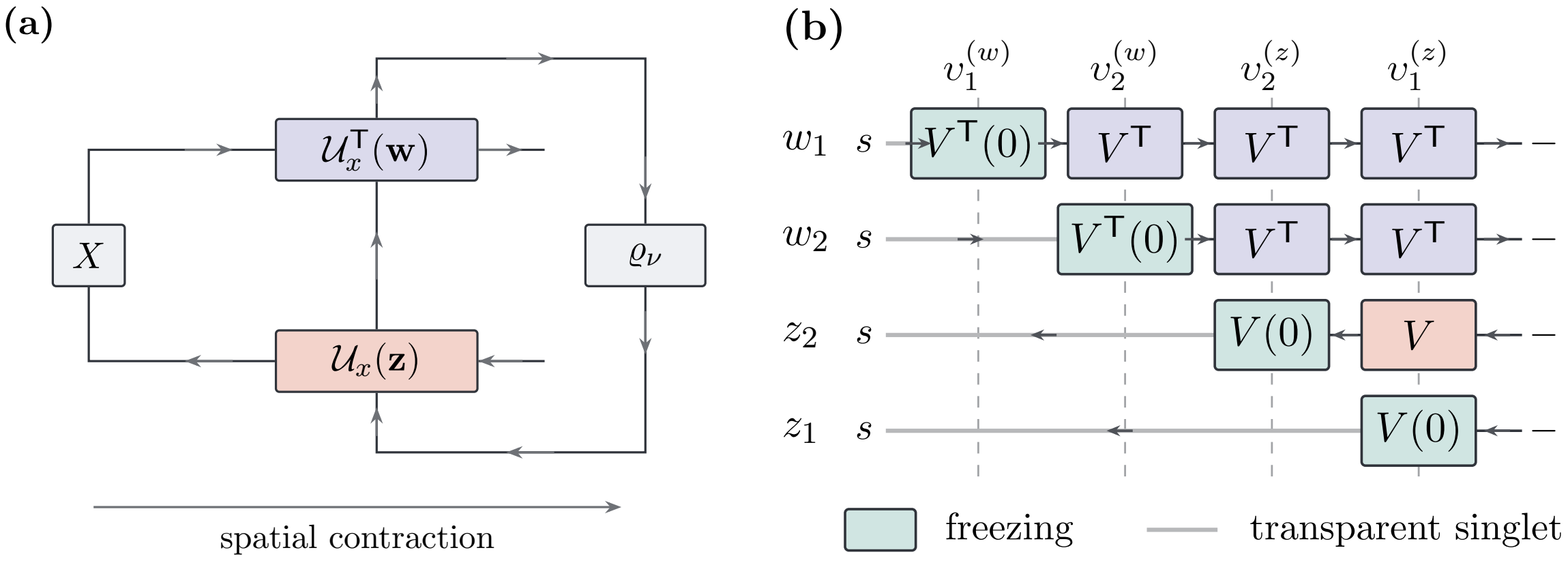

\paragraph{\textbf{Static reservoir correlations.}}
In Section~\ref{sec:static_correlations} we evaluate
the reservoir correlation \eqref{eq:summaryW}.
Although it involves products of highly nonlocal
operators, the product structure of the initial
state allows us to contract the underlying vertex
network one physical site at a time.
In Section~\ref{sec:spatialfreezing} we introduce
the corresponding spatial transfer map
$\mathcal T_{\mathbf w,\mathbf z}$, illustrated
in Fig.~\ref{fig:spatialtransfer}(a).
The contraction over the infinite reservoir
is encoded in the stationary auxiliary matrix
\begin{equation}
    \mathcal X_k=
    \lim_{N\to\infty}
    \mathcal T_{\mathbf w,\mathbf z}^{N}[\mathcal X_k^{[0]}],
    \qquad
    \mathcal X_k^{[0]}=(\ket{s}\bra{s})^{\otimes k},
    \label{eq:summarytransferfixedpoint}
\end{equation}
of which $W_k$ is a suitably normalized
matrix element.
This formulation is closely to the
space-time duality approaches to quantum dynamics
\cite{BanulsHastingsVerstraeteCirac2009,BertiniKosProsen2018,BertiniKosProsen2019,PiroliBertiniCiracProsen2020,
Lerose2021,Foligno2023,BertiniClaeysProsen2026}, in particular to the
construction of spatial transfer fixed points
in interacting integrable systems
\cite{KlobasBertiniPiroli2021,KlobasBertini2021,BertiniCalabreseColluraKlobasRylands2023,
VilkoviskiyMatirko2025}.
Here, however, the dimension of the auxiliary
space is determined by the order of the counting
expansion rather than by the duration of the
evolution.
To evaluate the stationary auxiliary matrix, we embed the
spatial transfer map into a commuting family
$\mathcal T(\upsilon)$ by shifting the bra and ket
rapidities in opposite directions. The entire
family shares the same stationary
auxiliary matrix $\mathcal X_k$.
At distinguished shifts, one of the spectral
parameters vanishes, forcing the outgoing
auxiliary state of the corresponding folded
vertex into the singlet sector.
As illustrated in Fig.~\ref{fig:spatialtransfer}(b),
singlet transparency allows us to successively
eliminate active auxiliary lines, yielding the
finite reconstruction
\begin{equation}
    \mathcal X_k
    =
    \left[
        \prod_{i=1}^k
        \mathcal T(\upsilon_i^{(w)})
        \mathcal T(\upsilon_i^{(z)})
    \right][\mathcal X_k^{[0]}],
    \label{eq:summaryfreezing}
\end{equation}
where the freezing shifts are specified in
\eqref{eq:W_freezingshifts}.
The infinite reservoir contraction is thus
replaced exactly by a triangular network of
$2k$ transfer columns.
Importantly, commutativity allows the columns
to be arranged in an arbitrary order, a
property that will be exploited in determining
the analytic structure of $W_k$.

\noindent In Section~\ref{sec:onepair} we evaluate the
one-pair correlation using this construction,
obtaining
\begin{equation}
    W_1(w,z)
    =
    \frac{\nu(1-\nu)}{d_{\rm in}(w,z)}
    +
    \frac{\nu^2}{d_{\rm out}(w,z)},
    \label{eq:summaryonepair}
\end{equation}
where $d_{\rm in}(w,z)=1-wz$,
$p(w,z)=2\Delta wz-w-z$ and
$d_{\rm out}(w,z)=d_{\rm in}(w,z)+2\Delta p(w,z)$.
The one-pair correlation reveals two distinct
contraction channels, the inner and outer channels, whose weights are given
by the variance and the squared mean of the
initial Bernoulli occupations, respectively.
Their different singularities, and in particular
the disappearance of the inner channel at
$\nu=1$, are central to the asymptotic
analysis.\\

\noindent In Section~\ref{sec:exchangefusion} we establish
the algebraic and analytic properties that
characterize $W_k$. Applying the Yang--Baxter
equation to two copies of the generating
function yields the exchange relation
\begin{equation}
    f(z_1,z_2)G(z_2)G(z_1)
    =
    -f(z_2,z_1)G(z_1)G(z_2),
    \label{eq:sourceexchange1}
\end{equation}
where $f(w,z)=1-2\Delta w+wz$.
The exchange factor corresponds to the
two-magnon scattering factor, making the
algebra of the extended annihilators reminiscent
of the Zamolodchikov--Faddeev algebra
\cite{Zamolodchikov1979}.
At $\Delta=0$, the exchange relation reduces
to fermionic anticommutation.

Removing the exchange and Vandermonde factors
from $W_k$ leaves a separately symmetric
rational function. Its possible poles can be
read off from the triangular network in
Fig.~\ref{fig:spatialtransfer}(b), which contains
at most one active shifted vertex for each
unordered pair of spectral parameters.
The only remaining possible poles of the symmetric
correlation are simple mixed bra--ket poles at
$d_{\rm in}(w_i,z_j)=0$ and
$d_{\rm out}(w_i,z_j)=0$.
At either pole, fusion allows the corresponding
bra--ket pair to be eliminated from the network,
reducing the residue to a correlation of
order $k-1$.

For the innermost pair $(w_k,z_k)$, the inner
fusion takes place at the operator level and
yields the recursion
\begin{equation}
    d_{\rm in}(w_k,z_k)W_k(\mathbf w,\mathbf z)
    |_{d_{\rm in}(w_k,z_k)=0}
    =
    \nu(1-\nu)
    W_{k-1}(w_1,\ldots,w_{k-1};
            z_1,\ldots,z_{k-1}).
\label{eq:summaryinnerresidue}
\end{equation}
For the outermost pair $(w_1,z_1)$, the outer
fusion instead involves the reservoir-weighted
physical trace and yields
\begin{equation}
    d_{\rm out}(w_1,z_1)W_k(\mathbf w,\mathbf z)
    |_{d_{\rm out}(w_1,z_1)=0}
    =
    \nu^2
    W_{k-1}(w_2,\ldots,w_k;
            z_2,\ldots,z_k).
\label{eq:summaryouterresidue}
\end{equation}
An arbitrary bra--ket pair can be brought to
the appropriate endpoint by the exchange relation
\eqref{eq:sourceexchange1}, so that all mixed
residues are determined recursively by $W_{k-1}$.
The two contraction channels identified in the
one-pair correlation \eqref{eq:summaryonepair}
thus persist at every order, with their respective
weights $\nu(1-\nu)$ and $\nu^2$.\\

\noindent In Section~\ref{sec:reservoirdeterminant} we
show that these properties uniquely determine
$W_k$ at every order.
The symmetric correlation vanishes at
infinity in each spectral parameter and is
therefore determined by its pole residues.
Together with the exchange relation
\eqref{eq:sourceexchange1}, the two fusion
recursions \eqref{eq:summaryinnerresidue}
and \eqref{eq:summaryouterresidue} allow
its reconstruction by partial fractions,
starting from $W_0=1$.
The solution of the resulting recursion is
the determinant
\begin{equation}
    W_k(\mathbf w,\mathbf z)
    =
    \frac{
        \displaystyle\prod_{i,j=1}^k p(w_i,z_j)
    }{
        \displaystyle\prod_{i<j}
        f(w_i,w_j)f(z_i,z_j)
    }
    \det_{1\leq i,j\leq k}
    \left[
        \frac{W_1(w_i,z_j)}{p(w_i,z_j)}
    \right].
    \label{eq:manybodydeterminant}
\end{equation}

\noindent \noindent The determinant structure of
\eqref{eq:manybodydeterminant} has its origins
in Gaudin's calculation of the normalization
of scattering states of the one-dimensional
Bose gas
\cite{Gaudin1971,Gaudin2014}.
The corresponding six-vertex partition function
with domain-wall boundary conditions was
subsequently characterized recursively by
Korepin \cite{Korepin1982} and evaluated in
determinant form by Izergin
\cite{Izergin1987,Izergin1992}.
Following \cite{Lascoux2007}, we refer to
this family of determinants as
Gaudin--Izergin--Korepin determinants.

The reconstruction from exchange properties,
analyticity and fusion residues follows
Korepin's recursive strategy.
Here the two fusion recursions give rise
to a generalization of the determinant whose
elementary kernel, in rapidity coordinates,
is a filling-dependent linear combination
of two adjacent spectral shifts of the
Gaudin--Izergin--Korepin kernel.
Determinant representations of correlation
functions constitute a central theme in the
algebraic approach to quantum integrable systems
\cite{KorepinBogoliubovIzergin1993,
KorepinEssler1994,EsslerFrahmIzerginKorepin1995}.
Related ideas underlie the functional-equation
approach to equilibrium correlations in
integrable spin chains
\cite{BoosJimboMiwaSmirnovTakeyama2006,
AufgebauerKlumper2012}.

The reduction of higher-order correlations
to elementary two-point functions is also
reminiscent of the hidden fermionic structure
of the XXZ chain
\cite{BoosJimboMiwaSmirnovTakeyama2007}.
In contrast to that construction, the extended
annihilators act on physical spin states
rather than on the space of operators, and
their exchange algebra is interaction dependent.

Gaudin--Izergin--Korepin-type determinants
also arise in the antisymmetrization identities of
\cite{CantiniColomoPronko2020}, employed in
the coordinate Bethe ansatz analysis of the
XXZ domain wall in \cite{STW2022}.
In our construction, the determinant instead
originates from the contraction of the initial
reservoir, and its dimension $k=n+m$ is
determined by the order of the counting
expansion rather than by the number of
particles in the system.

Together, the counting decomposition
\eqref{eq:alternating}, the contour representation
\eqref{eq:Ccontour1} and the reservoir determinant
\eqref{eq:manybodydeterminant} provide an exact
microscopic representation of the counting
statistics. In~\ref{app:positiondet}
we additionally resum the ordered-position sums,
using refined Cauchy identities for
symmetric functions
\cite{BeteaWheeler2016,
BeteaWheelerZinnJustin2015,Petrov2021}.
For the asymptotic analysis, however, we
retain the geometric representation
\eqref{eq:Ccontour1}, which separates the
propagation phases and position sums from
the analytic structure of the reservoir
determinant.

\paragraph{\textbf{Asymptotic counting statistics.}}
In Section~\ref{sec:asymptotics} we derive the
asymptotic counting laws from the reservoir
determinant \eqref{eq:manybodydeterminant}.
The coalescence of the stationary points of the
propagation phases at the maximal velocity $4$
gives rise to the cubic edge scaling
\begin{equation}
    \ell_t=(2t)^{1/3},
    \qquad
    x_t(s)=\lfloor4t+s\ell_t\rfloor.
    \label{eq:summaryedgescaling}
\end{equation}
While this propagation scale is common to free
and interacting chains
\cite{HunyadiRaczSasvari2004,EislerRacz2013,
BK2019,Stephan2019},
we find that their counting statistics are
qualitatively different.\\

\noindent In Section~\ref{sec:edgecommon} we perform the
cubic saddle-point analysis common to all
edge regimes. Whenever the limiting counting
coefficients acquire the structure of Fredholm
coefficients, the counting decomposition
\eqref{eq:alternating} can be resummed to give
the limiting generating function
\begin{equation}
    \lim_{t\to\infty}\mathcal Z_\nu(\zeta|x_t,t)
    =
    \det[\id+(\zeta-1)\mathsf K].
    \label{eq:summaryFredholm}
\end{equation}
The distinction between the different regimes
originates from the two contraction channels of
the reservoir correlation \eqref{eq:summaryonepair}:
at the cubic saddle the inner denominator
vanishes, while the outer denominator remains
finite for nonzero anisotropy.\\

\noindent
In Section~\ref{sec:mixededge} we show that
at partial filling, $0<\nu<1$, the scaled
particle configuration converges to a thinned
Airy point process
\cite{TracyWidom1994,BohigasCarvalhoPato2009,
BothnerBuckingham2018}.
The operator entering \eqref{eq:summaryFredholm}
is $\mathsf K=\theta_{\nu,\Delta}\mathsf K_{{\rm Ai},s}$, where
$\mathsf K_{{\rm Ai},s}$ acts on $L^2([s,\infty))$
with the Airy kernel
\begin{equation}
    K_{\rm Ai}(u,v)
    =
    \int_0^\infty
    \operatorname{Ai}(u+r)
    \operatorname{Ai}(v+r)\,\dd r.
\end{equation}
Remarkably, the thinning parameter depends
on the presence of interactions,
\begin{equation}
    \theta_{\nu,\Delta}=
    \begin{cases}
        \nu, & \Delta=0,\\
        \nu(1-\nu), & \Delta\ne0.
    \end{cases}
    \label{eq:summarythinnedairy}
\end{equation}
Interactions thus change the effective
filling at the edge from the mean $\nu$ of
the initial Bernoulli occupations to their
variance $\nu(1-\nu)$, independently of the
magnitude of the anisotropy.
Unlike thinning in random matrix theory,
here the thinning parameter is not imposed
externally but emerges from the microscopic
dynamics and can be traced back to the fact that only the
inner contraction channel contributes at
leading order for fixed nonzero anisotropy.

\begin{figure}[htbp]
    \centering
    \includegraphics[width=\linewidth]
    {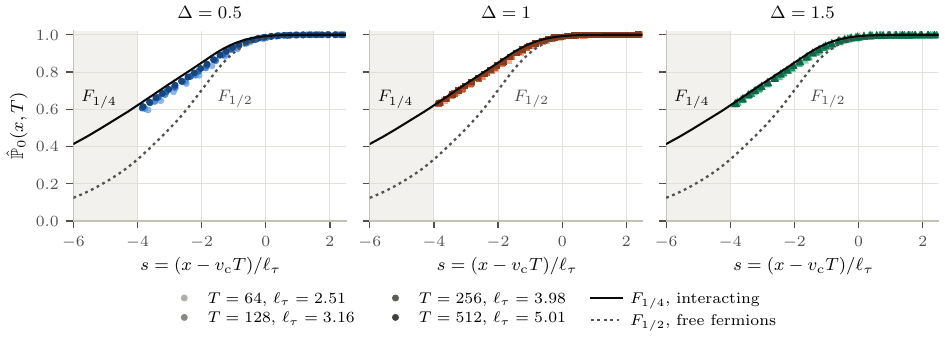}
\caption{Distribution of the rightmost particle in the
expansion of a half-filled reservoir ($\nu=1/2$) at
$\tau=1$ for $\Delta=0.5$, $1$ and $1.5$.
Symbols show the spatially averaged empty-tail
probability $\widehat{\mathbb P}_0$ defined in
\eqref{eq:numcellaverage}, as a function of the
scaled edge coordinate
$s=(x+\tfrac12-v_{\rm c}(\tau)T)/\ell_{T,\tau}$,
for $T=2^6,2^7,2^8,2^9$ Floquet periods
(light to dark) at bond dimension $\chi=2^{10}$.
The solid and dotted lines show the interacting
prediction $F_{1/4}(s)$ and the free-fermion
prediction $F_{1/2}(s)$ of
\eqref{eq:numhalfprediction}, respectively.
The comparison involves no fitting parameters.
The shaded region lies outside the
measurement window.}
    \label{fig:numhalf}
\end{figure}

\noindent The interaction-induced change of the thinning
parameter is illustrated in Fig.~\ref{fig:numhalf}
for a half-filled reservoir, $\nu=1/2$.
The numerical simulations, described in
Section~\ref{sec:numericaltests}, employ an
integrable brickwork discretization with time
step $\tau$ and $T$ Floquet periods.
The corresponding edge coordinate is
$s=(x-v_{\rm c}(\tau)T)/\ell_{T,\tau}$, with
$v_{\rm c}(\tau)=2\sin\tau$ and
$\ell_{T,\tau}=(T\sin\tau\cos^2\tau)^{1/3}$.
The numerical distributions of the rightmost
particle approach the interacting prediction
$\theta_{1/2,\Delta_\tau}=1/4$ rather than the free-fermion
prediction $\theta_{1/2,0}=1/2$, supporting the
interaction-induced reduction of the effective
edge filling and its independence of the
anisotropy. The comparison involves no
fitting parameters.\\

\noindent In Section~\ref{sec:weakcrossover} we resolve
the discontinuity of \eqref{eq:summarythinnedairy}
by taking the double-scaling limit
$\Delta=\kappa(2t)^{-1/6}$ at fixed $\kappa>0$.
Both contraction channels then contribute to
the limiting counting law, which is governed
by the weighted Airy kernel
\begin{equation}
    K_{\nu,\kappa}(u,v)
    =
    \int_0^\infty
    \left[
        \nu(1-\nu)+\nu^2e^{-4\kappa^2r}
    \right]
    \operatorname{Ai}(u+r)
    \operatorname{Ai}(v+r)\,\dd r.
    \label{eq:summarycrossover}
\end{equation}
The limits $\kappa\downarrow0$ and
$\kappa\to\infty$ recover the free and
interacting counting laws, respectively.
The two regimes are therefore separated by
a crossover time scale $t\sim\Delta^{-6}$.
While weighted Airy kernels also arise in
finite-temperature free-fermion systems
and random matrix theory
\cite{Johansson2007,DeanLeDoussalMajumdarSchehr2016,
CafassoClaeysRuzza2021}, the weight here is
determined by the competition between the
two reservoir contraction channels. 
The slow crossover is consistent with the
more pronounced finite-time corrections at
the smallest anisotropy in Fig.~\ref{fig:numhalf}.

\begin{figure}[htbp]
    \centering
    \includegraphics[width=1\linewidth]
    {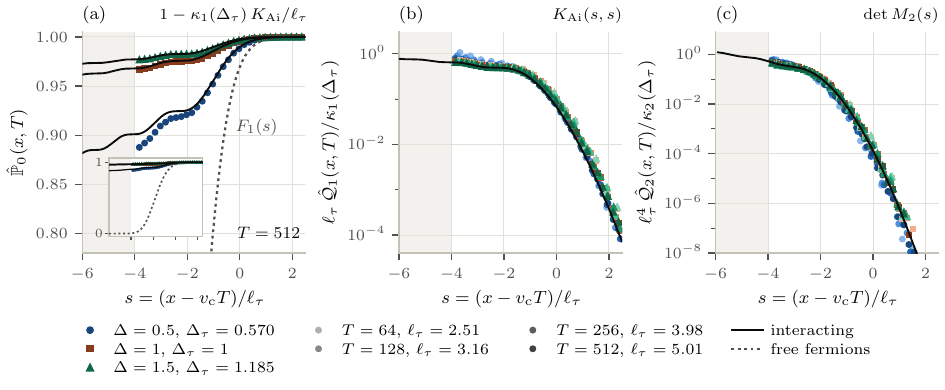}
\caption{Edge fluctuations of the expanding pure domain wall
($\nu=1$) at $\tau=1$ for $\Delta=0.5$ (circles),
$1$ (squares) and $1.5$ (triangles), at bond dimension
$\chi=2^{10}$.
(a) Spatially averaged (see Eq.~\eqref{eq:numcellaverage})
distribution function $\hat{\mathbb P}_0(x+\tfrac12,T)$
of the rightmost particle at $T=512$.
Black lines show the leading-order prediction
\eqref{eq:numpurecdf}, which tends to unity as
$T\to\infty$. The inset shows the full probability
range together with the free-fermion limit $F_1(s)$
(dotted), the GUE Tracy--Widom distribution.
(b) Rescaled cumulative counting probabilities
$\ell_{T,\tau}\hat{\mathcal Q}_1(x+\tfrac12,T)/
\kappa_1(\Delta_\tau)$ and
(c) $\ell_{T,\tau}^4\hat{\mathcal Q}_2(x+\tfrac12,T)/
\kappa_2(\Delta_\tau)$ of finding at least one and
at least two particles, respectively, for
$T=64,128,256,512$ Floquet periods (light to dark).
Upon factoring out the anisotropy-dependent amplitudes
\eqref{eq:purefirstamplitudes}, evaluated at
$\Delta_\tau=\sin(\Delta\tau)/\sin\tau$,
the data for all three anisotropies approach the
common scaling functions $K_{\rm Ai}(s,s)$ and
$\det M_2(s)$, respectively
(black lines, Eq.~\eqref{eq:numpurepredictions}).
The shaded region lies outside the measured window.
No fitting parameters are involved.}    \label{fig:numpure}
\end{figure}

\noindent 
The interacting thinning parameter vanishes
at the domain wall, $\nu=1$, implying that the
cubic edge becomes asymptotically empty.
In Section~\ref{sec:purerareproof} we characterize
the rare particles that nevertheless reach this
region. With the disappearance of the inner
contraction channel, the leading contribution
comes from the confluence of the regular
reservoir determinant, giving rise to the
hierarchy
\begin{equation}
    \mathbb P_n(x_t(s),t)
    \sim
    \mathcal Q_n(x_t(s),t)
    \sim
    \ell_t^{-n^2}\kappa_n(\Delta)\det M_n(s),
    \label{eq:summaryrare}
\end{equation}
for every fixed $n\geq1$, where
\begin{equation}
    [M_n(s)]_{jr}
    =
    \int_s^\infty
    \operatorname{Ai}^{(j)}(u)
    \operatorname{Ai}^{(r)}(u)\,\dd u,
    \qquad 0\leq j,r<n.
\end{equation}
The scaling functions are independent of the
anisotropy, which enters only through the
amplitudes $\kappa_n(\Delta)$, e.g.~$\kappa_1(\Delta)=1/(4\Delta^2)$ and
$\kappa_2(\Delta)=(1+4\Delta^2)/(256\Delta^8)$.
The probabilities of finding at least one,
two or three particles in the cubic edge
region thus decay as $t^{-1/3}$, $t^{-4/3}$
and $t^{-3}$, respectively.
In particular, the distribution of the
rightmost particle has the rare-event tail
\begin{equation}
    \lim_{t\to\infty}
    \ell_t\Pr\{X_1(t)\geq x_t(s)\}
    =
    \frac{K_{\rm Ai}(s,s)}{4\Delta^2}.
    \label{eq:summaryraretail}
\end{equation}
Conditioning on the presence of exactly
$n$ particles beyond $x_t(s)$ yields a
nontrivial, anisotropy-independent distribution
of their ordered scaled positions, with
joint density proportional to
$\det_{i,j}[\operatorname{Ai}^{(j-1)}(u_i)]^2$.
The suppression of the particle density
at the fastest front was observed in
\cite{BK2019}, while the vanishing particle
weight in this region was emphasized in
\cite{Stephan2019}.
Our results quantify this suppression
microscopically and reveal an entire hierarchy
of anomalous multiparticle fluctuations.
In contrast to the free-fermion domain wall,
the interacting pure domain wall therefore
does not exhibit a normalized Tracy--Widom
distribution at the fastest front.\\

\noindent The rare-particle hierarchy is illustrated in
Fig.~\ref{fig:numpure}. In contrast to the
nontrivial limiting distribution at partial
filling, the distribution function of the
rightmost particle stays close to unity
throughout the cubic edge region. At $T=512$,
$\hat{\mathbb P}_0$ exceeds $0.88$ over the whole
measured window for all three anisotropies,
while the free-fermion distribution $F_1$ drops
below $0.01$ at its left end. The deviation from
unity follows the leading-order prediction
\eqref{eq:numpurecdf}, see panel (a).
Its decay, $1-\mathbb P_0=\mathcal Q_1
\propto\ell_{T,\tau}^{-1}$, and the rare fluctuations
more generally are resolved by rescaling the cumulative
counting probabilities according to their predicted
exponents and factoring out the anisotropy-dependent
amplitudes.
Panels (b) and (c) show the collapse of
$\ell_{T,\tau}\hat{\mathcal Q}_1/\kappa_1(\Delta_\tau)$
and $\ell_{T,\tau}^4\hat{\mathcal Q}_2/\kappa_2(\Delta_\tau)$
onto the respective anisotropy-independent scaling
functions.
The amplitudes are evaluated at the anisotropy of the
underlying six-vertex model,
$\Delta_\tau=\sin(\tau\Delta)/\sin\tau$,
as explained in Section~\ref{sec:numconventions}.
The collapse simultaneously tests the scaling exponents,
scaling functions and anisotropy dependence of the
amplitudes. In particular,
$\mathcal Q_2/\mathcal Q_1^2=O(T^{-2/3})$,
so that two-particle events are parametrically
rarer than in an uncorrelated dilute gas.\\

\noindent
As anticipated in \cite{Stephan2019}, the absence of typical particles at the
cubic edge is accompanied by fluctuations of the rightmost particle
on the ballistic scale. 
In Section~\ref{sec:pureballistic} we derive
the corresponding counting law on an outer
interval of ballistic rays $x=\lfloor vt\rfloor$,
$v_*(\Delta)<v<4$. Explicit sufficient bounds on $v_*(\Delta)$
are given in \eqref{eq:pureballisticthreshold}.
In particular, $v_*(1)\leq3/(2\log 2)$ at the
isotropic point, while $v_*(\Delta)$ vanishes
at least logarithmically as $\Delta\to\infty$.
The counting law takes the Fredholm form
\eqref{eq:summaryFredholm} with the momentum
kernel
\begin{equation}
    K_\Delta^{\rm bal}(q,q')
    =
    \frac{\sqrt{b_\Delta(q)b_\Delta(q')}}
    {p(e^{\ii q},e^{-\ii q'})
    d_{\rm out}(e^{\ii q},e^{-\ii q'})},
    \label{eq:summaryballistickernel}
\end{equation}
where $b_\Delta(q)=2(\Delta-\cos q)$,
restricted to the momenta with group velocity
$4\sin q>v$, with measure $\dd q/(2\pi)$.
The distribution of the rightmost particle
is thus
$F_\Delta^{\rm bal}(v)=
\det[\id-\mathsf K_{\Delta,v}^{\rm bal}]$.
Its upper tail,
\begin{equation}
    1-F_\Delta^{\rm bal}(v)
    \sim
    \frac{1}{4\pi\Delta^2}
    \arccos\left(\frac v4\right),
    \qquad v\uparrow4,
\end{equation}
matches the rare-particle law
\eqref{eq:summaryraretail}.
Ballistic-scale fluctuations arising from
deterministic domain-wall initial conditions
also occur in classical exclusion processes,
where a second-class particle acquires a
random asymptotic velocity
\cite{AmirAngelValko2011,AggarwalCorwinGhosal2023}.
In contrast to the random selection of a
hydrodynamic characteristic in these systems,
the fluctuations of the rightmost particle
considered here are governed by a
determinantal ensemble of magnon momenta
and depend nontrivially on the anisotropy.\\

\noindent The interaction-induced thinning, the
weak-interaction crossover and the rare-particle
hierarchy thus have a common microscopic
origin in the two contraction channels
of the reservoir determinant.

\begin{figure}[htbp]
 \centering
 \includegraphics[width=\linewidth]{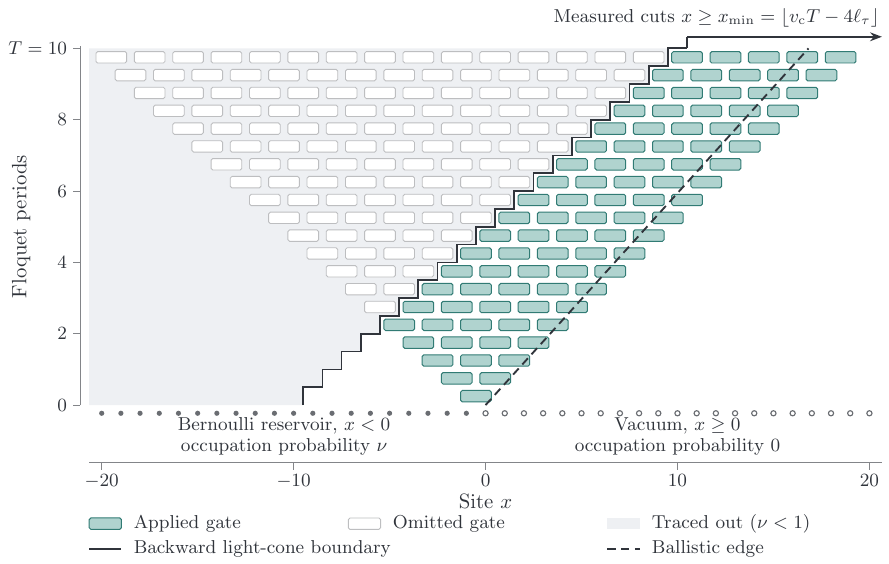}
\caption{Spacetime geometry of the tensor-network
calculation for $T=10$.
Only gates within both the forward light cone of
the initial interface and the backward light cone
of the measured region $x\geq x_{\min}$ need to be
applied (green rectangles) while the rest are omitted (white rectangles).
In mixed-state calculations ($\nu<1$), sites
that can no longer influence the measured region
are traced out during the evolution (shaded area).
The dashed line indicates the ballistic edge at $x=v_{\rm c}(\tau)T$.} 
\label{fig:numspacetime}
\end{figure}

\paragraph{\textbf{Numerical tests.}}
In Section~\ref{sec:numericaltests} we test the
analytical predictions using an integrable brickwork
discretization of the XXZ dynamics
\cite{Vanicat2018,Ljubotina2019}.
In Section~\ref{sec:numconventions} we introduce
the discrete-time propagator composed of two-site
gates
$\textrm{U}_{x,x+1}(\tau)=e^{\ii\tau h_{x,x+1}/2}$,
which recovers the continuous-time dynamics in
the Trotter limit at fixed $t=T\tau/2$.
The anisotropy of the underlying six-vertex model,
the maximal propagation velocity per Floquet
period and the cubic scaling length are
\begin{equation}
    \Delta_\tau=\frac{\sin(\tau\Delta)}{\sin\tau},
    \qquad
    v_{\rm c}(\tau)=2\sin\tau,
    \qquad
    \ell_{T,\tau}=(T\sin\tau\cos^2\tau)^{1/3}.
\end{equation}
The microscopic techniques developed in this work
yield analogous edge counting laws for the
discrete-time dynamics, with the anisotropy $\Delta$
replaced by the vertex-model anisotropy $\Delta_\tau$
and the edge variables determined by the one-particle
Floquet dispersion. These results thus provide
parameter-free predictions for the discrete-time
dynamics.\\

\noindent In Section~\ref{sec:nummethod} we describe the
tensor-network simulations, performed using
time-evolving block decimation \cite{Vidal2004}
with the ITensor library in Julia \cite{ITensor2022}.
For partially filled reservoirs we evolve the
vectorized density matrix directly
\cite{ZwolakVidal2004}, whereas for the pure
domain wall we evolve the wavefunction.

\noindent As illustrated in Fig.~\ref{fig:numspacetime},
the computational cost is reduced by restricting
the evolution to the intersection of the forward
light cone of the initial interface and the
backward light cone of the measured region.
In mixed-state calculations, sites that can no
longer influence the measured region are traced
out during the evolution.\\

\noindent In Section~\ref{sec:numhalf} we test the
interaction-induced change of the Airy thinning
parameter at half filling, evaluating the
theoretical Fredholm determinants by numerical
quadrature \cite{Bornemann2010}.\\

\noindent In Section~\ref{sec:numpure} we test the
first two members of the rare-particle hierarchy,
including their anisotropy-dependent amplitudes.
The results presented in Figs.~\ref{fig:numhalf}
and \ref{fig:numpure} support the analytical
predictions in the easy-plane, isotropic and
easy-axis regimes, and provide evidence for
their persistence under integrable discretization
of the dynamics.

\paragraph{\textbf{Discussion.}}
In Section~\ref{sec:discussion} we discuss three
directions for further investigation: the extension
of our microscopic approach to transport between
reservoirs of finite particle density, the experimental
verification of the derived edge laws on existing
quantum hardware, and the stability of the
interaction-induced thinning of the Airy point
process under integrability-breaking perturbations.

\paragraph{\textbf{Appendices.}}
In the appendices we derive the free-fermion
benchmark (\ref{app:XX}), obtain an
alternative determinantal representation of
the counting coefficients
(\ref{app:positiondet}), establish the
commutativity of the shifted spatial transfer maps
(\ref{app:commuting_spatial_transfer})
and discuss the contour deformations and matching
of the different asymptotic regimes
(\ref{app:asymptoticcontrols}).

In~\ref{app:comparison-stw} we compare
our approach and results with those of
Saenz, Tracy and Widom \cite{STW2022}.
While both approaches involve closely related
Gaudin--Izergin--Korepin-type determinants,
they differ substantially in their organization
of the many-body problem. In particular, our results
show that the cubic saddle identified in
\cite{STW2022} governs rare-particle fluctuations
rather than the typical position of the
leftmost particle. We discuss the implications
for their conjectured asymptotic representation
and provide a counterexample to the supplementary
factorization assumption made therein.

\clearpage

\clearpage

\section{The model}
\label{sec:model}
We consider the spin-$1/2$ XXZ Hamiltonian on the infinite lattice
\begin{equation}
\op{H}=\sum_{x \in \mathbb{Z}} h_{x, x+1}, \qquad h_{x, x+1}= \sigma_x^1{\sigma}_{x+1}^1+{\sigma}_x^2{\sigma}_{x+1}^2
 +\Delta {\sigma}_x^3{\sigma}_{x+1}^3,
 \label{eq:H_def2}
\end{equation}
where $\Delta \in \mathbb{R}$ is the anisotropy.  Pauli matrices $\sigma^i_x$ act non-trivially on the local Hilbert space at site $x$ with the basis $\{\ket \uparrow_x, \ket \downarrow_x\}$.  
For $\Delta = 0$, the model \eqref{eq:H_def2} reduces to the XX chain and can be solved using free-fermion techniques; see~\ref{app:XX}. 
The time evolution of an operator $O$ is given by the conjugation
\begin{equation}
O(t) = e^{\ii H t}O e^{-\ii H t}.
\end{equation}
The Hamiltonian \eqref{eq:H_def2} commutes with the third component of total spin $S^3 = \sum_{x \in \mathbb{Z}} \sigma_x^3$ along the anisotropy axis, $\left[H, S^3 \right] = 0$, so that $S^3$ is conserved in time. Let $\varrho_\nu=
\nu|\uparrow\rangle\langle\uparrow|
+(1-\nu)|\downarrow\rangle\langle\downarrow|$
denote the one-site Bernoulli density matrix with
spin-up density $0\le\nu\le1$. We consider the dynamics of the initially bipartite density matrix of
a Bernoulli reservoir to the left of the origin, joined to the vacuum, i.e.~a state with all spins down, to the right of the origin
\begin{equation}
\rho_\nu=
\bigotimes_{x<0}(\varrho_\nu)_x
\otimes
\bigotimes_{x\ge0}\ket \downarrow_x
\bra \downarrow_x.
\label{eq:initial}
\end{equation}
We denote averages with respect to it by $\langle \bullet \rangle_\nu = \tr\left[\bullet \rho_\nu \right]$. The one-site density matrix to the left of the origin corresponds to a maximum-entropy ensemble $\varrho_\nu = e^{\mu\op{\sigma}^3}/(2\cosh\mu)$ with spin chemical potential $\mu=\frac12\log\frac{\nu}{1-\nu}\in\mathbb{R}$ for $0<\nu<1$. The endpoints $\nu=0,1$, corresponding to the limits $\mu\to \mp \infty$, describe the (global) vacuum and pure domain wall states, respectively. 
It suffices to consider $\Delta \geq 0$. The staggered rotation
$Z=\prod_{x\,{\rm odd}}\sigma_x^3$ maps
$ZH(\Delta)Z^\dagger=-H(-\Delta)$
and leaves $\rho_\nu$ and diagonal observables invariant.
Combined with time-reversal symmetry, this yields
$\langle O(t)\rangle_{\nu,\Delta}
=\langle O(t)\rangle_{\nu,-\Delta}$ for diagonal
observables $O$.\\

\noindent To specify the observable we will be interested in, consider the particle number in the right tail, i.e. at or to the right of site $x$
\begin{equation}
N_x = \sum_{y=x}^\infty n_y
\label{n_def}
\end{equation}
where $n_x = \ket{\uparrow}_x\bra{\uparrow}_x$ is the local occupation operator, and define projectors onto states with exactly $n$ particles to the right of $x-1$
\begin{equation}
\Pi_x^{[n]} = \mathds{1}_{\{N_x =n\}}.
\end{equation}
We suppress the superscript when writing the projector onto the empty right tail, i.e. $\Pi_x = \Pi_x^{[0]}$.
The probability of exactly $n$ particles to the right of $x-1$ at time $t$ is then
\begin{equation}
\mathbb{P}_n(x, t) = \langle \Pi_x^{[n]}(t) \rangle_\nu.
\label{P_def}
\end{equation}
We denote the right-ordered particle positions by $X_1(t)>X_2(t)>\ldots$.
The cumulative counting probabilities
\begin{equation}
\mathcal Q_n(x,t)
=\Pr\{N_x(t)\geq n\}
=\sum_{m=n}^\infty\mathbb P_m(x,t)
=\Pr\{X_n(t)\geq x\},
\qquad n\geq1,
\label{eq:cumulativecount}
\end{equation}
therefore give the upper-tail probabilities of the ordered
particle positions. Their complementary distribution functions
are $\Pr\{X_n(t)<x\}=1-\mathcal Q_n(x,t)$. In particular,
the probability of an empty right tail is
$\mathbb P_0(x,t)=1-\mathcal Q_1(x,t)=\Pr\{X_1(t)<x\}$.
It is convenient to encode the counting probabilities
in the counting generating function
\begin{equation}
\mathcal Z_\nu(\zeta|x,t)
=\langle\zeta^{N_x(t)}\rangle_\nu
=\sum_{n\geq0}\zeta^n\mathbb P_n(x,t),
\qquad |\zeta|\leq1,
\label{eq:countgenerating}
\end{equation}
which is the central object we aim to characterize.

\subsection{Edge count decomposition}
\label{sec:countdecomposition}
We aim to express the counting probabilities
\eqref{P_def} in terms of correlation functions
of operators with a tractable time evolution.
To this end, define the rightmost-particle remover
\begin{equation}
r_x=\Pi_x\sigma_x^-,
\label{r_def}
\end{equation}
where $\sigma_x^-=\ket{\downarrow}_x\bra{\uparrow}_x$
is the local spin annihilator. The projector
$\Pi_x$, acting after the annihilation, ensures
that the removed particle was the rightmost one.
While the action of $r_x$ is simple, its time
evolution is not. Our strategy is to construct
an \textit{extended} annihilator $a_x$ with two
properties. First, its projected action must
coincide with that of the local annihilator,
\begin{equation}
r_x=\Pi_x a_x=\Pi_x\sigma_x^-.
\label{a_def}
\end{equation}
Second, its time evolution should close within the family of extended annihilators
\begin{equation*}
a_x(t)=\sum_{y\in\mathbb Z}u_{x-y}(t)a_y,
\end{equation*}
with scalar propagation amplitudes $u_{x-y}(t)$.
The first property allows us to express the
counting probabilities in terms of the extended
annihilators, while the second makes the resulting
correlation functions amenable to calculation.
While the explicit construction of $a_x$ is postponed to Section \ref{sec:evolution}, we now note that for $y<x$ one has $\op{r}_y \op{\Pi}_x=\op{r}_y$ so that for
$x\le x_n<\cdots<x_1$,
\begin{equation}
\op{r}_{x_n}\cdots \op{r}_{x_1}
={\Pi}_{x_n}a_{x_n}\ldots a_{x_1}.
\label{eq:orderedremoval}
\end{equation}
Since $x\leq x_n$, we have
$\Pi_x\Pi_{x_n}=\Pi_x$. Applying $\Pi_x$ to
\eqref{eq:orderedremoval} therefore gives
\begin{equation*}
\Pi_x r_{x_n}\cdots r_{x_1}
=\Pi_x a_{x_n}\cdots a_{x_1}.
\end{equation*}
Removing the $n$ rightmost particles and
subsequently projecting onto the empty right
tail selects precisely those configurations
which initially contained $n$ particles in
$[x,\infty)$. Summing over their possible
positions gives\begin{equation}
\op{\Pi}_{x}^{[n]}
=\sum_{x\le x_n<\cdots<x_1}
(a_{x_n}\cdots a_{x_1})^\dagger
\op{\Pi}_x(a_{x_n}\ldots a_{x_1}).
\label{eq:countprojector}
\end{equation}
We next eliminate the projector in
\eqref{eq:countprojector} by constructing a
deformation of the inclusion--exclusion expansion.
In its usual form, the inclusion--exclusion
principle expresses counting probabilities in
terms of factorial moments of the particle number. Here we exploit the
freedom in the choice of annihilators to obtain
an analogous expansion in terms of correlations
of extended annihilators.
\begin{equation}
    \id = \Pi_x + \sum_{y=x}^\infty r_y^\dagger r_y
    = \Pi_x + \sum_{y=x}^\infty a_y^\dagger \Pi_y a_y,
    \label{id_decomp}
\end{equation}
where $r_y^\dagger r_y = n_y\Pi_{y+1} = \Pi_{y+1}-\Pi_y$.
Repeated application of \eqref{id_decomp} to the projector
in \eqref{eq:countprojector} generates products of extended
annihilators
\begin{equation}
    A_{\mathbf x,\mathbf y}(t)
    = a_{y_m}(t)\cdots a_{y_1}(t)
    a_{x_n}(t)\cdots a_{x_1}(t),
    \label{eq:Aword}
\end{equation}
where $\mathbf x=(x_1,\ldots,x_n)$ and
$\mathbf y=(y_1,\ldots,y_m)$ satisfy
\begin{equation}
    x\leq x_n<\cdots<x_1,\qquad
    x\leq y_1\leq\cdots\leq y_m.
    \label{eq:positions}
\end{equation}
While the $\mathbf x$ positions correspond to the ordered removal
of distinct particles, the $\mathbf y$ positions arise from
successive decompositions of the tail projector and are therefore
only weakly ordered.
We introduce the positive counting coefficients
\begin{equation}
    C_{n,m}(x,t)
    = \sum_{\mathbf x,\mathbf y}
    \langle A_{\mathbf x,\mathbf y}^\dagger(t)
    A_{\mathbf x,\mathbf y}(t)\rangle_\nu
    \label{eq:Cnm}
\end{equation}
and the remainders
\begin{equation}
    \mathcal E_{n,m}(x,t)
    = \sum_{\mathbf x,\mathbf y}
    \langle A_{\mathbf x,\mathbf y}^\dagger(t)
    \Pi_{y_m}(t) A_{\mathbf x,\mathbf y}(t)\rangle_\nu,
\end{equation}
where for $m=0$ the projector $\Pi_{y_m}$ is understood
to be $\Pi_x$, so that $\mathcal E_{n,0}(x,t)=\mathbb P_n(x,t)$
by \eqref{eq:countprojector}. Applying \eqref{id_decomp}
to the projector in $\mathcal E_{n,m}$ gives the recursion
\begin{equation}
    \mathcal E_{n,m}(x,t) = C_{n,m}(x,t)-\mathcal E_{n,m+1}(x,t).
\end{equation}
Iterating this relation $r$ times yields the counting expansion
\begin{equation}
    \mathbb P_n(x,t)
    = \sum_{m=0}^{r-1}(-1)^m C_{n,m}(x,t)
    + (-1)^r \mathcal E_{n,r}(x,t).
    \label{P_decomp_C}
\end{equation}
Since $0\leq\Pi_{y_r}(t)\leq\id$, the remainder satisfies
the bound
\begin{equation}
    0\leq \mathcal E_{n,r}(x,t)\leq C_{n,r}(x,t).
    \label{eq:remainderbound}
\end{equation}
In particular, successive truncations of the expansion
bound the counting probability from below and above,
\begin{equation}
    \sum_{m=0}^{2r-1}(-1)^m C_{n,m}(x,t)
    \leq \mathbb P_n(x,t)
    \leq \sum_{m=0}^{2r}(-1)^m C_{n,m}(x,t).
    \label{eq:countbonferroni}
\end{equation}
The expansion thus retains the alternating structure
and the analogue of the Bonferroni inequalities of the usual
inclusion--exclusion principle, irrespective of the
choice of annihilators satisfying \eqref{a_def}.
While the decomposition \eqref{P_decomp_C} holds for
both local and extended annihilators, the individual
coefficients $C_{n,m}$ depend on the choice of annihilators.
For local annihilators, a configuration with $N\geq n$
particles in the right tail contributes
$\binom{N}{n}\binom{N-n}{m}$, corresponding to the choice
of $n$ particles followed by a choice of $m$ additional
particles so that
\begin{equation}
C_{n,m}^{\rm loc}(x,t)
=\binom{n+m}{n}
\left\langle\binom{N_x(t)}{n+m}\right\rangle_\nu.
\end{equation}
The alternating sum over $m$ eliminates configurations
with more than $n$ particles by the inclusion--exclusion
identity
\begin{equation}
\binom{N}{n}\sum_{m=0}^{N-n}(-1)^m
\binom{N-n}{m}=\delta_{N,n}.
\end{equation}
The decomposition \eqref{P_decomp_C} in terms of extended
annihilators can thus be viewed as a deformation of the
inclusion--exclusion expansion, in which the factorial
moments are replaced by coefficients amenable to exact
time evolution. As we show in Section~\ref{sec:asymptotics},
the factorial-moment structure is recovered asymptotically
at the edge.

\section{Extended annihilators and their time evolution}
\label{sec:evolution}

We now construct the extended annihilators introduced
in Section~\ref{sec:model}. The construction uses a
product of two six-vertex $R$-matrices at the fusion
separation, whose auxiliary singlet sector provides
a transparent propagation channel. We first establish
the required projected action \eqref{a_def} and
subsequently use the Yang--Baxter equation to derive
a linear time evolution of the extended annihilators.

\subsection{Folded vertex}
\label{sec:folded}
We start the construction with the $R$-matrix of the six-vertex model, which in the canonical basis $\{\ket{\uparrow\uparrow}, \ket{\uparrow\downarrow}, \ket{\downarrow\uparrow}, \ket{\downarrow\downarrow}\}$ reads
\begin{equation}
{R}(\lambda,\eta)=
\begin{pmatrix}
\sinh(\lambda+\eta)&0&0&0\\
0&\sinh \lambda&\sinh \eta&0\\
0&\sinh \eta&\sinh \lambda&0\\
0&0&0&\sinh(\lambda+\eta)
\end{pmatrix} \in \textrm{End}(\mathbb{C}^2 \otimes \mathbb{C}^2).
\label{eq:Rmatrix}
\end{equation}
Here $\lambda$ is the spectral parameter and $\eta$ is
related to the anisotropy via $\Delta=\cosh\eta$.
By the ice rule, the $R$-matrix preserves the total
number of up spins,
$[R_{\alpha\beta}(\lambda,\eta),n_\alpha+n_\beta]=0$.
The construction exploits the fusion property of
the $R$-matrix. At the relative spectral separation
$\eta$, the matrix $R_{\alpha\beta}(\eta,\eta)$
annihilates the auxiliary singlet. For generic
anisotropy the singlet constitutes its entire kernel.
The Yang--Baxter equation then implies that the product
$R_{\alpha x}(\lambda+\eta,\eta)R_{\beta x}(\lambda,\eta)$
preserves the auxiliary singlet sector. Normalizing
its action in this sector to unity, we define the
folded vertex
\begin{equation}
    V_{\alpha\beta;x}(\lambda)
    =
    \frac{
        R_{\alpha x}(\lambda+\eta,\eta)
        R_{\beta x}(\lambda,\eta)
    }{
        \sinh\lambda\,\sinh(\lambda+2\eta)
    }
    \in\textrm{End}(\mathbb C^4_{\rm aux}
    \otimes\mathbb C^2_x).
    \label{eq:V}
\end{equation}
The subscripts $\alpha,\beta$ label the two auxiliary
spaces; we suppress them in what follows and write
$V_x(\lambda)$. The folded vertex inherits particle
number conservation from the constituent $R$-matrices,
$[V_x(\lambda),n_\alpha+n_\beta+n_x]=0$.\\

\noindent In the following, we use a reparametrization of the spectral variable 
\begin{equation}
z = z(\lambda) = \sinh (\lambda + \eta)/\sinh \lambda \label{z_def}
\end{equation}
and introduce the functions
\begin{equation}
d(z)=2\Delta z-1,\qquad g(z)=-\sqrt{1-2\Delta z+z^2}.
\label{eq:spectralcoordinates}
\end{equation}
Throughout the manuscript, the isotropic limit $\Delta\to1$
is taken by sending $\eta\to0$ with the rescaled spectral
parameter $u=\lambda/\eta$ fixed. In this limit,
\begin{equation}
R_{\rm XXX}(u)
=\lim_{\eta\to0}\frac{R(\eta u,\eta)}{\sinh\eta}
=u\mathds{1}+P,
\qquad
z=\frac{u+1}{u},
\end{equation}
where $P$ is the permutation operator. The corresponding
normalized folded vertex is
\begin{equation}
V_{\alpha\beta;x}^{\rm XXX}(u)
=\frac{R_{{\rm XXX},\alpha x}(u+1)
R_{{\rm XXX},\beta x}(u)}{u(u+2)}.
\end{equation}
Rapidity differences and shifts are rescaled in the
same manner. Expressions written in terms of the spectral
variable $z$ can be evaluated directly at $\Delta=1$,
wherever they are regular.\\

\noindent We henceforth slightly abuse notation by using the shorthand $V(z) = V(\lambda(z))$ and introduce the  triplet and singlet subspaces of the doubled auxiliary space $\mathbb{C}^4_\textrm{aux}$
\begin{equation*}
\Big\{\underbrace{\ket+=\ket{\uparrow\uparrow},\quad \ket{0}=(\ket{\uparrow \downarrow} + \ket{ \downarrow\uparrow})/\sqrt{2},\quad
\ket-=\ket{\downarrow\downarrow}}_{\textrm{triplet}},\qquad \underbrace{\ket s=(\ket{\downarrow\uparrow}-\ket{\uparrow \downarrow})/\sqrt{2}}_{\textrm{singlet}} \Big\}.
\end{equation*}
With these conventions in place, the folded vertex is triangular in the auxiliary space 
\begin{equation}
V_x(z)=
\begin{pmatrix}
K_x(z)&0\\
\sqrt2\,g(z)\bra{S_x(z)}
+\bra{0}\bigl(\id-K_x(z)\bigr)&\id_x
\end{pmatrix}.
\label{V_tri}
\end{equation}
where the triplet propagation matrix has one-site operator entries
\begin{equation}
{K}_x(z)=\frac{z}{d(z)}
\begin{pmatrix}
\id_x-n_x+d(z)n_x & \sqrt2\,g(z)\sigma_x^- &0\\
\sqrt2\,g(z)\Delta\sigma_x^+ &z\id_x
 &\sqrt2\,g(z)\Delta\sigma_x^-\\
0&\sqrt2\,g(z)\sigma_x^+&d(z)(\id_x-n_x)+n_x
\end{pmatrix},
\label{eq:K}
\end{equation}
and the conversion bra in the triplet-to-singlet sector
\begin{equation}
\bra{S_x(z)}
=\frac{\sigma_x^+}{d(z)}\bra{+}
+\frac{\sqrt2\,g(z)}{d(z)}n_x\bra{0}
+\sigma_x^-\bra{-}.
\label{eq:S}
\end{equation}
The folded vertex has three properties that are
central to the construction of the extended
annihilators. First, its triangular form
\eqref{V_tri} implies that the auxiliary singlet
is transparent
\begin{equation}
    V_x(z)\ket{s}\otimes\ket{\phi}_x
    =\ket{s}\otimes\ket{\phi}_x,
    \label{eq:transparent}
\end{equation}
for any $\ket{\phi}_x\in\mathbb C^2_x$.
Second, the triplet propagation matrix vanishes
at the origin of the spectral plane
\begin{equation*}
    K_x(z)=O(z),
\end{equation*}
while the conversion bra $\bra{S_x(z)}$ is analytic
in the vicinity of $z=0$. Finally, the incoming
auxiliary state $\ket{-}$ propagates through
an empty physical site with scalar weight $z$
\begin{equation}
    V_x(z)\ket{-}\otimes\ket{\downarrow}_x
    =z\ket{-}\otimes\ket{\downarrow}_x.
    \label{eq:rightvac}
\end{equation}
These properties will allow us to construct
operators with a well-defined left endpoint
and subsequently extend their right endpoint
to infinity.

\subsection{Generating function of extended annihilators}
\label{sec:extendedannihilators}

For a finite interval $[a,b]$, we define the
generating function
\begin{equation}
    G_{[a,b]}(z)
    =
    \frac{1}{\sqrt{2}\,g(z)}
    \bra{s}V_a(z)V_{a+1}(z)\cdots V_b(z)\ket{-},
\end{equation}
and subsequently take the limit
\begin{equation}
    G_b(z)=\lim_{a\to-\infty}G_{[a,b]}(z).
    \label{G_def}
\end{equation}
By the triangular structure \eqref{V_tri}, the
incoming auxiliary state $\ket{-}$ propagates
in the triplet sector until it is converted
into the singlet, after which it propagates
unchanged. The auxiliary trajectory therefore
contains precisely one triplet-to-singlet
conversion.
The second contribution to the conversion block
in \eqref{V_tri} can be summed using the
telescoping identity
\begin{equation*}
    \sum_{y=a}^b
    (\id-K_y)K_{y+1}\cdots K_b
    =\id-K_a\cdots K_b.
\end{equation*}
We therefore have
\begin{equation}
    G_{[a,b]}(z)
    =
    \sum_{y=a}^b
    \bra{S_y(z)}K_{y+1}(z)\cdots K_b(z)\ket{-}
    -
    \frac{
        \bra{0}K_a(z)\cdots K_b(z)\ket{-}
    }{\sqrt{2}\,g(z)}.
    \label{eq:sourcefinite}
    \end{equation}
Since $K_y(z)=O(z)$, the second term vanishes
at each fixed Taylor order as $a\to-\infty$.
For sufficiently small $|z|$, the sum over
conversion sites also converges, yielding
\begin{equation}
    G_b(z)=
    \sum_{y=-\infty}^b
    \bra{S_y(z)}K_{y+1}(z)\cdots K_b(z)\ket{-}.
    \label{eq:exitsum}
\end{equation}
This single-conversion expansion is illustrated
in Fig.~\ref{fig:singleconversion}. Since the product of vertices in Eq.~\eqref{G_def} conserves the number of up spins while the incoming boundary state $\ket -$ has one fewer up spin than the outgoing boundary state $\bra {s}$, the generating function $G_b(z)$ acts as a lowering operator of the total spin 
\begin{equation}
[\sum_{y\leq b} n_y, G_b(z) ] = -G_b(z), \qquad G_b(z) \ket \emptyset = 0,
\end{equation}
where $\ket \emptyset = \bigotimes_{x\in \mathbb{Z}} \ket \downarrow_x$ is the vacuum. This motivates the definition of (regularized) operators $a^{(b)}_x$ as coefficients in the Taylor expansion of $G_b(z)$ 
\begin{equation}
a^{(b)}_x
=\oint_\Gamma\frac{\dd z}{2\pi\ii z}\,z^{x-b}{G_b}(z) \quad \textrm{for } x \leq b
\label{eq:ax}
\end{equation}
where $\Gamma$ is a sufficiently small counterclockwise
circle around zero. The spectral coefficient fixes
the left endpoint of the operator since a
conversion at site $y$ requires propagation through
$b-y$ active vertices. Since $K_y(z)=O(z)$, its
contribution to \eqref{eq:exitsum} starts at order
$z^{b-y}$. The coefficient of $z^{b-x}$ therefore
receives contributions only from sites $y\geq x$,
implying
\begin{equation}
    \supp a_x^{(b)}\subseteq[x,b].
    \label{a_supp}
\end{equation}
The right endpoint, by contrast, can be extended
through the vacuum without changing the operator.
By the vacuum propagation property \eqref{eq:rightvac},
for $b'>b\geq x$ we have
\begin{equation}
    G_{b'}(z)\Pi_{b+1}
    =z^{b'-b}G_b(z)\Pi_{b+1},
\end{equation}
and hence
\begin{equation}
    a_x^{(b')}\Pi_{b+1}
    =a_x^{(b)}\Pi_{b+1}.
    \label{eq:coefficientstabilization}
\end{equation}
Thus, the extracted operators stabilize once $b$ is to the right of the rightmost particle, and we can send the endpoint to infinity
\begin{equation}
a_x=\lim_{b\to\infty}a_x^{(b)},
\end{equation}
where the limit is well-defined on states with finitely many particles to the right of $x$. 
It remains to demonstrate that the projected action of $a_x$ removes the rightmost particle, see Eq.~\eqref{a_def}.
From the explicit forms \eqref{eq:K} and \eqref{eq:S} we have the relations
\begin{equation}
\bra\downarrow_x\bra{S_x(z)}=(0,0,\bra\uparrow_x),\qquad
\bra{-}\otimes\bra\downarrow_x\,{K}_x(z)
=z\bra{-}\otimes\bra\downarrow_x.
\label{eq:localvacrow}
\end{equation}
Applying them to the decomposition \eqref{eq:exitsum} we find
\begin{equation}
\bra{\emptyset}G_b(z)=\sum_{y=-\infty}^{b}z^{b-y}\bra y,
\label{eq:vacrow}
\end{equation}
where $\ket y=\op{\sigma}_y^+\ket{\emptyset}$. Extraction of the corresponding coefficient via Eq.~\eqref{eq:ax} then gives
\begin{equation}
\bra{\emptyset}a_x^{(b)}=\bra x.
\label{eq:coefficientrow}
\end{equation}
Since $a_x^{(b)}$ is supported on $[x,b]$,
Eq.~\eqref{eq:coefficientrow} fixes its matrix
element with the vacuum on this interval
\begin{equation*}
    \left(
        \bigotimes_{\ell=x}^b\bra{\downarrow}_\ell
    \right)a_x^{(b)}
    =
    \bra{\uparrow}_x
    \otimes
    \left(
        \bigotimes_{\ell=x+1}^b\bra{\downarrow}_\ell
    \right).
\end{equation*}
Projecting onto the empty right tail therefore
gives $\Pi_x a_x^{(b)}=\Pi_x\sigma_x^-$.
Taking $b\to\infty$ using
\eqref{eq:coefficientstabilization}, we obtain
the required projected action
\begin{equation}
    \Pi_x a_x=\Pi_x\sigma_x^-.
    \label{eq:extractionproved}
\end{equation}
The identity holds independently of the
configuration of particles to the left of $x$
and is therefore not restricted to the
one-particle sector.

\paragraph{Relation to the Jordan--Wigner transformation.}
The extended annihilators constructed above reduce to
Jordan--Wigner fermions at the free-fermion point
$\Delta=0$. Indeed, the local matrices
\eqref{eq:K} and \eqref{eq:S} then satisfy
$K_x(z)\ket-=z(1-2n_x)\ket-$ and
$\langle S_x(z)\ket-=\sigma_x^-$.
The single-conversion expansion \eqref{eq:exitsum}
therefore simplifies to
\begin{equation}
G_b(z)\big|_{\Delta=0}
=\sum_{y\le b}z^{b-y}\sigma_y^-
\prod_{\ell=y+1}^b(1-2n_\ell).
\label{eq:JWfreeG}
\end{equation}
Extracting the coefficient as in \eqref{eq:ax} gives
\begin{equation}
a_x^{(b)}\big|_{\Delta=0}
=\sigma_x^-\prod_{\ell=x+1}^b(1-2n_\ell),
\qquad
a_x\big|_{\Delta=0}
=\sigma_x^-\prod_{\ell>x}(1-2n_\ell).
\label{eq:JWfreeax}
\end{equation}
which is precisely the right-oriented Jordan--Wigner transformation,
with the parity string extending towards the empty
right half-chain.
For $\Delta\ne0$, propagation through the active
auxiliary sector allows additional transitions,
producing interaction-dependent many-body terms.
For example, the first nontrivial coefficient is
\begin{equation}
a_x^{(x+1)}
=\sigma_x^-(1-2n_{x+1})
+2\Delta n_x\sigma_{x+1}^-.
\label{eq:JWdeformation}
\end{equation}
The extended annihilators can thus be understood
as an interacting deformation of the Jordan--Wigner
transformation. While they retain the projected
removal property \eqref{eq:extractionproved},
their algebra is modified by the interactions.
In Section~\ref{sec:static_correlations} we show
that the canonical fermionic anticommutation
relations are replaced by a spectral exchange
relation \eqref{eq:W_exchange}. Remarkably, despite
this deformation, the time evolution of the
extended annihilators retains a one-particle form,
as we demonstrate next.

\subsection{Yang--Baxter time evolution}
\label{sec:annihilatorevolution}

The simple time evolution of the extended annihilators
$a_x$ will follow from the Yang--Baxter equation satisfied by the
$R$-matrix \eqref{eq:Rmatrix}
\begin{equation}
R_{x,x+1}(\mu-\lambda) R_{\alpha x}(\mu)R_{\alpha,x+1}(\lambda)
=R_{\alpha,x+1}(\lambda)R_{\alpha x}(\mu)
R_{x,x+1}(\mu-\lambda)
\label{eq:fundamentalYBforV}
\end{equation}
which intertwines the two physical spaces and directly extends to the folded vertex \eqref{eq:V} by
application to both auxiliary spaces
\begin{equation}
R_{x,x+1}(\mu-\lambda)V_x(\mu)V_{x+1}(\lambda)
=V_{x+1}(\lambda)V_x(\mu)R_{x,x+1}(\mu-\lambda).
\label{eq:foldedRLL}
\end{equation}
Multiplying \eqref{eq:foldedRLL} with the two-body permutation
$P_{x,x+1}$ and normalizing, we obtain
the braid form of the folded Yang--Baxter relation
\begin{equation}
\check R_{x,x+1}(\epsilon)V_x(\mu)V_{x+1}(\lambda)
=V_x(\lambda)V_{x+1}(\mu)\check R_{x,x+1}(\epsilon),
\label{eq:foldedbraidYB}
\end{equation}
where $\epsilon=(\mu-\lambda)/(2\sinh\eta)$ and the
normalized braid form of the $R$-matrix is
\begin{equation}
\check R_{x,x+1}(\epsilon)
=\frac{e^{-\Delta\epsilon}}{\sinh\eta}\,
P_{x,x+1}R_{x,x+1}(2\sinh\eta\,\epsilon,\eta).
\label{eq:braidexpansion}
\end{equation}
The normalization in \eqref{eq:braidexpansion} is chosen to
match the Hamiltonian \eqref{eq:H_def2} at linear order
\begin{equation}
\check R_{x,x+1}(\epsilon)
=\id+\epsilon h_{x,x+1}+O(\epsilon^2).
\end{equation}
To differentiate \eqref{eq:foldedbraidYB}, set
$\mu=\lambda_0+\epsilon\sinh\eta$ and
$\lambda=\lambda_0-\epsilon\sinh\eta$, with
$z=z(\lambda_0)$. The parametrization \eqref{z_def}
obeys
$\sinh\eta\,\dd z/\dd\lambda
=-(1-2\Delta z+z^2)$, so
\begin{equation*}
z(\mu)=z-\epsilon c(z)+O(\epsilon^2),\qquad
z(\lambda)=z+\epsilon c(z)+O(\epsilon^2)
\end{equation*}
with $ c(z)=1-2\Delta z+z^2$.
Differentiating the relation \eqref{eq:foldedbraidYB} with respect to $\epsilon$ at
$\epsilon=0$ now gives the local Sutherland relation
\begin{equation}
[h_{x,x+1},V_x(z)V_{x+1}(z)]
=2c(z)
\bigl[
(\partial_z V_x(z))V_{x+1}(z)
-V_x(z)\partial_z V_{x+1}(z)
\bigr].
\label{eq:sutherland}
\end{equation}
The relation \eqref{eq:sutherland} naturally telescopes.
Let $\mathcal M_{[a,b]}(z)=V_a(z)\cdots V_b(z)$ and
$H_{[a,b]}=\sum_{x=a}^{b-1}h_{x,x+1}$.
Summing the local relation \eqref{eq:sutherland} gives
\begin{equation}
[H_{[a,b]},\mathcal M_{[a,b]}(z)]
=2c(z)
\bigl[
(\partial_z V_a(z))\mathcal M_{[a+1,b]}(z)
-\mathcal M_{[a,b-1]}(z)\partial_z V_b(z)
\bigr].
\label{eq:telescopingYB}
\end{equation}
Taking the auxiliary matrix element
$\bra{s}\cdots\ket{-}$ of
\eqref{eq:telescopingYB} and dividing by
$\sqrt{2}\,g(z)$ gives the commutator of
$H_{[a,b]}$ with the finite-interval generating
function $G_{[a,b]}(z)$. The two boundary terms
simplify by the properties of the folded vertex
established in Section~\ref{sec:folded}.

At the left boundary, singlet transparency
\eqref{eq:transparent} implies that
$\partial_z V_a(z)$ annihilates the incoming
singlet sector. The only contributing
trajectories are therefore those that remain
in the active sector throughout the interval
$[a+1,b]$. Since each active vertex contributes
a factor of order $z$, we have
\begin{equation}
    \lim_{a\to-\infty}
    \bra{s}(\partial_z V_a(z))
    \mathcal M_{[a+1,b]}(z)\ket{-}=0
\end{equation}
at each fixed Taylor order.

At the right boundary, we restrict the incoming
physical state to the vacuum from site $b$
onwards. By \eqref{eq:rightvac}, the last
vertex then contributes a factor $z$, while
its derivative contributes unity. Consequently,
\begin{equation}
    \bra{s}\mathcal M_{[a,b-1]}(z)
    \partial_z V_b(z)\ket{-}\Pi_b
    =
    z^{-1}\bra{s}\mathcal M_{[a,b]}(z)\ket{-}\Pi_b.
\end{equation}
Taking $a\to-\infty$, the commutator thus
reduces to the projected scalar relation
\begin{equation}
    [H_{(-\infty,b]},G_b(z)]\Pi_b
    =
    -\frac{2c(z)}{z}G_b(z)\Pi_b.
    \label{eq:scalarGcommutator}
\end{equation}
Extracting the coefficient of $z^{b-x}$ using
\eqref{eq:ax} gives, for $x<b$,
\begin{equation*}
    [H_{(-\infty,b]},a_x^{(b)}]\Pi_b
    =
    -2\left(
        a_{x-1}^{(b)}+a_{x+1}^{(b)}
        -2\Delta a_x^{(b)}
    \right)\Pi_b.
\end{equation*}
On configurations with finitely many particles
to the right of $x$, the operators stabilize
once the right endpoint is taken sufficiently
far into the vacuum. Sending $b\to\infty$ and
using \eqref{eq:coefficientstabilization}, we
obtain the closed equation
\begin{equation}
    [H,a_x]
    =
    -2(a_{x-1}+a_{x+1}-2\Delta a_x).
    \label{eq:linearclosure}
\end{equation}
The Heisenberg equation for the extended
annihilators thus takes the form of a
one-particle hopping equation,
\begin{equation*}
    \partial_t a_x(t)
    =
    -2\ii\left(
        a_{x-1}(t)+a_{x+1}(t)-2\Delta a_x(t)
    \right).
\end{equation*}
Its solution is given by
\begin{equation}
    a_x(t)=
    \sum_{y\in\mathbb Z}
    \oint_\Gamma\frac{\dd z}{2\pi\ii z}\,
    z^{x-y}e^{-\ii tE(z)}a_y,
    \label{eq:fullprop}
\end{equation}
with the one-particle dispersion
\begin{equation}
    E(z)=2(z+z^{-1}-2\Delta).
    \label{eq:onedispersion}
\end{equation}
The deformation of the Jordan--Wigner transformation
therefore preserves the linear propagation of the
annihilators while modifying their algebra.
The interacting many-body dynamics is encoded
in the structure and correlations of the extended
annihilators rather than in their propagation equation.

\subsection{Contour integral representation of the counting coefficients $C_{n, m}$}
\label{sec:countingcontours}

We now use the time-evolved extended annihilators \eqref{eq:fullprop}
to express the coefficients $C_{n,m}$ \eqref{eq:Cnm} as
contour integrals. The remaining many-body information
will be contained entirely in correlations of the
generating function in the initial state.

\paragraph{Restriction to the reservoir.}
Recall that $\Pi_0$ projects onto the initially empty right half-chain.
Since the initial state $\rho_\nu$ \eqref{eq:initial} is supported on this subspace we have
$\langle O\rangle_\nu=\langle\Pi_0 O\Pi_0\rangle_\nu$.
The support and stabilization properties of $a_x$ also imply
\begin{equation}
a_x\Pi_0=
\begin{cases}
a_x^{(-1)}\Pi_0,&x<0,\\
0,&x\geq 0.
\end{cases}
\label{eq:reservoirrestriction}
\end{equation}
Here $a_x^{(-1)}$ are the coefficients of the generating function \eqref{G_def} with $b=-1$, for which we henceforth suppress the subscript, $
G_{-1}(z)=G(z)$.
Substituting \eqref{eq:reservoirrestriction} into the
scalar propagation formula \eqref{eq:fullprop} gives
\begin{align}
a_x(t)\Pi_0
&=\sum_{y<0}\oint_\Gamma
\frac{\dd z}{2\pi\ii z}\,
z^{x-y}e^{-\ii tE(z)}
a_y^{(-1)}\Pi_0
\nonumber\\
&=\oint_\Gamma\frac{\dd z}{2\pi\ii}\,
z^x e^{-\ii tE(z)}G(z)\Pi_0.
\label{eq:projectedpropagation}
\end{align}
The important feature of
\eqref{eq:projectedpropagation} is that its
right-hand side involves only operators
supported in the initially occupied half-chain.
In particular, $G(z)$ preserves the subspace
selected by $\Pi_0$, so that
\begin{equation*}
    a_x(t)\Pi_0=\Pi_0 a_x(t)\Pi_0.
\end{equation*}
The projected propagation formula can therefore
be applied successively to arbitrary products
of extended annihilators. This reduces the
calculation of dynamical correlations to
correlations of the generating functions
$G(z)$ in the initial reservoir.
Put $k=n+m$ and introduce the ordered list of positions
\begin{equation*}
(p_1,\ldots,p_k)
=(x_1,\ldots,x_n,y_1,\ldots,y_m),
\end{equation*}
with
$x\leq x_n<\cdots<x_1$ and
$x\leq y_1\leq\cdots\leq y_m$.
The operator appearing in the counting coefficients is
${A}_{\mathbf x,\mathbf y}(t)
=a_{p_k}(t)\cdots a_{p_1}(t)$, cf.~Eq.~\eqref{eq:Aword}.
Iterating the relation \eqref{eq:projectedpropagation} now yields
\begin{equation}
{A}_{\mathbf x,\mathbf y}(t)\Pi_0
=
\oint_{\Gamma^k}
\prod_{i=1}^{k}
\left[
\frac{\dd z_i}{2\pi\ii}\,
z_i^{p_i}e^{-\ii tE(z_i)}
\right]
G(z_k)\cdots G(z_1)\Pi_0.
\label{eq:wordcontour}
\end{equation}
For real $\Delta$, the Taylor coefficients of $G(z)$
are real in the canonical spin basis, so that
$[G(\overline w)]^\dagger=G^{\mathsf T}(w)$, where
$\mathsf T$ denotes transposition. To express the
adjoint product entering Eq.~\eqref{eq:Cnm}, we
introduce the static reservoir correlation
\begin{equation}
W_k(\mathbf w,\mathbf z)
=
\bigl\langle
G^{\mathsf T}(w_1)\cdots G^{\mathsf T}(w_k)
G(z_k)\cdots G(z_1)
\bigr\rangle_\nu,
\label{eq:Wqdef}
\end{equation}
which is analytic in the independent spectral
variables $\mathbf w=(w_1, w_2, \ldots, w_k)$ and $\mathbf z=(z_1, z_2, \ldots, z_k)$ near the origin.
 The adjoint of Eq.~\eqref{eq:wordcontour} now gives
\begin{equation}
\bigl\langle
A^\dagger_{\mathbf x,\mathbf y}(t)
A_{\mathbf x,\mathbf y}(t)
\bigr\rangle_\nu
\nonumber\\
=
\oint_{\Gamma^{2k}}
\prod_{i=1}^{k}
\left[
\frac{\dd w_i\,\dd z_i}{(2\pi\ii)^2}
(w_i z_i)^{p_i}
e^{\ii t(E(w_i)-E(z_i))}
\right]
W_k(\mathbf w,\mathbf z).
\label{eq:wordquadratic}
\end{equation}
Thus all time dependence is explicit, while the
interactions remain in the static correlation $W_k$.
The remaining sums over $\mathbf x$ and $\mathbf y$ in Eq.~\eqref{eq:Cnm}
are geometric. To evaluate them we put $u_i=w_i z_i$ and define
\begin{equation}
\Sigma_{n,m}(x;\mathbf u)
=
\sum_{\substack{x\leq x_n<\cdots<x_1\\
                 x\leq y_1\leq\cdots\leq y_m}}
\prod_{i=1}^{n}u_i^{x_i}
\prod_{j=1}^{m}u_{n+j}^{y_j}.
\label{eq:positionsum}
\end{equation}
The sums over $\mathbf x$ and $\mathbf y$
factorize. For the strictly ordered
$\mathbf x$ positions we introduce nonnegative
gaps by subtracting the minimum separation
of one lattice site between consecutive
positions. For the weakly ordered
$\mathbf y$ positions no such subtraction
is required. Owing to the opposite
ordering of the two lists, the resulting
geometric series involve prefix products
of $u_1,\ldots,u_n$ and suffix products of
$u_{n+1},\ldots,u_k$, respectively.
Summing the geometric series gives
\begin{equation}
\Sigma_{n,m}(x;\mathbf u) =
\frac{
\displaystyle
\left(\prod_{i=1}^{k}u_i\right)^x
\prod_{i=1}^{n}u_i^{\,n-i}
}{
\displaystyle
\prod_{r=1}^{n}(1-u_1\cdots u_r)
\prod_{r=n+1}^{k}(1-u_r\cdots u_k)
}.
\label{eq:Sigma}
\end{equation}
where again $k = n+m$ and empty products are understood as unity.
Combining Eqs.~\eqref{eq:wordquadratic} and
\eqref{eq:Sigma}, we obtain the exact contour
representation
\begin{equation}
C_{n,m}(x,t)
=\oint_{\Gamma^{2k}}
\prod_{i=1}^{k}
\frac{\dd w_i\,\dd z_i}{(2\pi\ii)^2}
e^{
2\ii t\sum_{i=1}^{k}
(w_i+w_i^{-1}-z_i-z_i^{-1})}
\Sigma_{n,m}(x;\mathbf u)\,
W_k(\mathbf w,\mathbf z),
\label{eq:Cnmcontour}
\end{equation}
where $k=n+m$, $u_i=w_i z_i$, and the contours
$\Gamma$ are sufficiently small counterclockwise
circles around zero, chosen within the domain
of convergence of the generating functions
and the geometric position sums.\\

\noindent Equation~\eqref{eq:Cnmcontour} separates the
counting coefficients into three contributions:
the scalar propagation phases encoding the time
evolution, the geometric position factor $\Sigma_{n,m}$
encoding the counting geometry, and the static
reservoir correlation $W_k$. The
anisotropy-dependent constant in the dispersion
\eqref{eq:onedispersion} cancels between the
bra and ket propagation phases. Consequently,
all dependence on the interactions and on the
initial reservoir filling is contained in
$W_k(\mathbf w,\mathbf z)$.\\

\noindent The original dynamical many-body problem is
therefore reduced to the evaluation of a
static correlation in a homogeneous product
state, which we undertake in the next section.

\section{Static reservoir correlations}
\label{sec:static_correlations}

We now evaluate the static reservoir correlation
$W_k(\mathbf w,\mathbf z)$ defined in \eqref{eq:Wqdef}.
Although it involves products of highly nonlocal operators,
the product structure of the initial state \eqref{eq:initial}
allows the contraction to be performed one physical site at a time.\\

\noindent The calculation proceeds in two steps. Using the Yang--Baxter
equation and singlet transparency, we first replace the
infinite-reservoir contraction by finitely many spatial
transfer columns at appropriately shifted spectral parameters.
This construction reveals the analytic structure of the
correlation and allows us to isolate its singularities.
We then use exchange relations and fusion to determine the
residues recursively from the one-pair correlation.
Together with the behavior at infinity, these properties
uniquely determine $W_k$ and lead to its determinant
representation.

\subsection{Spatial transfer and freezing}
\label{sec:spatialfreezing}

\paragraph{Spatial transfer.}
The evaluation of the reservoir correlation entails
a second folding of the tensor network.
While the folded vertex $V_x$ introduced in
Section~\ref{sec:folded} acts on a pair of auxiliary
spins, the correlation $W_k$ involves $k$ such
doubled auxiliary spaces on each of the bra and ket
branches. Contracting the physical degrees of freedom
therefore defines a spatial transfer map on a doubly
folded auxiliary space, which we represent as the
space of matrices on $(\mathbb C^4)^{\otimes k}$.
Now introduce the local product of $k$ folded vertices
\begin{equation}
\mathcal U_x(\mathbf z)
=V_x^{(k)}(z_k)\cdots V_x^{(1)}(z_1) \in \textrm{End}((\mathbb C^4)^{\otimes k} \otimes \mathbb C^2_x)
\label{eq:W_localproduct}
\end{equation}
where the superscripts distinguish independent doubled auxiliary
spaces, while all vertices act on the same physical spin at site $x$.
Contracting the product-state expectation \eqref{eq:Wqdef} one
physical site at a time defines the spatial transfer map on an
auxiliary matrix $X\in\operatorname{End}((\mathbb C^4)^{\otimes k})$,
\begin{equation}
\mathcal T_{\mathbf w,\mathbf z}[X]
=\operatorname{tr}_x\left[
\varrho_\nu \mathcal U_x^{\mathsf T}(\mathbf w)
(X\otimes\mathds{1}_x)\mathcal U_x(\mathbf z)
\right] \in \textrm{End}((\mathbb C^4)^{\otimes k} \otimes(\mathbb C^4)^{\otimes k})
\label{T_def}
\end{equation}
where $\mathcal U_x^{\mathsf T}(\mathbf w)
=[\mathcal U_x(\overline{\mathbf w})]^\dagger$.
The physical trace closes the two layers of the contraction,
as illustrated in figure~\ref{fig:spatialtransfer}(a).
In spatial transfer diagrams, contraction proceeds from left
to right. The arrows on individual folded vertices indicate
auxiliary matrix-index propagation (right to left on the ket
branch and left to right on the transposed bra branch).
With the initial auxiliary matrix
$\mathcal X_k^{[0]}=|s\rangle^{\otimes k}\langle s|^{\otimes k}$,
the infinite-reservoir contraction is
\begin{equation}
\mathcal X_k
=
\lim_{N\to\infty}
\mathcal T_{\mathbf w,\mathbf z}^{N}[\mathcal X_k^{[0]}],
\label{eq:W_fixedpoint}
\end{equation}
and the desired correlation is
\begin{equation}
W_k(\mathbf w,\mathbf z)
=
\frac{
\langle-|^{\otimes k}\mathcal X_k|-\rangle^{\otimes k}
}{
\displaystyle\prod_{i=1}^{k}2g(w_i)g(z_i)
}.
\label{eq:W_transfercontraction}
\end{equation}
The denominator accounts for the normalization of each generating
function in \eqref{G_def}. Our task is thus to evaluate the normalized
stationary matrix $\mathcal X_k$ without iterating an infinite number
of transfer columns.

\begin{figure}[htbp]
\centering
\begin{minipage}[t]{0.96\linewidth}
\centering
\resizebox{0.93\linewidth}{!}{%
\begin{tikzpicture}[x=1cm,y=1cm,font=\small]
\node[tn panel] at (0,1.15) {(a)};
\foreach \y in {0.48,0.08,-0.32,-0.72}{
  \draw[tn wire] (0.45,\y)--(5.65,\y);
  \draw[tn wire] (7.10,\y)--(12.30,\y);
}
\foreach \x/\lab/\sty in {2.00/{\mathcal T(\upsilon)}/tn bra,
  4.10/{\mathcal T(\upsilon')}/tn ket,
  8.65/{\mathcal T(\upsilon')}/tn ket,
  10.75/{\mathcal T(\upsilon)}/tn bra}{
  \node[\sty,minimum width=1.62cm,minimum height=1.62cm]
    at (\x,-0.12) {$\lab$};
}
\node at (6.38,-0.12) {$=$};
\draw[tn arrow] (1.05,-1.28)--(5.08,-1.28);
\node[tn small,anchor=north] at (3.05,-1.32) {direction of spatial contraction};
\draw[tn arrow] (7.70,-1.28)--(11.73,-1.28);
\node[tn panel] at (0,-2.15) {(b)};
\foreach \y in {-2.75,-3.15,-3.55,-3.95}{
  \draw[tn wire] (1.00,\y)--(6.40,\y);
  \draw[tn wire] (7.80,\y)--(12.88,\y);
}
\node[tn small,anchor=east] at (0.93,-3.55) {$t_a$};
\node[tn small,anchor=east] at (7.75,-3.55) {$t_a$};
\foreach \x/\lab/\sty in {2.05/{\mathcal F_b}/tn influence,
  3.70/{\mathcal F_a}/tn folded,5.35/{\mathcal F_c}/tn influence}{
  \node[\sty,minimum width=1.25cm,minimum height=1.58cm]
    at (\x,-3.35) {$\lab$};
}
\node at (7.03,-3.35) {$=$};
\draw[tn wire,draw=tnFold!90!black,line width=1.05pt] (7.80,-3.55)--(8.45,-3.55);
\node[tn folded,minimum width=0.45cm,minimum height=0.31cm,inner sep=1pt]
  at (8.16,-3.55) {$P^{\rm s}$};
\foreach \x/\lab/\sty in {9.13/{\mathcal F_a}/tn folded,
  10.62/{\mathcal F_b}/tn influence,12.11/{\mathcal F_c}/tn influence}{
  \node[\sty,minimum width=1.16cm,minimum height=1.58cm]
    at (\x,-3.35) {$\lab$};
}
\node at (13.36,-3.35) {$=0$};
\node[tn small,anchor=north] at (3.70,-4.28) {arbitrary ordering};
\node[tn small,anchor=north] at (10.55,-4.28) {matching freezing map first};

\foreach \y in {0.48,0.08,-0.32,-0.72}{
  \foreach \x in {0.83,3.05,5.27,7.48,9.70,11.92}{\tnRight{\x}{\y}}
}
\foreach \y in {-2.75,-3.15,-3.55,-3.95}{
  \foreach \x in {1.21,2.87,4.52,6.20,9.875,11.365,12.78}{\tnRight{\x}{\y}}
  \ifdim\y pt=-3.55pt\relax\else
    \tnRight{8.16}{\y}
  \fi
}
\end{tikzpicture}%
}
\end{minipage}
\caption{Commutativity and freezing in the direction of spatial
contraction. (a) Two shifted transfer columns can be interchanged;
physical traces and internal folded vertices are suppressed.
The arrows here indicate the direction of application of the
vectorized transfer map.
(b) A component with a triplet $t_a$ on auxiliary index $a$ is
annihilated by the product of freezing maps: by commutativity the
corresponding map $\mathcal F_a$ can be moved next to the input,
where it only sees the singlet component. The other maps need not
be evaluated. Here $\mathcal F_a$ is the freezing map of a single
bra or ket parameter, as in \eqref{eq:W_freezingshifts}, while the
other boxes schematically denote products of the remaining maps.}
\label{fig:freezingmechanism}
\end{figure}
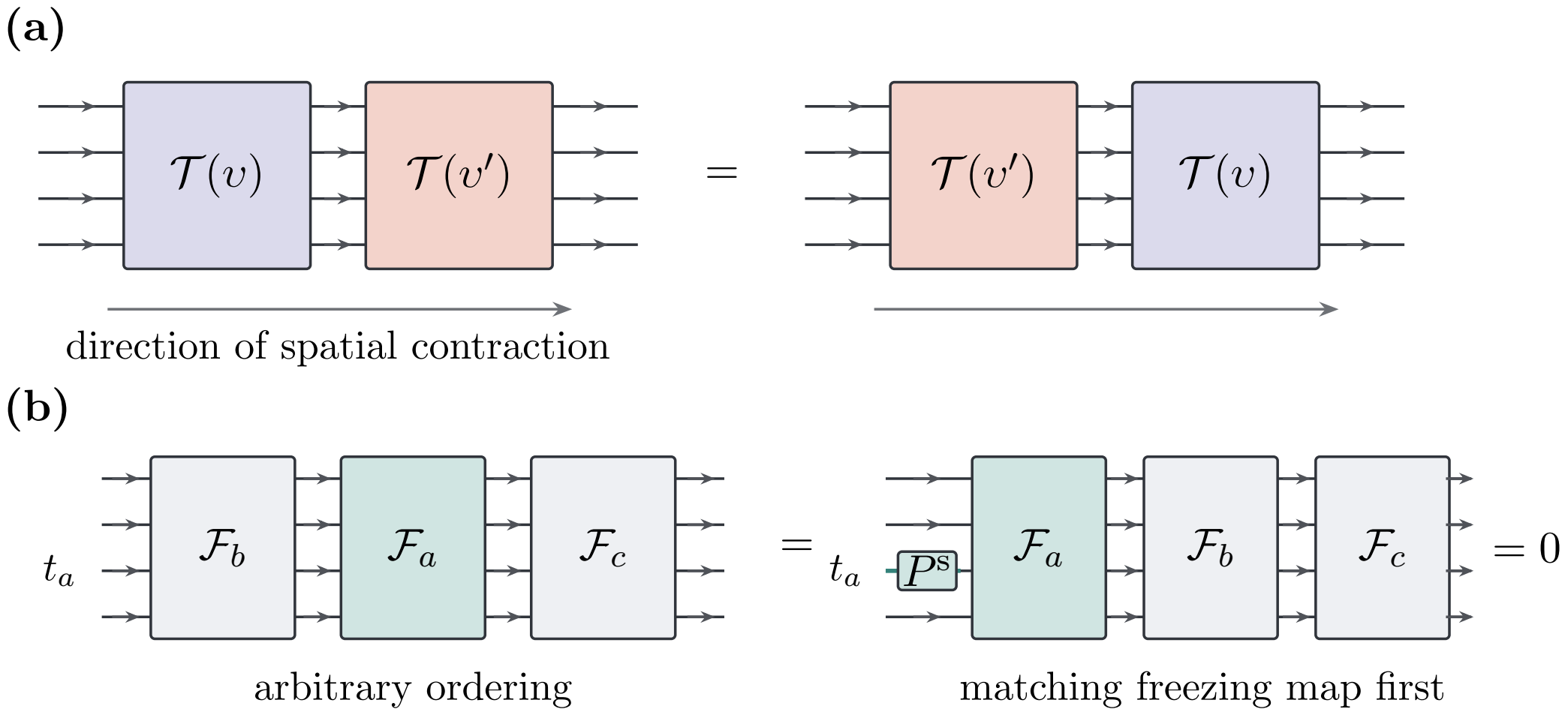

\paragraph{Commuting shifts and a common stationary matrix.}
A shift $\lambda\mapsto\lambda+\xi$ of the rapidity, with
$z=z(\lambda)$ as in \eqref{z_def}, induces the M\"obius transformation
\begin{equation}
\varphi_\upsilon(z)
=
\frac{(1+\Delta\upsilon)z-\upsilon}
{1+\upsilon(z-\Delta)},
\label{eq:W_spectralshift}
\end{equation}
where $\upsilon=\tanh\xi/\sinh\eta$. We shift the bra and ket
rapidities in opposite directions and introduce the family
\begin{equation}
\mathcal T(\upsilon)
=
\mathcal T_{\varphi_{-\upsilon}(\mathbf w),
           \varphi_\upsilon(\mathbf z)}.
\label{eq:W_shiftedtransfer}
\end{equation}
The shifted maps act on the same auxiliary space,
with the shifts entering only as spectral parameters
of the corresponding spatial transfer columns.
As shown in~\ref{app:commuting_spatial_transfer},
crossing transforms the opposite rapidity shifts in
\eqref{eq:W_shiftedtransfer} into a common spectral
shift of an inhomogeneous six-vertex transfer matrix.
The Yang--Baxter equation then implies
\begin{equation}
[\mathcal T(\upsilon),\mathcal T(\upsilon')]=0.
\label{eq:W_commuting}
\end{equation}
Since spatial contraction amounts to composition of
these maps, their columns may be interchanged, as
illustrated in figure~\ref{fig:freezingmechanism}(a).
Each column is shifted relative to the original
parameters $\mathbf w,\mathbf z$. In particular, the distinguished shifts
\begin{equation}
\upsilon_i^{(w)}
=-\frac{w_i}{1-\Delta w_i},
\qquad
\upsilon_i^{(z)}
=\frac{z_i}{1-\Delta z_i}.
\label{eq:W_freezingshifts}
\end{equation}
set the indicated bra or ket parameter to zero, respectively.
We refer to the corresponding maps as freezing maps.
By singlet transparency \eqref{eq:transparent}, every
shifted map preserves the all-singlet matrix element,
\begin{equation*}
\langle s|^{\otimes k}\mathcal T(\upsilon)[X]|s\rangle^{\otimes k}
=\langle s|^{\otimes k}X|s\rangle^{\otimes k},
\end{equation*}
since the contraction between singlet boundaries leaves only
$\tr\varrho_\nu=1$. At $\mathbf w=\mathbf z=\mathbf0$, the unshifted
map annihilates the invariant subspace
\begin{equation*}
\mathcal N=\{X:\langle s|^{\otimes k}X|s\rangle^{\otimes k}=0\},
\end{equation*}
because $K_x(0)=0$ and all folded vertices then have only singlet
output. By continuity its restriction to $\mathcal N$ remains
contractive for sufficiently small spectral parameters. The limit
\eqref{eq:W_fixedpoint} consequently exists and yields the unique
stationary matrix with all-singlet matrix element equal to unity.
The commutation relation now implies
\begin{equation*}
\mathcal T(0)[\mathcal T(\upsilon)[\mathcal X_k]]
=\mathcal T(\upsilon)[\mathcal T(0)[\mathcal X_k]]
=\mathcal T(\upsilon)[\mathcal X_k].
\end{equation*}
The matrix on the right has the same singlet normalization as
$\mathcal X_k$, so uniqueness gives
\begin{equation}
    \mathcal T(\upsilon)[\mathcal X_k]=\mathcal X_k.
    \label{eq:common_stationary}
\end{equation}
The entire family, including the freezing maps, therefore shares
the stationary matrix of the unshifted transfer.

\paragraph{Freezing and finite reconstruction.}
Let $P_i^{\rm s}$ project the $i$-th doubled auxiliary space onto
its singlet. At the freezing point the triangular vertex
\eqref{V_tri} satisfies
$P_i^{\rm s}V_x(0)=V_x(0)$ and
$V_x^{\mathsf T}(0)P_i^{\rm s}=V_x^{\mathsf T}(0)$.
A freezing map thus only sees the singlet component of its input
on the corresponding bra or ket index
\begin{align}
    \mathcal T(\upsilon_i^{(w)})[X]
    &=\mathcal T(\upsilon_i^{(w)})[P_i^{\rm s}X],
    \nonumber\\
    \mathcal T(\upsilon_i^{(z)})[X]
    &=\mathcal T(\upsilon_i^{(z)})[XP_i^{\rm s}].
    \label{eq:freezingprojections}
\end{align}
The freezing map is not itself a singlet projector; it may produce
triplet components at its output in the direction of spatial
contraction. Rather, \eqref{eq:freezingprojections} allows us to
insert the indicated singlet projection immediately before the map.

To see the effect of commutativity, decompose $X$ into
singlet and triplet sectors of its $2k$ auxiliary indices. A component
with a triplet on any one index is annihilated by the corresponding
freezing map if we apply that map first. Since the freezing maps
commute, it is annihilated by their full product in any order,
as illustrated in figure~\ref{fig:freezingmechanism}(b).
Only the all-singlet matrix element survives. Moreover, by \eqref{eq:common_stationary}, their
product acts as the identity on $\mathcal X_k$. Hence the product is a rank-one oblique projector
onto the common stationary matrix $\mathcal X_k$,
\begin{equation}
    \left[
    \prod_{i=1}^k
    \mathcal T(\upsilon_i^{(w)})
    \mathcal T(\upsilon_i^{(z)})
    \right][X]
    =
    \left(
    \langle s|^{\otimes k}X|s\rangle^{\otimes k}
    \right)\mathcal X_k.
    \label{eq:freezing_rank_one}
\end{equation}
Inserting the initial singlet matrix gives the finite reconstruction
\begin{equation}
    \mathcal X_k=
    \left[
    \prod_{i=1}^k
    \mathcal T(\upsilon_i^{(w)})
    \mathcal T(\upsilon_i^{(z)})
    \right][\mathcal X_k^{[0]}].
    \label{eq:finite_freezing}
\end{equation}
Thus $2k$ shifted columns replace the infinite homogeneous
reservoir contraction, and their order is arbitrary.
The fixed-point argument is established for sufficiently small
spectral parameters; the finite reconstruction provides the
expression to be analytically continued to the fusion poles.

\paragraph{Triangular contraction.}
The same argument applies to any subset of freezing maps, not only
to their full product. Let $I$ be a set of bra and ket indices,
$\mathcal A_I$ the product of their freezing maps, and $\mathcal P_I$
the projection of those indices onto singlets (left multiplication
by $P_i^{\rm s}$ for a bra index and right multiplication for a ket
index). Commutativity and \eqref{eq:freezingprojections} give
\begin{equation*}
\mathcal A_I=\mathcal A_I\mathcal P_I.
\end{equation*}
At any intermediate cut of the finite contraction we may therefore
project all auxiliary indices whose freezing columns lie to the
right of the cut onto singlets. Since these indices are also
singlets at the initial boundary, their vertices to the left of
the respective freezing columns are transparent and can be omitted.
The resulting triangular network is shown in
figure~\ref{fig:spatialtransfer}(b): a column contains its
freezing vertex and the active vertices of the indices frozen
earlier. For each unordered pair of spectral parameters, only
one active vertex has a shifted argument involving both.
In Section~\ref{sec:exchangefusion} we will use the freedom
to order the columns to isolate the singular part of a
selected bra--ket pair.

\subsection{The one-pair correlation}
\label{sec:onepair}

We first evaluate the one-pair correlation $W_1(w,z)$,
which will serve as the input to the higher-order calculation.
Introduce
\begin{equation}
    d_{\rm in}(w,z)=1-wz,\qquad
    p(w,z)=2\Delta wz-w-z
    \label{eq:W_denominators}
\end{equation}
and
\begin{equation}
    d_{\rm out}(w,z)
    =d_{\rm in}(w,z)+2\Delta p(w,z).
\end{equation}
Rather than explicitly evaluating the two freezing
columns, it is convenient to first determine the
singlet row of the stationary auxiliary matrix
$\mathcal X_1$ and then reconstruct the full matrix
using a single freezing shift.

\begin{figure}[htbp]
\centering
\resizebox{0.93\linewidth}{!}{%
\begin{tikzpicture}[x=1cm,y=1cm,font=\small]

\node[tn panel] at (0,1.78) {(a)};

\node[tn influence,minimum width=1.15cm,
      minimum height=1.36cm]
    (Xa) at (1.15,0) {$\mathcal X_1$};

\node[tn bra,minimum width=1.30cm]
    (Va) at (3.45,0.85) {$V^{\mathsf T}(w)$};
\node[tn ket,minimum width=1.30cm]
    (Ka) at (3.45,-0.85) {$V(z)$};

\node[tn influence,minimum width=0.80cm]
    (Ra) at (5.30,0) {$\varrho_\nu$};

\draw[tn wire]
    (Xa.north)--(1.15,0.85)--(Va.west);
\draw[tn wire]
    (Xa.south)--(1.15,-0.85)--(Ka.west);

\draw[tn wire,draw=tnFold!85!black]
    (Va.east)--(4.66,0.85);
\node[tn small,anchor=west]
    at (4.66,0.85) {$s$};

\draw[tn wire]
    (Ka.east)--(4.94,-0.85);

\draw[tn wire]
    (Ka.north)--(Va.south);

\draw[tn wire]
    (Va.north)--(3.45,1.49)
    --(5.30,1.49)--(Ra.north);

\draw[tn wire]
    (Ra.south)--(5.30,-1.49)
    --(3.45,-1.49)--(Ka.south);

\draw[tn arrow]
    (3.45,-0.16)--(3.45,0.16);

\node at (6.35,0) {$=$};

\node[tn influence,minimum width=1.15cm,
      minimum height=1.36cm]
    (Xb) at (7.55,0) {$\mathcal X_1$};

\draw[tn wire,draw=tnFold!85!black]
    (Xb.north)--(7.55,0.85)--(8.47,0.85);

\node[tn small,anchor=west]
    at (8.47,0.85) {$s$};

\node[tn ket,minimum width=1.65cm]
    (Kb) at (10.05,-0.85)
    {$\langle V(z)\rangle_\nu$};

\draw[tn wire]
    (Xb.south)--(7.55,-0.85)--(Kb.west);
\draw[tn wire]
    (Kb.east)--(11.35,-0.85);

\node[tn small,anchor=north]
    at (3.45,-1.78)
    {Stationary transfer column};

\node[tn small,anchor=north]
    at (9.35,-1.78)
    {Singlet transparency};

\foreach \x in {2.05,4.43,8.12}{\tnRight{\x}{0.85}}
\foreach \x in {2.05,4.52,8.32,11.10}{\tnLeft{\x}{-0.85}}
\tnRight{4.40}{1.49}
\tnDown{5.30}{0.92}
\tnDown{5.30}{-0.92}
\tnLeft{4.40}{-1.49}
\tnUp{3.45}{1.34}
\tnUp{3.45}{-1.34}


\begin{scope}[yshift=-5.0cm]

\node[tn panel] at (0,1.82) {(b)};

\node[tn small] (s) at (0.85,0.85) {$s$};

\node[tn influence,minimum width=1.05cm]
    (omega) at (0.85,-0.85) {$\bra{\omega_\nu}$};

\node[tn folded,minimum width=1.42cm]
    (Vf) at (3.45,0.85) {$V^{\mathsf T}(0)$};

\node[tn ket,minimum width=1.42cm]
    (Kf) at (3.45,-0.85) {$V(z_*)$};

\node[tn influence,minimum width=0.80cm]
    (Rf) at (5.30,0) {$\varrho_\nu$};

\draw[tn wire,draw=tnFold!85!black]
    (s.east)--(Vf.west);

\draw[tn wire]
    (omega.east)--(Kf.west);

\draw[tn wire]
    (Vf.east)--(4.72,0.85);

\node[tn small,anchor=west]
    at (4.72,0.85) {$-$};

\draw[tn wire]
    (Kf.east)--(4.72,-0.85);

\node[tn small,anchor=west]
    at (4.72,-0.85) {$-$};

\draw[tn wire]
    (Kf.north)--(Vf.south);

\draw[tn wire]
    (Vf.north)--(3.45,1.49)
    --(5.30,1.49)--(Rf.north);

\draw[tn wire]
    (Rf.south)--(5.30,-1.49)
    --(3.45,-1.49)--(Kf.south);

\draw[tn arrow]
    (3.45,-0.16)--(3.45,0.16);

\node[tn small,anchor=north]
    at (3.45,-1.78)
    {Freezing shift $\upsilon^{(w)}$};

\node at (6.35,0) {$=$};

\node[tn bra,minimum width=2.90cm]
    (B) at (9.25,0.85)
    {$\bigl[\bra{s}V(0)\ket{-}\bigr]^{\mathsf T}$};

\node[tn ket,minimum width=2.90cm]
    (K) at (9.25,-0.85)
    {$\bra{\omega_\nu}V(z_*)\ket{-}$};

\node[tn influence,minimum width=0.80cm]
    (R) at (11.60,0) {$\varrho_\nu$};

\draw[tn wire]
    (K.north)--(B.south);

\draw[tn wire]
    (B.north)--(9.25,1.49)
    --(11.60,1.49)--(R.north);

\draw[tn wire]
    (R.south)--(11.60,-1.49)
    --(9.25,-1.49)--(K.south);

\draw[tn arrow]
    (9.25,-0.16)--(9.25,0.16);

\node[tn small,anchor=north]
    at (9.25,-1.78)
    {One-site physical contraction};

\foreach \x in {2.02,4.44}{\tnRight{\x}{0.85}}
\foreach \x in {2.02,4.44}{\tnLeft{\x}{-0.85}}
\foreach \x/\xr in {3.45/5.30,9.25/11.60}{
  \tnRight{(\x+\xr)/2}{1.49}
  \tnDown{\xr}{0.92}
  \tnDown{\xr}{-0.92}
  \tnLeft{(\x+\xr)/2}{-1.49}
  \tnUp{\x}{1.34}
  \tnUp{\x}{-1.34}
}

\end{scope}
\end{tikzpicture}%
}
\caption{Evaluation of the one-pair correlation.
(a) Contracting the stationary auxiliary matrix
with a singlet on the bra index makes the bra
vertex transparent. The remaining contraction
determines the singlet row $\bra{\omega_\nu}$
as the normalized left fixed vector of the
averaged ket vertex.
(b) Freezing the bra parameter reduces the
auxiliary input to the factorized matrix
$\ket{s}\bra{\omega_\nu}$, while simultaneously
shifting the ket parameter to $z_*$.
Contracting the output auxiliary indices with
the triplet state $\ket{-}$ leaves a product
of two physical operators traced against the
one-site reservoir density matrix.}
\label{fig:onepairfreezing}
\end{figure}
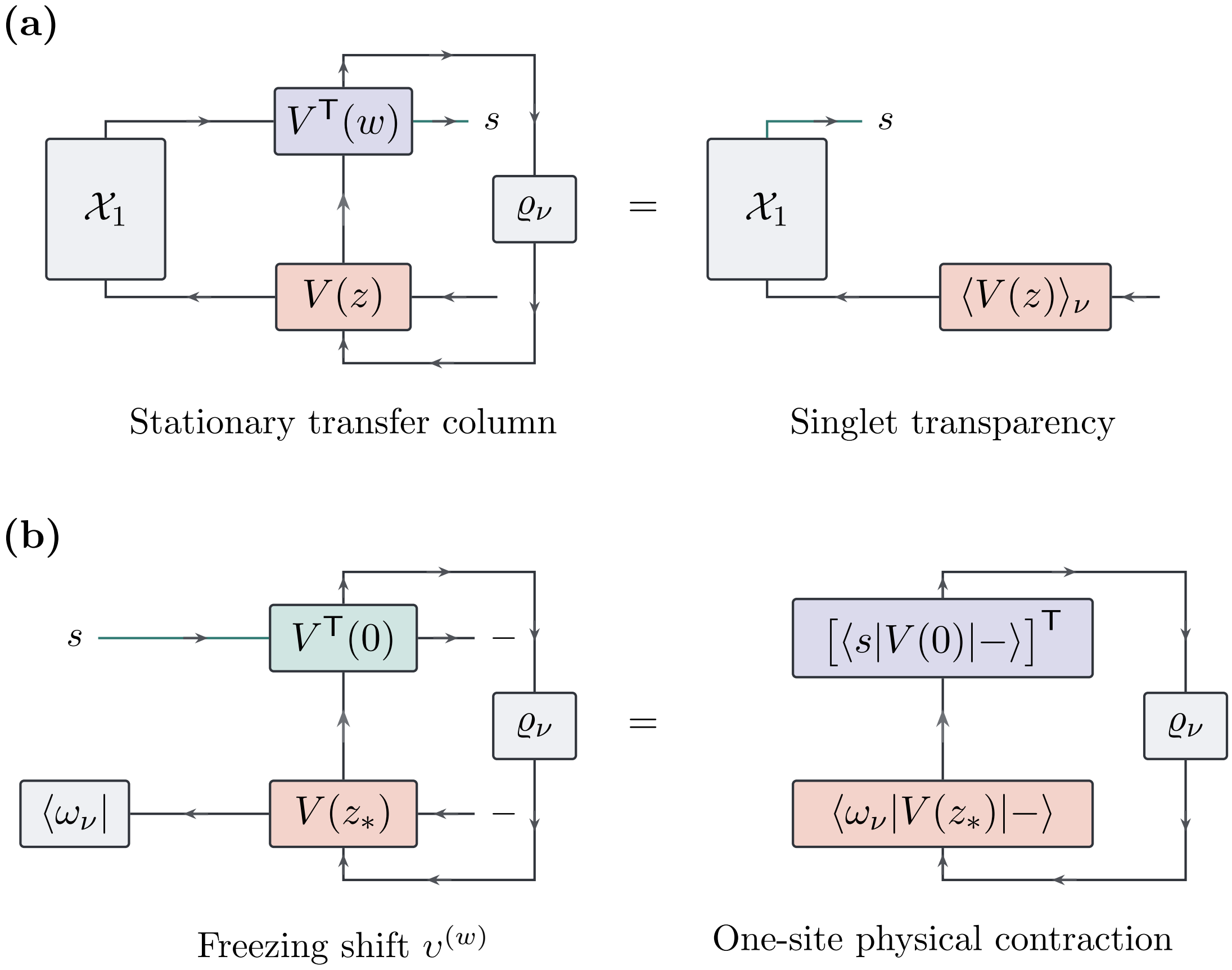

\paragraph{Singlet row.}
Contracting the stationary equation for $\mathcal X_1$
with $\bra{s}$ on the bra auxiliary space, the
corresponding folded vertex becomes transparent.
The physical trace then involves only the ket vertex;
see figure~\ref{fig:onepairfreezing}(a).
We thus obtain
\begin{equation*}
    \bra{s}\mathcal X_1
    =
    \bra{s}\mathcal X_1
    \langle V_x(z)\rangle_\nu.
\end{equation*}
The singlet row is therefore a normalized left fixed
vector of the one-site averaged vertex. This vector is
unique near $z=0$, where the triplet block of the averaged
vertex is contractive.
In the triplet--singlet basis of Section~\ref{sec:folded},
the normalized left fixed vector is given by
\begin{equation}
    \bra{\omega_\nu}
    =\bra{s}+(1-2\nu)\bra{0},
    \qquad
    \bra{\omega_\nu}\langle V_x(z)\rangle_\nu
    =\bra{\omega_\nu},
    \label{eq:W_onefixedvector}
\end{equation}
as follows directly from Eqs.~\eqref{V_tri},
\eqref{eq:K} and \eqref{eq:S}.
Since $\bra{\omega_\nu}s\rangle=1$, the normalization
of the stationary auxiliary matrix fixes
\begin{equation*}
    \bra{s}\mathcal X_1=\bra{\omega_\nu}.
\end{equation*}
In particular, the singlet row depends only on the
reservoir filling and is independent of both spectral
parameters.

\paragraph{Reconstruction by freezing.}
We now freeze the bra vertex $V_x^{\mathsf T}(w)$
of the spatial transfer map using the shift
$\upsilon^{(w)}$ of Eq.~\eqref{eq:W_freezingshifts},
for which $\varphi_{-\upsilon^{(w)}}(w)=0$.
The spectral parameter of the ket vertex
$V_x(z)$ simultaneously becomes
\begin{equation}
    z_*=\varphi_{\upsilon^{(w)}}(z)
    =-\frac{p(w,z)}{d_{\rm in}(w,z)}.
\end{equation}
By the common stationarity \eqref{eq:common_stationary},
the stationary matrix $\mathcal X_1$ is invariant
under the shifted transfer map $\mathcal T_{0,z_*}$.
Since $V_x(0)$ has only singlet output, the bra
vertex $V_x^{\mathsf T}(0)$ projects the input
auxiliary matrix onto its singlet row.
Consequently, in applying the shifted transfer map
to $\mathcal X_1$, we may replace the latter by
$P^{\rm s}\mathcal X_1=\ket{s}\bra{\omega_\nu}$.
As the singlet row has already been determined,
this allows us to reconstruct the entire stationary
matrix from
\begin{equation}
    \mathcal X_1
    =
    \mathcal T_{0,z_*}
    [\ket{s}\bra{\omega_\nu}].
    \label{eq:W_onefreezing}
\end{equation}
The infinite-reservoir contraction has thus been
reduced to a single physical-site contraction
with factorized auxiliary input; see
figure~\ref{fig:onepairfreezing}(b).

\paragraph{Evaluation of the physical contraction.}
To extract $W_1$, we contract the output
auxiliary indices with the triplet state $\ket{-}$.
Only two physical operator matrix elements of
the folded vertex are required,
\begin{align}
    \bra{s}V_x(0)\ket{-}
    &=-\sqrt{2}\,\sigma_x^-,
    \nonumber\\
    \bra{\omega_\nu}V_x(z)\ket{-}
    &=\sqrt{2}\,g(z)
    \left(1-\frac{2\nu\Delta z}{d(z)}\right)
    \sigma_x^-,
    \label{eq:W_oneelements}
\end{align}
where $d(z)$ and $g(z)$ are given in
Eq.~\eqref{eq:spectralcoordinates}.
Using $\langle\sigma_x^+\sigma_x^-\rangle_\nu=\nu$
in the physical contraction shown in
figure~\ref{fig:onepairfreezing}(b) gives
\begin{equation}
    \bra{-}\mathcal X_1\ket{-}
    =
    -2\nu g(z_*)
    \left(1-\frac{2\nu\Delta z_*}{d(z_*)}\right).
    \label{eq:W_onecontraction}
\end{equation}
For the subsequent fusion analysis it is useful to
record the full stationary auxiliary matrix.
Evaluating the reconstruction formula
\eqref{eq:W_onefreezing} in the ordered basis
$(\ket{+},\ket{0},\ket{-},\ket{s})$ gives
\begin{equation}
\mathcal X_1=
\begin{pmatrix}
A_+ & 0 & 0 & 0\\
0 & A_0 & 0 & 1-2\nu\\
0 & 0 & A_- & 0\\
0 & 1-2\nu & 0 & 1
\end{pmatrix},
\label{eq:W_onepairmatrix}
\end{equation}
where, abbreviating $g_*=g(z_*)$ and $d_*=d(z_*)$,
\begin{equation}
A_+=\frac{2(1-\nu)g_*}{d_*}
       (1-2\nu\Delta z_*), \quad
A_0=1-\frac{4\nu(1-\nu)z_*^2}{d_*},\quad
A_-=-2\nu g_*
       \left(1-\frac{2\nu\Delta z_*}{d_*}\right).
\end{equation}
In particular, the spectral dependence is confined
to the triplet diagonal entries, whose singular
parts will determine the fusion matrices in
Section~\ref{sec:exchangefusion}.

Returning to \eqref{eq:W_onecontraction}, the spectral
identities
\begin{equation}
    g(z_*)=-\frac{g(w)g(z)}{d_{\rm in}(w,z)},
    \qquad
    d(z_*)=-\frac{d_{\rm out}(w,z)}
                  {d_{\rm in}(w,z)}
    \label{eq:W_spectralidentities}
\end{equation}
now yield, after division by $2g(w)g(z)$,
the one-pair correlation
\begin{equation}
    W_1(w,z)
    =
    \frac{\nu(1-\nu)}{d_{\rm in}(w,z)}
    +
    \frac{\nu^2}{d_{\rm out}(w,z)}.
    \label{eq:W_onepair}
\end{equation}
The two terms correspond to distinct channels,
which we refer to as inner and outer, associated
with the poles $d_{\rm in}=0$ and $d_{\rm out}=0$,
respectively. Their weights depend differently on
the reservoir filling: the inner channel vanishes
at the pure domain wall, while the outer channel
survives. These two channels govern the fusion
residues of the higher-order correlations and will
play a central role in the asymptotic analysis
of Section~\ref{sec:asymptotics}.

\subsection{Exchange relations and fusion}
\label{sec:exchangefusion}

To determine $W_k$ for arbitrary $k$, we first use the exchange
relation of the generating functions to introduce a separately
symmetric correlation. The finite reconstruction
\eqref{eq:finite_freezing} then restricts its possible poles,
whose residues can be evaluated by fusion.
We work at generic anisotropy $\Delta\ne0$, with limiting
parameters obtained by continuation of the final rational
identities.

\paragraph{Exchange relation.}
For two folded vertices with auxiliary spins $(\alpha,\beta)$ and
$(\gamma,\delta)$, introduce the intertwiner, with
$\lambda_{12}=\lambda_1-\lambda_2$,
\begin{equation}
\begin{aligned}
\mathbb{R}(\lambda_{12})
=R_{\alpha\delta}(\lambda_{12}+\eta)
R_{\beta\delta}(\lambda_{12}) R_{\alpha\gamma}(\lambda_{12})
R_{\beta\gamma}(\lambda_{12}-\eta).
\end{aligned}
\label{eq:W_fusedR}
\end{equation}
Four applications of the fundamental Yang--Baxter equation give
\begin{equation}
\mathbb{R}(\lambda_1-\lambda_2)V^{(1)}(\lambda_1)V^{(2)}(\lambda_2)
=
V^{(2)}(\lambda_2)V^{(1)}(\lambda_1)\mathbb{R}(\lambda_1-\lambda_2)
\label{eq:W_fusedYB}
\end{equation}
where the superscripts distinguish the two doubled auxiliary spaces.
The incoming state $| -\rangle\otimes|-\rangle$ is an eigenvector of
this intertwiner with eigenvalue $r_-$. The product of the outgoing
bra $\langle s|\otimes\langle s|$ with the intertwiner has a component
along the same bra, with coefficient $r_s$, and components in other
auxiliary sectors. With
\begin{equation}
f(a,b)=1-2\Delta a+ab,
\label{eq:W_f}
\end{equation}
the ratio of these coefficients is
\begin{equation}
\frac{r_s}{r_-}
=
\frac{\sinh(\lambda_{12}-\eta)}
{\sinh(\lambda_{12}+\eta)}
=
-\frac{f(z_2,z_1)}{f(z_1,z_2)}.
\label{eq:W_exchangeratio}
\end{equation}
Passing the intertwiner through the folded-vertex products exchanges
the spectral parameters. The additional outgoing components require
arbitrarily long products of $K_\ell(z)=O(z)$ in the left-infinite
limit, and hence vanish at every fixed Taylor order. Only the
all-singlet component survives, yielding
\begin{equation}
f(z_1,z_2)G(z_2)G(z_1)
=-f(z_2,z_1)G(z_1)G(z_2).
\label{eq:W_exchange}
\end{equation}
This is a scalar deformation of anticommutation. Multiplying the
ordered product $G(z_k)\cdots G(z_1)$ by
$\prod_{i<j}f(z_i,z_j)$ makes it alternating in the ket parameters;
the adjoint product has the same property in the bra parameters.
Dividing out the corresponding Vandermonde determinants gives
\begin{equation}
W_k(\mathbf w,\mathbf z)
=
\prod_{i<j}
\frac{(w_j-w_i)(z_j-z_i)}
{f(w_i,w_j)f(z_i,z_j)}
\,W_k^{\rm sym}(\mathbf w,\mathbf z),
\label{eq:W_symmetric}
\end{equation}
where $W_k^{\rm sym}$ is separately symmetric in $\mathbf w$ and
$\mathbf z$. At the origin the lowest-order terms correspond to
consecutive rightmost removals at $k$ reservoir sites, with squared
expectation $\nu^k$. Thus
\begin{equation}
W_k^{\rm sym}(\mathbf0,\mathbf0)=\nu^k.
\label{eq:W_originnormalization}
\end{equation}

\paragraph{Analytic structure.}
In the triangular contraction of Section~\ref{sec:spatialfreezing},
consider any two spectral parameters $a$ and $b$, and order their
freezing columns so that $a$ is frozen before $b$. The vertex of
$b$ in the freezing column of $a$ is transparent, whereas the vertex
of $a$ in the freezing column of $b$ is active. This is the only
nontrivial vertex whose spectral argument depends on this pair of
parameters. By \eqref{eq:W_spectralshift}, its argument is
\begin{equation}
    a'=
    \begin{cases}
    \displaystyle\frac{a-b}{f(b,a)},
    &\text{same branch},\\[6pt]
    \displaystyle-\frac{p(a,b)}{d_{\rm in}(a,b)},
    &\text{opposite branches}.
    \end{cases}
    \label{eq:W_markedparameter}
\end{equation}
where the same branch means two bra or two ket parameters,
and opposite branches means a bra--ket pair. We also
have
\begin{equation*}
 d(a')=\begin{cases}
 \displaystyle-\frac{f(a,b)}{f(b,a)},&\text{same branch},\\[6pt]
 \displaystyle-\frac{d_{\rm out}(a,b)}{d_{\rm in}(a,b)},&\text{opposite branches}.
 \end{cases}
\end{equation*}
For generic $\Delta\ne0$, the folded vertex
\eqref{V_tri}--\eqref{eq:S} has at most a simple pole at
$d(a')=0$ and grows at most linearly as $a'\to\infty$.
Consequently, each unordered pair can give rise to at
most simple poles in the scalar contraction.

To see that the normalized contraction is rational, note
that under the same shifts
\begin{equation*}
 g(a')=\begin{cases}
 \displaystyle-\frac{g(a)g(b)}{f(b,a)},&\text{same branch},\\[6pt]
 \displaystyle-\frac{g(a)g(b)}{d_{\rm in}(a,b)},&\text{opposite branches}.
 \end{cases}
\end{equation*}
Matrix elements of a folded vertex that flip the physical spin contain
odd powers of $g$, while those that preserve it contain even powers.
Each auxiliary line connects a singlet to a triplet $|-\rangle$,
requiring an odd number of spin flips; the physical trace requires
an even number in each column. The parity of the total power of
$g(a)$ is the parity of flips in the line of $a$ plus that in its
freezing column, with the freezing vertex counted twice and thus
irrelevant. The power of every $g(a)$ is therefore odd and nonnegative
before division by the normalization in
\eqref{eq:W_transfercontraction}. After division by one
factor $g(a)$ for each parameter, only nonnegative even
powers remain. Using $g(a)^2=1-2\Delta a+a^2$, the normalized
contraction is rational and the normalization introduces
no additional pole divisors.

For two parameters on the same branch, the possible poles
are at $f(a,b)=0$ and $f(b,a)=0$. Removing the exchange factors
in \eqref{eq:W_symmetric} cancels the pole in one orientation; separate
symmetry of $W_k^{\rm sym}$ then excludes the opposite orientation as
well. The alternating numerator vanishes at coincident parameters,
so division by the Vandermonde factors introduces no additional
poles. The only possible poles of $W_k^{\rm sym}$ are
thus simple mixed bra--ket poles,
\begin{equation}
    d_{\rm in}(w_i,z_j)=0,\qquad
    d_{\rm out}(w_i,z_j)=0.
    \label{eq:W_poles}
\end{equation}
whose residues can vanish at special values of the filling or
anisotropy. Finally, as one spectral parameter $a$ tends to infinity
with all other parameters fixed and generic, the shifted arguments
of the vertices approach finite, nonsingular values. The contraction
remains bounded, while the generating-function normalization
contributes $g(a)^{-1}=O(a^{-1})$. The exchange and Vandermonde
factors do not change this order, so
\begin{equation}
    W_k^{\rm sym}=O(a^{-1}),
    \qquad a\to\infty.
    \label{eq:W_decay}
\end{equation}
Hence the symmetrized correlation is a proper rational function of
each spectral parameter, determined by its mixed residues.

\paragraph{One-pair matrix residues.}
To evaluate the mixed residues of $W_k$, we first examine the
singular part of the one-pair stationary matrix
$\mathcal X_1(w,z)$ given in \eqref{eq:W_onepairmatrix}.
The singlet row and column are regular at both poles; only the
three triplet diagonal entries contribute to the residues.
We choose rapidity lifts such that
$\lambda_w+\lambda_z=-\eta$ at the inner pole and
$\lambda_w+\lambda_z=-3\eta$ at the outer pole.
The shifted rapidity corresponding to $z_*$ in the one-pair
reconstruction is $\lambda_w+\lambda_z+\eta$.
At the inner pole it tends to zero, so $z_*\to\infty$ and
$g(z_*)/z_*\to1$; at the outer pole it tends to $-2\eta$,
so $z_*\to1/(2\Delta)$ and $g(z_*)\to-1/(2\Delta)$.
By the spectral identities \eqref{eq:W_spectralidentities}, the
normalized matrix residues are obtained from the limits
$-\mathcal X_1/(2g(z_*))$ and
$d(z_*)\mathcal X_1/(2g(z_*))$, respectively.
Substitution of the explicit one-pair matrix gives
\begin{align*}
    \left.
    \frac{d_{\rm in}(w,z)\mathcal X_1}{2g(w)g(z)}
    \right|_{d_{\rm in}=0}
    &=\nu(1-\nu)\,
    \operatorname{diag}(1,\Delta^{-1},1,0),\\
    \left.
    \frac{d_{\rm out}(w,z)\mathcal X_1}{2g(w)g(z)}
    \right|_{d_{\rm out}=0}
    &=\nu^2\,
    \operatorname{diag}(r^2,r/\Delta,1,0),
\end{align*}
where $r=(1-\nu)/\nu$ and the diagonal entries are ordered
as $(+,0,-,s)$. Since the normalized correlation is rational,
it suffices to evaluate the residues on the chosen rapidity lifts.

These two diagonal structures have a natural representation in
terms of the fundamental $R$-matrix. In the triplet--singlet
basis, $R_{\alpha\beta}(\eta)P_{\alpha\beta}$ has eigenvalues
proportional to $(\Delta,1,\Delta,0)$, while the outer residue
contains the additional reservoir-dependent weights
$(r^2,r,1)$ on the triplet sector. We therefore introduce the
fusion matrices
\begin{equation}
C_{{\rm in};\alpha\beta}=R_{\alpha\beta}(\eta)P_{\alpha\beta},
\qquad
C_{{\rm out};\alpha\beta}=C_{{\rm in};\alpha\beta}Z_{\nu;\alpha\beta}^{-1},
\label{eq:W_fusionmatrices}
\end{equation}
where $Z_{\nu;\alpha\beta}=(\nu/(1-\nu))^{n_\alpha+n_\beta}$.
Here $(\alpha,\beta)$ denote the two spins of the folded
auxiliary space on which these matrices are represented.
Like $\mathcal X_1$, each fusion matrix has one folded bra index
and one folded ket index and thus represents a state on the
doubly folded space. We suppress the spin labels below and work
with $0<\nu<1$ so that the twist is nonsingular, extending the
final residue identities to the limiting fillings by continuation.
Writing $\widehat C_c=C_c/\langle-|C_c|-\rangle$ for
$c \in \{ {\rm in},{\rm out} \}$, the above residues take the form
\begin{align}
    \left.
    \frac{d_{\rm in}(w,z)\mathcal X_1}{2g(w)g(z)}
    \right|_{d_{\rm in}=0}
    &=\nu(1-\nu)\widehat C_{\rm in},\nonumber\\
    \left.
    \frac{d_{\rm out}(w,z)\mathcal X_1}{2g(w)g(z)}
    \right|_{d_{\rm out}=0}
    &=\nu^2\widehat C_{\rm out}.
    \label{eq:W_matrixresidues}
\end{align}
The scalar coefficients are precisely the residues of the
one-pair correlation \eqref{eq:W_onepair}.

\paragraph{Fusion identities.}
The significance of the matrices \eqref{eq:W_fusionmatrices}
is that at the corresponding poles they are transmitted unchanged
through a spatial transfer column, decoupling the selected pair
from the spectator vertices. In the finite-freezing network we
will isolate the stationary matrix of the selected pair and take
its residue using \eqref{eq:W_matrixresidues}. Thus the fusion
matrix enters as the auxiliary input on the two selected indices,
rather than as an additional vertex in the network.

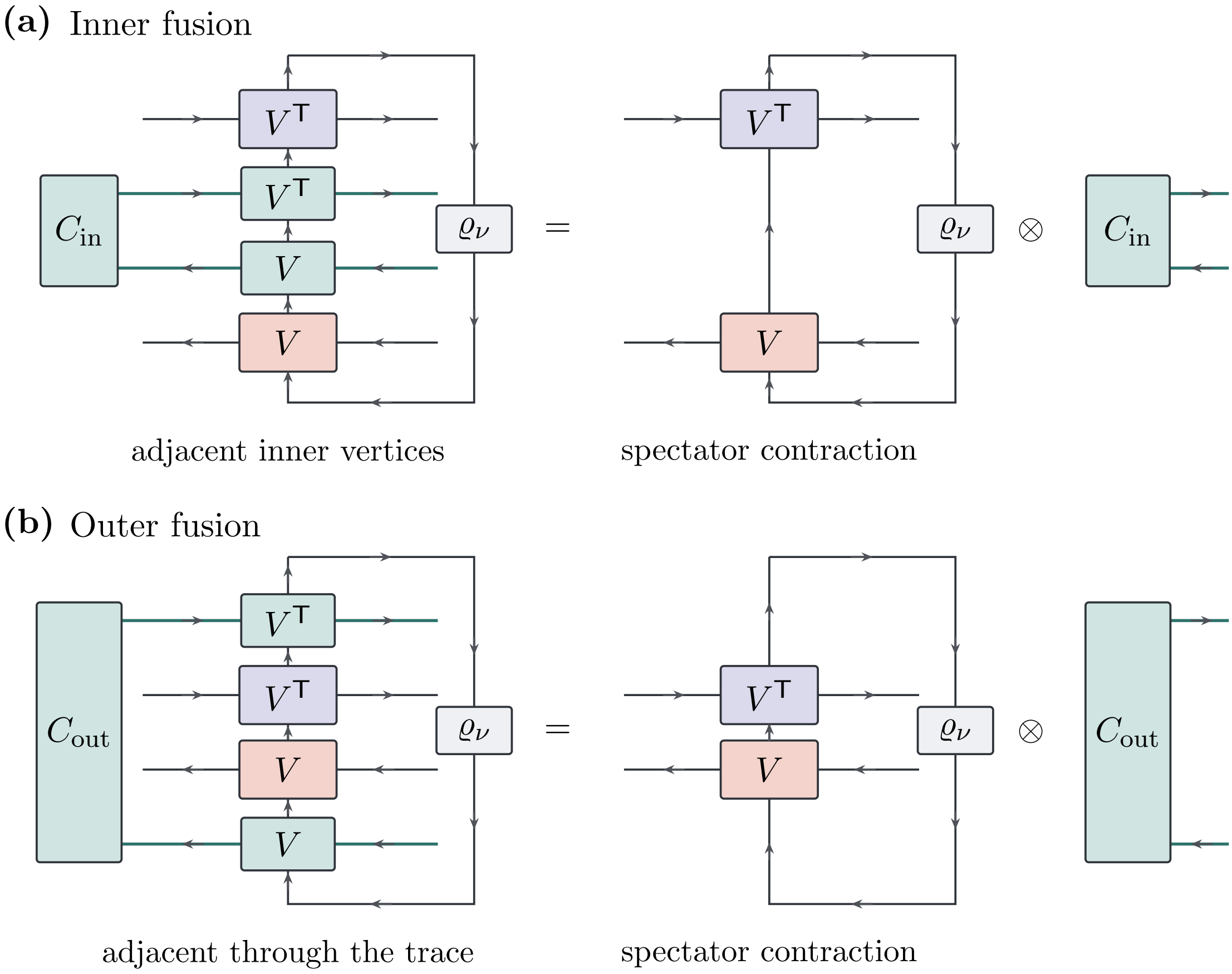
\begin{figure}[htbp]
\centering
\resizebox{0.94\linewidth}{!}{%
\begin{tikzpicture}[x=1cm,y=1cm,font=\small]
\foreach \yshift/\channel/\pa/\outerflag in {0/in/a/0,-5.52/out/b/1}{
\begin{scope}[yshift=\yshift cm]
\node[tn panel] at (0,1.08) {(\pa)};
\node[tn label,anchor=west] at (0.75,1.08)
 {\ifnum\outerflag=0  Inner fusion\else Outer fusion\fi};
\foreach \x in {3.3,8.6}{
 \draw[tn wire] (\x,0.72)--(\x,-3.10)--({\x+2.05},-3.10)
   --({\x+2.05},0.72)--(\x,0.72);
 \node[tn influence,minimum width=0.83cm,minimum height=0.52cm]
   at ({\x+2.05},-1.19) {$\varrho_\nu$};
}
\ifnum\outerflag=0 
 \def\ya{-0.80}\def\yb{-1.62}\def\ystop{0.02}\def\ysbot{-2.44}
\else
 \def\ya{0.02}\def\yb{-2.44}\def\ystop{-0.80}\def\ysbot{-1.62}
\fi
\foreach \x in {3.3,8.6}{
 \draw[tn wire] ({\x-1.60},\ystop)--({\x+1.65},\ystop);
 \draw[tn wire] ({\x-1.60},\ysbot)--({\x+1.65},\ysbot);
 \node[tn bra,minimum width=1.07cm] at (\x,\ystop) {$V^{\mathsf T}$};
 \node[tn ket,minimum width=1.07cm] at (\x,\ysbot) {$V$};
}
\draw[tn wire,draw=tnFold!80!black,line width=0.95pt] (1.35,\ya)--(4.95,\ya);
\draw[tn wire,draw=tnFold!80!black,line width=0.95pt] (1.35,\yb)--(4.95,\yb);
\node[tn folded,minimum width=1.03cm,minimum height=0.58cm]
 at (3.3,\ya) {$V^{\mathsf T}$};
\node[tn folded,minimum width=1.03cm,minimum height=0.58cm]
 at (3.3,\yb) {$V$};
\pgfmathsetmacro{\cmid}{(\ya+\yb)/2}
\pgfmathsetmacro{\chgt}{abs(\ya-\yb)+0.40}
\node[tn folded,minimum width=0.85cm,minimum height=\chgt cm]
 at (1.00,\cmid) {$C_{\rm \channel}$};
\node at (6.27,-1.20) {$=$};
\node at (11.48,-1.20) {$\otimes$};
\draw[tn wire,draw=tnFold!80!black,line width=0.95pt]
 (12.15,\ya)--(13.66,\ya);
\draw[tn wire,draw=tnFold!80!black,line width=0.95pt]
 (12.15,\yb)--(13.66,\yb);
\node[tn folded,minimum width=0.92cm,minimum height=\chgt cm]
 at (12.55,\cmid) {$C_{\rm \channel}$};
\node[tn small,anchor=north] at (3.3,-3.35)
 {\ifnum\outerflag=0  adjacent inner vertices\else adjacent through the trace\fi};
\node[tn small,anchor=north] at (8.6,-3.35) {spectator contraction};

\foreach \x in {3.3,8.6}{
  \tnRight{\x-1.05}{\ystop}
  \tnRight{\x+1.05}{\ystop}
  \tnLeft{\x-1.05}{\ysbot}
  \tnLeft{\x+1.05}{\ysbot}
  \tnRight{\x+1.02}{0.72}
  \tnDown{\x+2.05}{-0.26}
  \tnDown{\x+2.05}{-2.18}
  \tnLeft{\x+1.02}{-3.10}
}
\foreach \x in {2.25,4.35}{
  \tnRight{\x}{\ya}
  \tnLeft{\x}{\yb}
}
\foreach \y in {-0.39,-1.21,-2.03}{
  \draw[tn link arrow] (3.3,{\y-0.075})--(3.3,{\y+0.075});
}
\tnUp{3.3}{0.53}
\tnUp{3.3}{-2.85}
\tnUp{8.6}{(\ystop+\ysbot)/2}
\tnUp{8.6}{(0.72+\ystop+0.32)/2}
\tnUp{8.6}{(-3.10+\ysbot-0.32)/2}
\tnRight{13.36}{\ya}
\tnLeft{13.36}{\yb}

\end{scope}
}
\end{tikzpicture}%
}
\caption{Schematic local fusion identities for $k=2$. The vertical
physical contraction follows the order $w_1,w_2,z_2,z_1$ and is closed
by the reservoir density matrix. The fusion matrix (green) pairs
the selected auxiliary indices. (a) In the inner channel, the
selected vertices cancel directly by \eqref{eq:W_innercancellation},
leaving the physical identity. (b) In the outer channel, the two
selected vertices cancel across $\varrho_\nu$ by
\eqref{eq:W_outercancellation} and cyclicity of the physical trace.
In both cases the fusion matrix is transmitted unchanged and
factorizes from the spectator contraction. The physical weight
and spectator vertices are unchanged. Spectator auxiliary legs
are left open in the schematic.}
\label{fig:localfusion}
\end{figure}

At the inner pole, $\lambda_w+\lambda_z=-\eta$, the fundamental
Yang--Baxter equation and $R$-matrix unitarity imply
\begin{equation}
V^{\mathsf T}_x(\lambda)
(C_{\rm in}\otimes\mathds{1}_x)
V_x(-\lambda-\eta)
=
C_{\rm in}\otimes\mathds{1}_x
\label{eq:W_innercancellation}
\end{equation}
where $\mathsf T$ denotes full transposition of the folded vertex,
in both the auxiliary and physical spaces. For the innermost pair
$(w_k,z_k)$ in \eqref{eq:Wqdef}, these vertices are adjacent in the
physical operator product. Taking $C_{\rm in}$ as the auxiliary input on these two indices
makes the vertices cancel,
leaving the physical identity before the reservoir average;
see figure~\ref{fig:localfusion}(a).

At the outer pole, $\lambda_w+\lambda_z=-3\eta$, the corresponding
identity involves the one-site reservoir weight,
\begin{equation}
V^{\mathsf T_{\rm aux}}_x(\lambda_w)
(C_{\rm out}\otimes(\varrho_\nu)_x)
V^{\mathsf T_x}_x(\lambda_z)
=
C_{\rm out}\otimes(\varrho_\nu)_x.
\label{eq:W_outercancellation}
\end{equation}
where $\mathsf T_{\rm aux}$ and $\mathsf T_x$ denote transposition in
the doubled auxiliary and physical spaces, respectively. The outermost
vertices $(w_1,z_1)$ are adjacent through the physical trace rather
than directly in the operator product. Transposing
\eqref{eq:W_outercancellation} in the physical space and using
$\varrho_\nu^{\mathsf T_x}=\varrho_\nu$ and cyclicity of the trace
therefore cancels these vertices across the reservoir weight,
as illustrated in figure~\ref{fig:localfusion}(b).
In particular, for any operator $B$
on the physical spin and spectator auxiliary spaces, the cancellation
can be written as
\begin{equation*}
\begin{aligned}
 &\tr_x\big[\varrho_\nu V_x^{\mathsf T}(\lambda_w)
 (C_{\rm out}\otimes\mathds{1}_x) B V_x(\lambda_z)\big]\\
 &\hspace{2cm}= C_{\rm out}\otimes\tr_x[\varrho_\nu B].
\end{aligned}
\end{equation*}
The inner cancellation holds prior to the reservoir average, whereas
the outer one requires the weighted physical trace. In either case
the spectator vertices are unaffected.

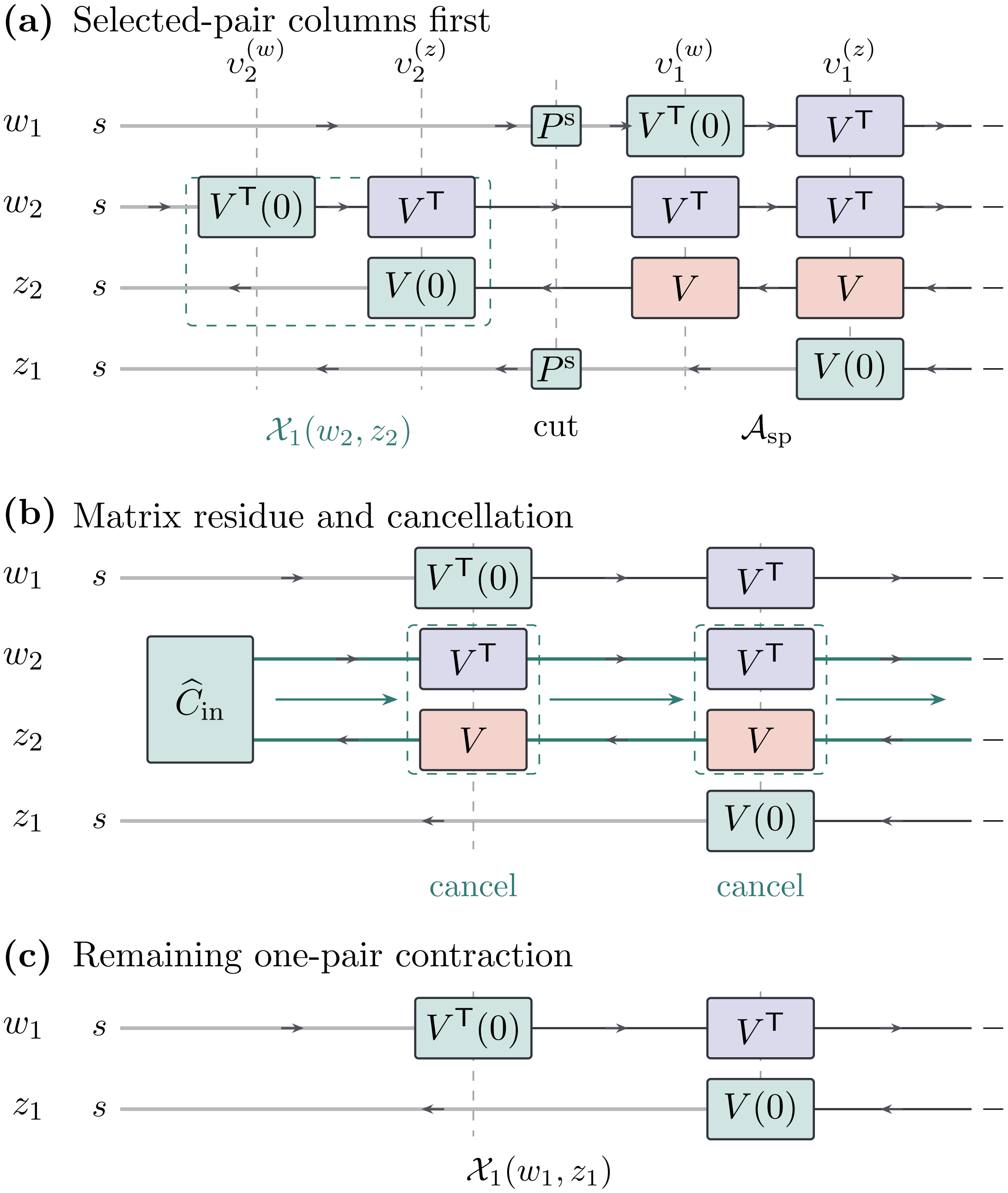
\begin{figure}[htbp]
\centering
\resizebox{0.94\linewidth}{!}{%
\begin{tikzpicture}[x=1cm,y=1cm,font=\small]
\node[tn panel] at (0,1.10) {(a)};
\node[tn label,anchor=west] at (0.75,1.10) {Selected-pair columns first};
\draw[tn guide,rounded corners=2pt,draw=tnFold!85!black]
 (2.10,-0.55) rectangle (5.33,-2.12);
\draw[tn guide] (6.03,0.49)--(6.03,-2.80);
\foreach \x/\lab in {2.85/{\upsilon_2^{(w)}},4.60/{\upsilon_2^{(z)}},7.40/{\upsilon_1^{(w)}},9.15/{\upsilon_1^{(z)}}}{
 \draw[tn guide] (\x,0.40)--(\x,-2.80);
 \node[tn small] at (\x,0.70) {$\lab$};
}
\foreach \y/\lab/\xf in {0/w_1/7.40,-0.86/w_2/2.85,-1.72/z_2/4.60,-2.58/z_1/9.15}{
 \node[tn label,anchor=east] at (0.74,\y) {$\lab$};
 \node[tn small] at (1.18,\y) {$s$};
 \draw[tn wire,draw=tnWire!35,line width=1.1pt] (1.40,\y)--(\xf,\y);
 \draw[tn wire] (\xf,\y)--(10.44,\y);
 \node[tn small] at (10.67,\y) {$-$};
}
\node[tn folded,minimum width=1.13cm] at (2.85,-0.86) {$V^{\mathsf T}(0)$};
\node[tn bra,minimum width=1.13cm] at (4.60,-0.86) {$V^{\mathsf T}$};
\node[tn folded,minimum width=1.13cm] at (4.60,-1.72) {$V(0)$};
\node[tn folded,minimum width=1.13cm] at (7.40,0) {$V^{\mathsf T}(0)$};
\node[tn bra,minimum width=1.13cm] at (9.15,0) {$V^{\mathsf T}$};
\node[tn folded,minimum width=1.13cm] at (9.15,-2.58) {$V(0)$};
\foreach \x in {7.40,9.15}{
 \node[tn bra,minimum width=1.13cm] at (\x,-0.86) {$V^{\mathsf T}$};
 \node[tn ket,minimum width=1.13cm] at (\x,-1.72) {$V$};
}
\foreach \y in {0,-2.58}{
 \node[tn folded,minimum width=0.52cm,minimum height=0.42cm,inner sep=1pt]
  at (6.03,\y) {$P^{\rm s}$};
}
\node[tn small,anchor=north,text=tnFold!85!black] at (3.72,-2.93)
 {$\mathcal X_1(w_2,z_2)$};
\node[tn small,anchor=north] at (6.03,-2.93) {cut};
\node[tn small,anchor=north] at (8.27,-2.93) {$\mathcal A_{\rm sp}$};

\foreach \x/\y in {3.6/0,5.50/0,6.72/0,8.27/0,10.06/0,
                   1.82/-0.86,3.72/-0.86,5.98/-0.86,8.27/-0.86,10.06/-0.86}{
 \tnRight{\x}{\y}
}
\foreach \x/\y in {2.67/-1.72,5.98/-1.72,8.27/-1.72,10.06/-1.72,
                   3.6/-2.58,5.50/-2.58,7.55/-2.58,10.06/-2.58}{
 \tnLeft{\x}{\y}
}

\begin{scope}[yshift=-4.80cm]
\node[tn panel] at (0,0.67) {(b)};
\node[tn label,anchor=west] at (0.75,0.67) {Matrix residue and cancellation};
\foreach \y/\lab in {0/w_1,-0.86/w_2,-1.72/z_2,-2.58/z_1}{
 \node[tn label,anchor=east] at (0.74,\y) {$\lab$};
 \node[tn small] at (10.67,\y) {$-$};
}
\node[tn small] at (1.18,0) {$s$};
\node[tn small] at (1.18,-2.58) {$s$};
\draw[tn wire,draw=tnWire!35,line width=1.1pt] (1.40,0)--(5.15,0);
\draw[tn wire,draw=tnWire!35,line width=1.1pt] (1.40,-2.58)--(8.20,-2.58);
\draw[tn wire] (5.15,0)--(10.44,0);
\draw[tn wire] (8.20,-2.58)--(10.44,-2.58);
\draw[tn wire,draw=tnFold!85!black,line width=1.0pt] (2.55,-0.86)--(10.44,-0.86);
\draw[tn wire,draw=tnFold!85!black,line width=1.0pt] (2.55,-1.72)--(10.44,-1.72);
\node[tn folded,minimum width=1.12cm,minimum height=1.34cm]
 at (2.25,-1.29) {$\widehat C_{\rm in}$};
\foreach \x in {5.15,8.20}{
 \draw[tn guide] (\x,0.37)--(\x,-2.88);
 \node[tn bra,minimum width=1.13cm] at (\x,-0.86) {$V^{\mathsf T}$};
 \node[tn ket,minimum width=1.13cm] at (\x,-1.72) {$V$};
 \draw[tn guide,rounded corners=2pt,draw=tnFold!85!black]
 ({\x-0.70},-0.50) rectangle ({\x+0.70},-2.08);
}
\node[tn folded,minimum width=1.13cm] at (5.15,0) {$V^{\mathsf T}(0)$};
\node[tn bra,minimum width=1.13cm] at (8.20,0) {$V^{\mathsf T}$};
\node[tn folded,minimum width=1.13cm] at (8.20,-2.58) {$V(0)$};
\draw[tn arrow,draw=tnFold!85!black] (3.05,-1.29)--(4.35,-1.29);
\draw[tn arrow,draw=tnFold!85!black] (5.96,-1.29)--(7.39,-1.29);
\draw[tn arrow,draw=tnFold!85!black] (9.00,-1.29)--(10.17,-1.29);
\node[tn small,anchor=north,text=tnFold!85!black] at (5.15,-2.99) {cancel};
\node[tn small,anchor=north,text=tnFold!85!black] at (8.20,-2.99) {cancel};

\foreach \x/\y in {3.23/0,6.67/0,9.59/0,
                   3.81/-0.86,6.67/-0.86,9.59/-0.86}{\tnRight{\x}{\y}}
\foreach \x/\y in {3.81/-1.72,6.67/-1.72,9.59/-1.72,
                   4.72/-2.58,9.59/-2.58}{\tnLeft{\x}{\y}}

\end{scope}
\begin{scope}[yshift=-9.58cm]
\node[tn panel] at (0,0.75) {(c)};
\node[tn label,anchor=west] at (0.75,0.75) {Remaining one-pair contraction};
\foreach \y/\lab/\xf in {0/w_1/5.15,-0.86/z_1/8.20}{
 \node[tn label,anchor=east] at (0.74,\y) {$\lab$};
 \node[tn small] at (1.18,\y) {$s$};
 \draw[tn wire,draw=tnWire!35,line width=1.1pt] (1.40,\y)--(\xf,\y);
 \draw[tn wire] (\xf,\y)--(10.44,\y);
 \node[tn small] at (10.67,\y) {$-$};
}
\draw[tn guide] (5.15,0.39)--(5.15,-1.15);
\draw[tn guide] (8.20,0.39)--(8.20,-1.15);
\node[tn folded,minimum width=1.13cm] at (5.15,0) {$V^{\mathsf T}(0)$};
\node[tn bra,minimum width=1.13cm] at (8.20,0) {$V^{\mathsf T}$};
\node[tn folded,minimum width=1.13cm] at (8.20,-0.86) {$V(0)$};
\node[tn small] at (5.85,-1.53) {$\mathcal X_1(w_1,z_1)$};

\foreach \x in {3.23,6.67,9.59}{\tnRight{\x}{0}}
\foreach \x in {4.72,9.59}{\tnLeft{\x}{-0.86}}

\end{scope}
\end{tikzpicture}%
}
\caption{Reduction of the inner residue for $(w_2,z_2)$ at $k=2$.
(a) Commutativity places the two selected freezing columns first;
spectator singlet projections at the cut isolate the one-pair block
$\mathcal X_1(w_2,z_2)$. (b) Its normalized matrix residue is
proportional to $\widehat C_{\rm in}$. The fusion condition survives
all remaining shifts, so the matrix passes through both spectator
columns by \eqref{eq:W_innercancellation}. (c) The selected pair
factorizes and its final normalized matrix element is unity,
leaving precisely the lower-order network. Physical traces and
scalar residue coefficients are suppressed. The outer channel is
analogous, using $\widehat C_{\rm out}$ and the weighted trace.}
\label{fig:fusionrecursion}
\end{figure}

\paragraph{Residues of the correlation.}
To apply these identities to $W_k$, we now isolate the singular
pair in the finite-freezing network. Choose the two freezing columns of the selected bra--ket
pair first, followed by those of the remaining $k-1$ spectator
pairs. Let $\mathcal A_{\rm sp}$ be the product of the spectator
freezing maps and $\mathcal P_{\rm sp}$ the singlet projection on
all their bra and ket indices. The subset argument of
Section~\ref{sec:spatialfreezing} gives
$\mathcal A_{\rm sp}=\mathcal A_{\rm sp}\mathcal P_{\rm sp}$.
Inserting this projection at the cut after the first two columns
makes the spectator vertices there transparent. After the spectator projection, the first block
therefore produces exactly $\mathcal X_1(w_i,z_j)$ on the selected
pair, tensored with the initial singlet matrix of the spectators,
while the remaining columns form the map $\mathcal A_{\rm sp}$.
For example, for the inner pair $(w_2,z_2)$ at $k=2$,
\begin{equation*}
\mathcal X_2=\mathcal A_{\rm sp}\big[
\mathcal X_1^{[0]}\otimes\mathcal X_1(w_2,z_2)\big].
\end{equation*}
This isolation of the one-pair block holds before taking
the residue; see figure~\ref{fig:fusionrecursion}(a).

At a generic point of the selected pole all spectator
freezing maps are regular, since the only vertex whose shifted
argument involves both selected parameters lies in the first
two columns. Consequently we may take the normalized matrix residue inside the
brackets. By \eqref{eq:W_matrixresidues}, this replaces the one-pair
block by $\widehat C_{\rm in}$ or $\widehat C_{\rm out}$, times its
scalar residue coefficient. The spectator input remains the
initial singlet matrix.
In every subsequent column the bra and ket rapidities of the
selected pair are shifted in opposite directions, so that
$(\lambda_w-\xi)+(\lambda_z+\xi)=\lambda_w+\lambda_z$.
The fusion condition is thus preserved in every spectator column.
The local fusion identities illustrated in
figure~\ref{fig:localfusion} transmit the fusion matrix through
each column without changing the spectator contraction, as shown
in figure~\ref{fig:fusionrecursion}(b).
Repeating the cancellation leaves exactly the $(k-1)$-pair
finite-freezing network shown in figure~\ref{fig:fusionrecursion}(c).
The matrix $\widehat C_c$ contributes unity at the final
$|-\rangle$ boundary, leaving only the scalar coefficient
of the one-pair residue.

For the innermost pair $(w_k,z_k)$ the inner fusion thus gives
\begin{equation}
    \left.
    d_{\rm in}(w_k,z_k)W_k(\mathbf w,\mathbf z)
    \right|_{d_{\rm in}(w_k,z_k)=0}
    =
    \nu(1-\nu)
    W_{k-1}(w_1,\ldots,w_{k-1};
            z_1,\ldots,z_{k-1}).
    \label{eq:W_innerresidue}
\end{equation}
Similarly, the outer fusion for the outermost pair $(w_1,z_1)$ yields
\begin{equation}
    \left.
    d_{\rm out}(w_1,z_1)W_k(\mathbf w,\mathbf z)
    \right|_{d_{\rm out}(w_1,z_1)=0}
    =
    \nu^2
    W_{k-1}(w_2,\ldots,w_k;z_2,\ldots,z_k).
    \label{eq:W_outerresidue}
\end{equation}
The choice of inner and outer endpoints concerns the ordering of the
auxiliary vertices in the physical product, not the ordering of
spatial transfer columns. An arbitrary selected pair $(w_i,z_j)$
can be moved to the required endpoint using the exchange relation
\eqref{eq:W_exchange}, after which commutativity places its freezing
columns first. Thus all mixed residues are determined recursively
by $W_{k-1}$.

\FloatBarrier

\FloatBarrier

\subsection{Determinant form of the static correlation}
\label{sec:reservoirdeterminant}

The exchange relation, analytic structure and
fusion residues established above uniquely determine
the correlation $W_k$. Indeed, fixing all spectral
parameters except one, the symmetric correlation
$W_k^{\rm sym}$ is a rational function with at most
$2k$ distinct simple poles by \eqref{eq:W_poles}.
Its residues are determined by the lower-order
correlation through \eqref{eq:W_innerresidue} and
\eqref{eq:W_outerresidue}, together with the exchange
relation \eqref{eq:W_exchange}. Since the decay
\eqref{eq:W_decay} excludes a polynomial part,
the correlation is uniquely determined by partial
fractions, starting from $W_0=1$.
We claim that the solution of this recursion is
\begin{equation}
    W_k(\mathbf w,\mathbf z)
    =
    \frac{
    \displaystyle\prod_{i,j=1}^{k}p(w_i,z_j)
    }{
    \displaystyle\prod_{i<j}
    f(w_i,w_j)f(z_i,z_j)
    }
    \det_{1\leq i,j\leq k}
    \left[
    \frac{W_1(w_i,z_j)}{p(w_i,z_j)}
    \right].
    \label{eq:W_determinant}
\end{equation}
It suffices to verify that the right-hand side
has the required analytic properties and satisfies
the two fusion relations.
The apparent poles at $p(w_i,z_j)=0$ cancel term
by term upon expanding the determinant. The numerator of \eqref{eq:W_determinant}
is alternating in each set of variables, so the
candidate has the exchange properties of $W_k$.
After the exchange factors are removed, it is
separately symmetric and has only the mixed poles
\eqref{eq:W_poles}.
The decay can also be checked explicitly. As
$w_k\to\infty$, $W_1(w_k,z_j)=O(w_k^{-1})$
and $p(w_k,z_j)=O(w_k)$; hence the last row of the
determinant is $O(w_k^{-2})$. The product of mixed
$p$ factors grows as $w_k^k$, while the denominator
$\prod_{i<k}f(w_i,w_k)$ grows as $w_k^{k-1}$ and the determinant expression as $O(w_k^{-1})$.
The exchange prefactor in \eqref{eq:W_symmetric}
has a finite nonzero limit, so the symmetric part
has the same decay. The other variables are
handled identically.
The fusion residues of \eqref{eq:W_determinant} are checked by expanding the
appropriate cofactor. At $w_kz_k=1$, only the
$(k,k)$ entry has the selected inner pole. The
remaining minor gives the $(k-1)$-pair determinant.
The spectator factors cancel using
\begin{equation}
p(w_i,z_k)=-z_k f(w_i,w_k),
\qquad
p(w_k,z_i)=-z_k^{-1}f(z_i,z_k),
\quad i<k.
\label{eq:W_innercofactor}
\end{equation}
The remaining singular entry contributes
$\nu(1-\nu)$, reproducing
\eqref{eq:W_innerresidue}.
For the outer pole, the singular entry is instead
$(1,1)$. On $d_{\rm out}(w_1,z_1)=0$, write
\begin{equation}
w_1=
\frac{2\Delta z_1-1}
{2\Delta(2\Delta z_1-1)-z_1}.
\end{equation}
To see the spectator cancellation explicitly,
put $B=2\Delta(2\Delta z_1-1)-z_1$. On this pole,
$p(w_1,z_j)=B^{-1}f(z_1,z_j)$ and
$p(w_i,z_1)=Bf(w_1,w_i)$ for $i,j>1$.
The factors of $B$ cancel pairwise, while the
$f$ factors cancel those outside the cofactor.
The remaining minor is the $k-1$-pair determinant and
the singular entry contributes $\nu^2$, giving
\eqref{eq:W_outerresidue}.\\

\noindent The determinant expression therefore satisfies both
fusion recursions and has the analytic properties
required of the physical correlation. By uniqueness
of the partial-fraction reconstruction, it follows
that \eqref{eq:W_determinant} holds at every order $k$.
The derivation was performed for generic anisotropy,
$0<\nu<1$, and sufficiently small spectral parameters.
The resulting rational identity extends to the
limiting values of the anisotropy and filling by
continuation, and to coincident spectral parameters
wherever the corresponding singularities are removable.\\

\noindent Together, the contour representation
\eqref{eq:Cnmcontour} and the reservoir determinant
\eqref{eq:W_determinant} give an exact expression
for every counting coefficient $C_{n,m}$ in terms
of the one-pair correlation \eqref{eq:W_onepair}.
The dimension of the determinant is the order
$k=n+m$ of the counting expansion, independently
of the size of the reservoir.

We note that an alternative representation can be
obtained by resumming the geometric position factor
$\Sigma_{n,m}$ using the exchange symmetry of the
reservoir correlation and a Cauchy identity for
Bethe wavefunctions. As derived in~\ref{app:positiondet}, this gives
\begin{equation}
C_{n,m}(x,t) =\frac{1}{(k!)^2}\oint_{\Gamma^{2k}}
\prod_{i=1}^k\left[\frac{\dd w_i\,\dd z_i}{(2\pi\ii)^2} (w_i z_i)^x e^{\ii t(E(w_i)-E(z_i))}\right]
\frac{W_k(\mathbf w,\mathbf z)
\mathcal J_{n,m}(\mathbf w,\mathbf z)}
{\displaystyle\prod_{i<j}
f(w_j,w_i)f(z_j,z_i)},
\label{eq:posCdouble}
\end{equation}
where $\mathcal J_{n,m}$ is a finite sum of products
of Cauchy-type determinants. For the asymptotic
analysis, however, it will be more convenient to
retain the geometric representation
\eqref{eq:Cnmcontour}. In this representation,
the time-dependent saddle-point calculation
can be separated from the local analytic
structure of the reservoir determinant.

\section{Asymptotic counting statistics}
\label{sec:asymptotics}
We now extract the asymptotic counting laws from
the exact contour representation \eqref{eq:Cnmcontour}
and the reservoir determinant \eqref{eq:W_determinant}.
The different asymptotic regimes originate from
the two contraction channels of the elementary
reservoir correlation $W_1$. At partial filling and
fixed nonzero anisotropy, the inner pole dominates
the cubic saddle, giving rise to a thinned Airy
counting law. At the pure domain wall its residue
vanishes, leaving a regular reservoir correlation
that gives rise to a hierarchy of rare-particle
fluctuations. As $\Delta$ approaches zero, the
outer pole enters the cubic scaling window,
producing a crossover between the free-fermion
and interacting counting laws.\\

\noindent We first perform the saddle-point analysis and
the position summations common to these regimes,
reducing their distinction to the local asymptotics
of $W_k$. Finally, for the pure domain wall,
we extend the analysis beyond the cubic scaling
window to obtain a counting law on an outer
interval of ballistic rays.

\subsection{The common cubic saddle}
\label{sec:edgecommon}

We first evaluate the cubic saddle and the ordered-position
sums, which are common to all edge regimes. The dependence
on filling and anisotropy enters through the limiting
static correlation $W_k$.\\

\noindent Put $k=n+m$ and introduce the edge scale and observation cut
\begin{equation}
\ell_t=(2t)^{1/3},\qquad x_t(s)=\lfloor4t+s\ell_t\rfloor,
\label{eq:edgescaling}
\end{equation}
with $s$ fixed. At the maximal velocity $4$, the saddles
of the bra and ket propagation factors in
\eqref{eq:Cnmcontour} become degenerate, at
$w_*=\ii$ and $z_*=-\ii$, respectively.
We parametrize their neighborhoods by
\begin{equation}
w_i=\ii e^{-a_i/\ell_t},\qquad z_i=-\ii e^{-b_i/\ell_t},
\qquad \Re a_i=\Re b_i=a_0>0.
\label{eq:edgevariables}
\end{equation}
The positive real parts ensure convergence of the geometric
position sums below. Since $\ell_t^3=2t$, expansion about the
saddles gives
\begin{equation}
\begin{aligned}
w_i^{x_t(s)}e^{2\ii t(w_i+w_i^{-1})}
 &=\ii^{x_t(s)}e^{a_i^3/3-sa_i+o(1)},\\
z_i^{x_t(s)}e^{-2\ii t(z_i+z_i^{-1})}
 &=(-\ii)^{x_t(s)}e^{b_i^3/3-sb_i+o(1)}.
\end{aligned}
\label{eq:edgephase}
\end{equation}
The terms linear in $a_i$ and $b_i$ cancel at velocity
$4$, leaving cubic phases. The prefactors
$\ii^{x_t(s)}$ and $(-\ii)^{x_t(s)}$ cancel between
each bra--ket pair. Furthermore, the change of variables
contributes $\ell_t^{-2k}$ from the $2k$ contour measures.\\

\noindent We next consider the geometric position factor
$\Sigma_{n,m}$, given by \eqref{eq:Sigma}.
Writing $c_i=a_i+b_i$, we have
$u_i=w_i z_i=e^{-c_i/\ell_t}$, so that
\[
1-u_1\cdots u_r
=\frac{c_1+\cdots+c_r}{\ell_t}+O(\ell_t^{-2}),
\]
with an analogous expression for the suffix products.
The numerator $\prod_{i=1}^n u_i^{n-i}$ tends to
unity. Since there are $k$ geometric denominators,
\begin{equation}
\lim_{t \to \infty} \ell_t^{-k}\,
\frac{\Sigma_{n,m}(x_t(s);\mathbf u)}
 {\prod_{i=1}^k u_i^{x_t(s)}}
=
\frac{1}{\displaystyle
 \prod_{r=1}^n(c_1+\cdots+c_r)
 \prod_{r=n+1}^k(c_r+\cdots+c_k)}.
\label{eq:edgepositionslimit}
\end{equation}
The right-hand side retains the ordering of the two
position lists. However, the leading static correlations
in all three cubic-edge regimes considered below are
invariant under simultaneous permutations of the pairs
$(a_i,b_i)$. This allows us to symmetrize the geometric
factor independently within the two position lists.
The elementary identity
\begin{equation}
    \sum_{\sigma\in S_j}
    \frac{1}{
    c_{\sigma(1)}
    (c_{\sigma(1)}+c_{\sigma(2)})\cdots
    (c_{\sigma(1)}+\cdots+c_{\sigma(j)})}
    =
    \prod_{i=1}^j\frac{1}{c_i}
    \label{eq:edgeorderidentity}
\end{equation}
follows by decomposing the positive-orthant Laplace
integral into ordered simplices. Applying it separately
to the prefix and suffix products in
\eqref{eq:edgepositionslimit}, the symmetrized position
factor becomes
\begin{equation}
    \frac{1}{n!m!}\prod_{i=1}^k\frac{1}{a_i+b_i}.
    \label{eq:edgesympositions}
\end{equation}
The factors $1/n!$ and $1/m!$ account for the ordering
of the two position lists. The distinction between
strict and weak ordering disappears at leading order
on the cubic scale.\\

\noindent 
The position sums contribute a factor $\ell_t^k$,
while the contour measures contribute $\ell_t^{-2k}$.
Suppose that the static correlation has the scaling limit
\begin{equation}
    \lim_{t\to\infty}
    \ell_t^{-\gamma_k}W_k(\mathbf w,\mathbf z)
    =
    W_k^{\rm edge}(\mathbf a,\mathbf b),
    \label{eq:edgesourcelimit}
\end{equation}
where $W_k^{\rm edge}$ is invariant under simultaneous permutations
of the pairs $(a_i,b_i)$. Combining
\eqref{eq:edgephase} and \eqref{eq:edgesympositions},
we obtain
\begin{equation}
    \lim_{t\to\infty}
    \ell_t^{k-\gamma_k}C_{n,m}(x_t(s),t)
 =
    \frac{1}{n!m!}
    \int_{(a_0+\ii\mathbb R)^{2k}}
    \prod_{i=1}^k
    \left[
        \frac{\dd a_i\,\dd b_i}{(2\pi\ii)^2}
        \frac{
        e^{a_i^3/3+b_i^3/3-s(a_i+b_i)}
        }{a_i+b_i}
    \right]
    W_k^{\rm edge}(\mathbf a,\mathbf b).
\label{eq:edgegeneralsaddle}
\end{equation}
Here the contour deformation and limiting integrations
are understood at fixed $k=n+m$, as discussed in~\ref{app:asymptoticcontrols}.
The scaling exponent $\gamma_k$ is therefore determined
entirely by the static reservoir correlation, while the
cubic propagation phases and the geometric position
factor are common to all regimes. A particularly useful
case occurs when the limiting static correlation has
the determinantal form
\begin{equation}
W_k^{\rm edge}(\mathbf a,\mathbf b)=\det_{i,j}\mathcal L(a_i+b_j),
\qquad \mathcal L(c)=\int_0^\infty \varpi(r)e^{-rc}\,\dd r.
\label{eq:edgeLaplaceSource}
\end{equation}
Here $\varpi(r)$ is the Laplace weight of $\mathcal L(c)$.
We now show how this structure produces a Fredholm
determinant. The calculation uses the Laplace representation
of the position factor and the Airy integral,
\begin{equation}
\frac1{a+b}=\int_0^\infty e^{-y(a+b)}\,\dd y,
\qquad
\operatorname{Ai}(u)=
\int_{a_0-\ii\infty}^{a_0+\ii\infty}
\frac{\dd a}{2\pi\ii}\,e^{a^3/3-ua}.
\label{eq:edgeAirytransform}
\end{equation}
The first identity introduces a nonnegative position
variable $y_i$ for each pair $(a_i,b_i)$. To handle the
determinant of $\mathcal L$, we apply Andr\'eief's identity
\begin{equation}
\det_{i,j}\mathcal L(a_i+b_j)=
\frac1{k!}\int_{[0,\infty)^k}\prod_{j=1}^k
\varpi(r_j)\,\dd r_j\,
\det_{i,j}[e^{-a_i r_j}]\det_{i,j}[e^{-b_i r_j}].
\label{eq:edgeAndreief}
\end{equation}
The integrations over $a_i$ and $b_i$ now
factorize and can be performed using the Airy
representation. Including the symmetrized
position factor, the limiting saddle integral is
\begin{equation}
\frac1{n!m!k!}\int_{[0,\infty)^{2k}}
\prod_{i=1}^k\dd y_i\,\varpi(r_i)\,\dd r_i\,
\Bigl(\det_{i,j}[\operatorname{Ai}(s+y_i+r_j)]\Bigr)^2.
\label{eq:edgeAiryDet}
\end{equation}
A second application of Andr\'eief's identity,
this time to the $r_i$ integrations, produces
the integral kernel
\begin{equation}
K_\varpi(u,v)=
\int_0^\infty \varpi(r)\operatorname{Ai}(u+r)
\operatorname{Ai}(v+r)\,\dd r,
\qquad u,v\ge s.
\label{eq:edgeAiryKernel}
\end{equation}
Let $\mathsf K_{\varpi,s}$ be the integral operator on $L^2([s,\infty))$
with kernel $K_\varpi(u,v)$.
Under the assumed determinantal limit
\eqref{eq:edgeLaplaceSource}, and provided the
contour deformation and limiting integrations
are justified, setting $\xi_i=s+y_i$ gives
the leading asymptotics of the counting coefficient,
\begin{equation}
\begin{aligned}
&\lim_{t\to\infty}\ell_t^{k-\gamma_k}
C_{n,m}(x_t(s),t)\\
&\quad =
\frac{1}{n!m!}\int_{[s,\infty)^k}
\prod_{i=1}^k\dd\xi_i\,
\det_{i,j}[K_\varpi(\xi_i,\xi_j)]
=\binom{k}{n}e_k(\mathsf K_{\varpi,s}).
\end{aligned}
\label{eq:edgeFredholmResult}
\end{equation}
Here $e_k(\mathsf K)$ denotes the $k$th elementary
Fredholm coefficient of the integral operator $\mathsf K$
with kernel $K(u,v)$, defined by
$\det[\mathds{1}+\lambda\mathsf K]
=\sum_{k\ge0}\lambda^k e_k(\mathsf K)$, or equivalently
\begin{equation}
e_k(\mathsf K)=\frac1{k!}\int_{[s,\infty)^k}
\prod_{i=1}^k\dd\xi_i\,
\det_{i,j}[K(\xi_i,\xi_j)].
\label{eq:edgeFredholmCoefficient}
\end{equation}
The binomial coefficient in
\eqref{eq:edgeFredholmResult} arises because the two
ordered position lists contribute $1/(n!m!)$,
rather than the $1/k!$ normalization of the
Fredholm coefficient.

\paragraph{Reconstruction of the counting statistics.}
Suppose that, for a sequence of observation cuts $x_t$,
the counting coefficients satisfy
\begin{equation}
    \lim_{t\to\infty}C_{n,m}(x_t,t)
    =
    \binom{n+m}{n}e_{n+m}(\mathsf K)
    \label{eq:generalFredholmcoefficients}
\end{equation}
at every fixed order $n,m$, where $\mathsf K$ is a
positive trace-class operator. We can then reconstruct
the limiting counting probabilities using the finite
inclusion--exclusion expansion \eqref{P_decomp_C}.
Indeed, the remainder bound \eqref{eq:remainderbound}
implies
\begin{equation}
    \limsup_{t\to\infty}\mathcal E_{n,r}(x_t,t)
    \leq
    \binom{n+r}{n}e_{n+r}(\mathsf K)
    \leq
    \frac{(\tr\mathsf K)^{n+r}}{n!\,r!}.
    \label{eq:edgemixedremainder}
\end{equation}
The upper bound vanishes as $r\to\infty$.
Taking first $t\to\infty$ at fixed $r$ and then
$r\to\infty$, we obtain
\begin{equation}
    \lim_{t\to\infty}\mathbb P_n(x_t,t)
    =
    \sum_{m\geq0}(-1)^m
    \binom{n+m}{n}e_{n+m}(\mathsf K).
    \label{eq:edgemixedprobabilities}
\end{equation}
Moreover, positivity and the trace-class property give
\begin{equation}
    \sum_{n,m\geq0}
    \binom{n+m}{n}e_{n+m}(\mathsf K)
    =
    \det[\id+2\mathsf K]<\infty,
    \label{eq:edgemixedabsolute}
\end{equation}
so the resulting double series is absolutely convergent.
Using the binomial identity
\begin{equation*}
    \sum_{n=0}^k
    \binom{k}{n}\zeta^n(-1)^{k-n}
    =
    (\zeta-1)^k,
\end{equation*}
we find that the limiting probabilities sum to unity.
Their pointwise convergence therefore also implies
convergence of the counting generating function
\eqref{eq:countgenerating},
\begin{equation}
    \lim_{t\to\infty}\mathcal Z_\nu(\zeta|x_t,t)
    =
    \det[\id+(\zeta-1)\mathsf K],
    \qquad |\zeta|\leq1.
    \label{eq:generalFredholmcountlaw}
\end{equation}
Thus the inclusion--exclusion structure established
in Section~\ref{sec:model} allows us to obtain a
Fredholm counting law from fixed-order asymptotics
of the counting coefficients, without interchanging
the large-time limit with an infinite alternating series.

\paragraph{Point-process convergence.}
The reconstruction extends to the joint statistics of
the particle positions. Let $B$ be a subregion of the
ordered scaled position space
$\mathcal D_n(s)=\{u_1>\cdots>u_n\geq s\}$
with boundary of zero Lebesgue measure.
Restricting the $\mathbf x$ sum in
\eqref{eq:countprojector} to configurations with
$(\mathbf x-4t)/\ell_t\in B$ gives the joint
probability of finding exactly $n$ particles beyond
$x_t(s)$ with scaled positions in $B$.
The counting expansion \eqref{P_decomp_C} remains
valid with the same restriction on the coefficients,
which we denote by $C_{n,m}^{B}$.
Keeping the first $n$ position sums restricted
in the Airy reduction leading to
\eqref{eq:edgeFredholmResult}, we obtain
\begin{equation}
\lim_{t\to\infty} C_{n,m}^{B}(x_t(s),t)
=
\frac{1}{m!}
\int_{B}\dd^n u
\int_{[s,\infty)^m}\dd^m v\,
\det_{i,j}[K(\xi_i,\xi_j)],
\label{eq:restrictedFredholm}
\end{equation}
where $\boldsymbol{\xi}=(\mathbf u,\mathbf v)$.
Here the first $n$ coordinates remain ordered,
while the last $m$ have been symmetrized.
The same contour estimates apply since the
restriction only reduces the position sums.

\noindent The restricted remainder is bounded by the
unrestricted coefficient $C_{n,r}$, so that
\eqref{eq:edgemixedremainder} again allows us to
remove the truncation after taking the large-time
limit. The limiting density of the ordered
positions on the event $N_{x_t(s)}=n$ is therefore
\begin{equation}
j_{n,s}(\mathbf u)=
\sum_{m\geq0}\frac{(-1)^m}{m!}
\int_{[s,\infty)^m}\dd^m v\,
\det_{i,j}[K(\xi_i,\xi_j)].
\label{eq:edgeJanossy}
\end{equation}
These are precisely the Janossy densities of
the determinantal point process with kernel $K$.
Together with the convergence of the counting
probabilities, this establishes convergence of
the scaled particle configuration on every
right tail $[s,\infty)$.

\subsection{The Airy edge at partial filling}
\label{sec:mixededge}

We consider fixed $\Delta\ne0$ and partial filling $0<\nu<1$.
At the fastest saddle, the inner denominator $d_{\rm in}(w,z)$
of the one-pair correlation \eqref{eq:W_onepair} vanishes,
whereas the outer denominator $d_{\rm out}(w,z)$ remains
nonzero. We show that the inner pole then determines the
leading behavior of the exact reservoir determinant
\eqref{eq:W_determinant}.\\

\noindent Using the saddle variables \eqref{eq:edgevariables}, the
functions $d_{\rm in}$, $d_{\rm out}$ and $p$ of \eqref{eq:W_denominators}, and
the exchange factor $f$ of Eq.~\eqref{eq:W_f} obey
\begin{equation}
\begin{gathered}
d_{\rm in}(w_i,z_j)=\ell_t^{-1}(a_i+b_j)+O(\ell_t^{-2}),
\qquad d_{\rm out}(\ii,-\ii)=4\Delta^2,\\
p(\ii,-\ii)=2\Delta,\qquad
f(\ii,\ii)=-2\ii\Delta,\qquad
f(-\ii,-\ii)=2\ii\Delta.
\end{gathered}
\label{eq:edgefixedfactors}
\end{equation}
Indeed, $w_i z_j=e^{-(a_i+b_j)/\ell_t}$, so the first
relation follows from $d_{\rm in}(w,z)=1-wz$. In the
one-pair formula \eqref{eq:W_onepair}, the inner term is
therefore of order $\ell_t$, while the outer term is $O(1)$.
Consequently,
\begin{equation}
W_1(w_i,z_j)=\frac{\ell_t\nu(1-\nu)}{a_i+b_j}+O(1).
\label{eq:edgeWonepairlimit}
\end{equation}
For the full correlation $W_k$, we must also evaluate the
scattering prefactor in \eqref{eq:W_determinant}. The limits
\eqref{eq:edgefixedfactors} give
\begin{equation}
\frac{\displaystyle\prod_{i,j=1}^k p(w_i,z_j)}
{\displaystyle\prod_{i<j} f(w_i,w_j)f(z_i,z_j)}
=(2\Delta)^k[1+O(\ell_t^{-1})]
\label{eq:edgeprefactorlimit}
\end{equation}
and
\begin{equation}
\frac{W_1(w_i,z_j)}{p(w_i,z_j)}
=\frac{\ell_t\nu(1-\nu)}{2\Delta(a_i+b_j)}+O(1).
\label{eq:edgeprefactorlimit1}
\end{equation}
To see the power of $2\Delta$ in
\eqref{eq:edgeprefactorlimit}, the numerator contains
$k^2$ factors $p$, while the denominator contains
$k(k-1)$ factors $f$. Their leading contributions
therefore leave $(2\Delta)^{k^2-k(k-1)}=(2\Delta)^k$.
These factors cancel the $(2\Delta)^{-k}$ from the
$k\times k$ determinant of \eqref{eq:edgeprefactorlimit1}.
Thus, at every fixed $k$
\begin{equation}
\lim_{t\to\infty}\ell_t^{-k}W_k(\mathbf w,\mathbf z)
=
[\nu(1-\nu)]^k
\det_{1\le i,j\le k}
\left[\frac{1}{a_i+b_j}\right].
\label{eq:edgeWlimit}
\end{equation}
Note that the anisotropy has disappeared from the leading reservoir correlation. We emphasize that
the Cauchy determinant \eqref{eq:edgeWlimit} is a limiting form of the
interacting correlation, not a finite-time Wick
factorization. It is alternating separately in the
$a_i$ and $b_i$, and hence invariant under simultaneous
permutations of the pairs $(a_i,b_i)$, as required for
the position-sum symmetrization of
Section~\ref{sec:edgecommon}.\\

\noindent The limit \eqref{eq:edgeWlimit} has the determinantal
form \eqref{eq:edgeLaplaceSource} with
$\mathcal L(c)=\nu(1-\nu)/c$, or equivalently the constant
Laplace weight $\varpi(r)=\nu(1-\nu)$. The general Airy-kernel
construction \eqref{eq:edgeAiryKernel} therefore gives
\begin{equation}
K_{\rm Ai}(u,v)=\int_0^\infty
\operatorname{Ai}(u+r)\operatorname{Ai}(v+r)\,\dd r,
\qquad
\mathsf K_{\nu,s}^{\rm mix}
=\nu(1-\nu)\mathsf K_{{\rm Ai},s}.
\label{eq:edgeAirykernel}
\end{equation}
Here $\mathsf K_{{\rm Ai},s}$ denotes the integral operator
with kernel $K_{\rm Ai}$ on $L^2([s,\infty))$.
The $\ell_t^k$ growth in \eqref{eq:edgeWlimit} cancels the
$\ell_t^{-k}$ factor from the contour measures and ordered
position sums in Section~\ref{sec:edgecommon}. Applying
the Fredholm reduction \eqref{eq:edgeFredholmResult}
to the counting coefficients \eqref{eq:Cnm}, we obtain,
for fixed $n,m$ and $k=n+m$,
\begin{equation}
\lim_{t\to\infty}C_{n,m}(x_t(s),t)
=\binom{n+m}{n}e_{n+m}(\mathsf K_{\nu,s}^{\rm mix}).
\label{eq:edgeClimit}
\end{equation}
Thus the singular inner pole compensates the geometric suppression at
every fixed order and the edge at partial filling supports a
nontrivial counting distribution on the cubic scale.\\

\noindent 
The Airy operator $\mathsf K_{\nu,s}^{\rm mix}$ is
positive and trace class on $L^2([s,\infty))$.
The asymptotics \eqref{eq:edgeClimit} therefore have
the form \eqref{eq:generalFredholmcoefficients}, and
the reconstruction of Section~\ref{sec:edgecommon}
gives the limiting counting generating function
\begin{equation}
    \lim_{t\to\infty}
    \mathcal Z_\nu(\zeta|x_t(s),t)
    =
    \det\!\left[
        \id+(\zeta-1)\mathsf K_{\nu,s}^{\rm mix}
    \right],
    \qquad |\zeta|\leq1.
    \label{eq:edgecountlaw}
\end{equation}
In particular, the distribution of the rightmost
particle is obtained by setting $\zeta=0$,
\begin{equation}
    \lim_{t\to\infty}
    \Pr\{X_1(t)<x_t(s)\}
    =
    \det[\id-\mathsf K_{\nu,s}^{\rm mix}].
    \label{eq:mixedrightmost}
\end{equation}
By the point-process reconstruction of
Section~\ref{sec:edgecommon}, the scaled particle
positions converge to an Airy point process
thinned with retention probability $\nu(1-\nu)$,
independently of the fixed nonzero anisotropy.\\

\noindent The thinning parameter $\nu(1-\nu)$ differs from
the free-fermion value $\nu$ derived in~\ref{app:XX}. This distinction originates
from the separation of the two contraction channels
of \eqref{eq:W_onepair}: the outer channel does not
contribute at leading order for fixed nonzero
anisotropy. Since the two poles merge as $\Delta\to0$,
the fixed-anisotropy asymptotics are necessarily
nonuniform in this limit. We resolve this
nonuniformity in the following subsection.

\subsection{Weak-interaction crossover}
\label{sec:weakcrossover}

The fixed-anisotropy asymptotics of Section~\ref{sec:mixededge}
are not uniform as $\Delta\to0$. At the fastest saddle,
$d_{\rm out}(\ii,-\ii)=4\Delta^2$ by
\eqref{eq:edgefixedfactors}, while the inner denominator
$d_{\rm in}$ is of order $\ell_t^{-1}$. The two terms in the
one-pair correlation \eqref{eq:W_onepair} can therefore
contribute at the same order when $\ell_t\Delta^2=O(1)$.
We resolve this competition by taking the double-scaling limit
\begin{equation}
\Delta_t=\kappa \ell_t^{-1/2}=\kappa(2t)^{-1/6},
\qquad \kappa>0\ \text{fixed}.
\label{eq:crossoverscaling}
\end{equation}
The filling $0\le\nu\le1$ is held fixed. This scaling
allows both channels of the reservoir correlation to
survive when $0<\nu<1$, and retains the outer channel
even at  $\nu=1$.\\

\noindent We first expand the ingredients of the exact determinant
\eqref{eq:W_determinant}. With $w_i,z_j$ as in
\eqref{eq:edgevariables} and $c_{ij}=a_i+b_j$,
the denominators and scattering factors defined in
\eqref{eq:W_denominators} and \eqref{eq:W_f} satisfy
\begin{equation}
\begin{aligned}
d_{\rm in}(w_i,z_j)&=\ell_t^{-1}c_{ij}+O(\ell_t^{-2}),\\
d_{\rm out}(w_i,z_j)&=\ell_t^{-1}(c_{ij}+4\kappa^2)+O(\ell_t^{-3/2}),\\
p(w_i,z_j)&=2\kappa \ell_t^{-1/2}+O(\ell_t^{-1}),\\
f(w_i,w_j)&=-2\ii\kappa \ell_t^{-1/2}+O(\ell_t^{-1}),\\
f(z_i,z_j)&=2\ii\kappa \ell_t^{-1/2}+O(\ell_t^{-1}).
\end{aligned}
\label{eq:crossoverfactors}
\end{equation}
For example, $w_i z_j=e^{-c_{ij}/\ell_t}$ and
$d_{\rm out}=1-w_i z_j+2\Delta_t p(w_i,z_j)$.
The contribution $2\Delta_t p\sim4\kappa^2/\ell_t$
now competes directly with $1-w_i z_j\sim c_{ij}/\ell_t$.
Thus both terms in \eqref{eq:W_onepair} survive in the
scaled one-pair limit,
\begin{equation}
\lim_{t\to\infty}\ell_t^{-1}W_1(w_i,z_j)
=\mathcal L_{\nu,\kappa}(c_{ij}),\qquad
\mathcal L_{\nu,\kappa}(c)=\frac{\nu(1-\nu)}{c}
+\frac{\nu^2}{c+4\kappa^2}.
\label{eq:crossoverWonepair}
\end{equation}
In particular, the two poles remain separated by the
finite distance $4\kappa^2$ in the rescaled variables.
The scattering prefactor in the reservoir determinant
is evaluated in the same way as in
\eqref{eq:edgeprefactorlimit}, now using the
expansions \eqref{eq:crossoverfactors}.
We obtain
\begin{align}
    \frac{\displaystyle\prod_{i,j=1}^k p(w_i,z_j)}
    {\displaystyle\prod_{i<j}f(w_i,w_j)f(z_i,z_j)}
    &=
    (2\kappa)^k\ell_t^{-k/2}
    [1+O(\ell_t^{-1/2})],
    \label{eq:crossoverprefactor}\\
    \frac{W_1(w_i,z_j)}{p(w_i,z_j)}
    &=
    \frac{\ell_t^{3/2}}{2\kappa}
    \left[
        \mathcal L_{\nu,\kappa}(c_{ij})+O(\ell_t^{-1/2})
    \right].
    \label{eq:crossoverentries}
\end{align}
As in the fixed-anisotropy calculation, the scattering
normalizations cancel between the prefactor and the
determinant. Thus, at every fixed order $k$ and
$\kappa>0$,
\begin{equation}
    \lim_{t\to\infty}
    \ell_t^{-k}W_k(\mathbf w,\mathbf z)
    =
    \det_{1\leq i,j\leq k}
    \left[
        \frac{\nu(1-\nu)}{a_i+b_j}
        +
        \frac{\nu^2}{a_i+b_j+4\kappa^2}
    \right].
    \label{eq:crossoverWlimit}
\end{equation}
Thus the interacting reservoir correlation again reduces to a
limiting determinant, now with contributions from both
fusion channels. As in \eqref{eq:edgeWlimit}, this
limit is alternating separately in the $a_i$ and $b_i$
and invariant under simultaneous permutations of the
pairs $(a_i,b_i)$. It therefore has the symmetry required
for the position-sum reduction of Section~\ref{sec:edgecommon}.\\

\noindent The function $\mathcal L_{\nu,\kappa}$ in
\eqref{eq:crossoverWonepair} has the Laplace representation
\begin{equation}
\mathcal L_{\nu,\kappa}(c)=\int_0^\infty \varpi_{\nu,\kappa}(r)e^{-cr}\,\dd r,
\qquad \varpi_{\nu,\kappa}(r)=\nu(1-\nu)+\nu^2e^{-4\kappa^2r}.
\label{eq:crossoverLaplace}
\end{equation}
The first term is the inner-channel weight of the
fixed-anisotropy edge; the second is the outer-channel
contribution, which is suppressed over the Laplace scale
$r\gtrsim\kappa^{-2}$. Applying the Airy transformation
\eqref{eq:edgeAiryKernel}, we obtain an integral operator
$\mathsf K_{\nu,\kappa,s}$ on $L^2([s,\infty))$ with the kernel
\begin{equation}
K_{\nu,\kappa}(u,v)=\int_0^\infty
\left[\nu(1-\nu)+\nu^2e^{-4\kappa^2r}\right]
\operatorname{Ai}(u+r)\operatorname{Ai}(v+r)\,\dd r.
\label{eq:crossoverkernel}
\end{equation}
Since \eqref{eq:crossoverWlimit} grows as $\ell_t^k$, it
cancels the net factor $\ell_t^{-k}$ from the contour
measures and position sums in Section~\ref{sec:edgecommon}. The Fredholm reduction
\eqref{eq:edgeFredholmResult} then yields, for fixed
$n,m$ with $k=n+m$,
\begin{equation}
\lim_{t\to\infty}C_{n,m}(x_t(s),t)
=\binom{n+m}{n}e_{n+m}(\mathsf K_{\nu,\kappa,s}).
\label{eq:crossoverClimit}
\end{equation}
Since $0\leq \varpi_{\nu,\kappa}(r)\leq\nu$,
the operator $\mathsf K_{\nu,\kappa,s}$ is positive
and trace class. Applying the reconstruction
\eqref{eq:generalFredholmcountlaw} to
\eqref{eq:crossoverClimit}, we obtain
\begin{equation}
    \lim_{t\to\infty}
    \mathcal Z_\nu(\zeta|x_t(s),t)
    =
    \det\!\left[
        \id+(\zeta-1)\mathsf K_{\nu,\kappa,s}
    \right],
    \qquad |\zeta|\leq1.
    \label{eq:crossovercountlaw}
\end{equation}
The point-process reconstruction of
Section~\ref{sec:edgecommon} further establishes
convergence of the scaled particle positions to
the determinantal point process with weighted
Airy kernel \eqref{eq:crossoverkernel}.
The fixed-order saddle limit used here is controlled by
the moving contours of \eqref{eq:crossovercontour},
uniformly for $\kappa$ in compact subsets of
$(0,\infty)$; see~\ref{app:asymptoticcontrols} for details.\\

\noindent The endpoints of the crossover are particularly simple. For small fixed anisotropy, the crossover time is
$t\sim\Delta^{-6}$, since
$\kappa=\Delta(2t)^{1/6}$. 
For $\kappa\downarrow0$ the weight in
\eqref{eq:crossoverLaplace} approaches $\nu$, while
for $\kappa\to\infty$ it approaches $\nu(1-\nu)$
for every $r>0$. Convergence in the Airy
representation gives
\begin{equation}
\begin{aligned}
\mathsf K_{\nu,\kappa,s}&\longrightarrow
\nu\mathsf K_{{\rm Ai},s}
&& (\kappa\downarrow0),\\
\mathsf K_{\nu,\kappa,s}&\longrightarrow
\nu(1-\nu)\mathsf K_{{\rm Ai},s}
&& (\kappa\to\infty).
\end{aligned}
\label{eq:crossoverendpoints}
\end{equation}
The first limit recovers the free-fermion thinning
parameter $\nu$, while the second gives the interacting
value $\nu(1-\nu)$ of \eqref{eq:edgecountlaw}.
The two edge counting laws are therefore connected
by a crossover on the time scale $t\sim\Delta^{-6}$.
In particular, the noncommutativity of the limits
$t\to\infty$ and $\Delta\to0$ originates from the
coalescence of the two reservoir poles. We emphasize that the endpoints in
\eqref{eq:crossoverendpoints} are obtained by taking
successive limits. In particular, setting $\kappa=0$
directly in \eqref{eq:crossoverfactors} would be
invalid since the leading scattering factors vanish.
\\

\noindent At the pure domain wall, $\nu=1$, the large-$\kappa$
limit of the crossover kernel vanishes altogether.
The first nonvanishing contribution in this limit
matches the rare-particle hierarchy derived in
Section~\ref{sec:purerareproof}.

\subsection{Pure domain wall: rare particles at the cubic edge}
\label{sec:purerareproof}

We now turn to the pure domain wall, $\nu=1$, at fixed
$\Delta>0$. The coefficient $\nu(1-\nu)$ of the inner
pole in \eqref{eq:W_onepair} vanishes. Consequently,
$W_1=1/d_{\rm out}$ is regular at the cubic saddle
$(w_*,z_*)=(\ii,-\ii)$, since
$d_{\rm out}(\ii,-\ii)=4\Delta^2$.
The leading Cauchy singularity of
Section~\ref{sec:mixededge} is therefore absent.
Instead, the asymptotics are determined by the first
nonvanishing term of a confluent determinant.\\

\noindent At $\nu=1$, the one-pair correlation
\eqref{eq:W_onepair} reduces to
$W_1(w,z)=1/d_{\rm out}(w,z)$.
Consequently, the entries of the determinant
in \eqref{eq:W_determinant} are given by
\begin{equation}
L_\Delta(w,z)
=\frac{W_1(w,z)}{p(w,z)}
=\frac{1}{p(w,z)d_{\rm out}(w,z)}
\label{eq:purereducedkernel}
\end{equation}
which is analytic near the cubic saddle
$(w,z)=(\ii,-\ii)$. The determinant
$\det_{i,j}L_\Delta(w_i,z_j)$ vanishes whenever
two bra variables coincide, since two rows become
identical, or whenever two ket variables coincide,
since two columns become identical.
Its first nonvanishing Taylor term must therefore
contain the Vandermonde products
\begin{equation}
\mathcal V_k(\mathbf a)
=\prod_{i<j}(a_j-a_i),
\label{eq:pureVandermonde}
\end{equation}
one for the bra variables and one for the ket
variables. The remaining coefficient is obtained
from a determinant of derivatives of the reduced reservoir kernel $L_\Delta$
\begin{equation}
\left.
\frac{\det_{i,j}L_\Delta(w_i,z_j)}
{\mathcal V_k(\mathbf w)\mathcal V_k(\mathbf z)}
\right|_{\mathbf w=\ii\mathbf1,\,\mathbf z=-\ii\mathbf1}
=
\det_{0\le j,r<k}\left[
\frac{\partial_w^j\partial_z^r L_\Delta(\ii,-\ii)}
{j!\,r!}\right].
\label{eq:pureconfluentidentity}
\end{equation}
Here the quotient is evaluated by analytic continuation to
coincident variables. Thus the reservoir determinant is
controlled by a finite matrix of derivatives of the one-pair
kernel. As in \eqref{eq:edgeprefactorlimit}, the scattering
prefactor in \eqref{eq:W_determinant} tends to $(2\Delta)^k$.
We collect this factor and the confluent determinant into
\begin{equation}
\kappa_k(\Delta)=(2\Delta)^k
\det_{0\le j,r<k}\left[
\frac{\partial_w^j\partial_z^rL_\Delta(\ii,-\ii)}
{j!\,r!}\right],\qquad \kappa_0=1.
\label{eq:purekerneljetidentity}
\end{equation}
In particular, evaluating the first two confluent
determinants gives
\begin{equation}
    \kappa_1(\Delta)=\frac{1}{4\Delta^2},
    \qquad
    \kappa_2(\Delta)=
    \frac{1+4\Delta^2}{256\Delta^8}.
    \label{eq:purefirstamplitudes}
\end{equation}
The amplitudes are strictly positive for every
$k\geq1$ and $\Delta>0$, as follows from the
Gram representation of the reservoir kernel in
Section~\ref{sec:pureballistic}.\\

\noindent In the saddle variables \eqref{eq:edgevariables},
$w_j-w_i=-\ii(a_j-a_i)/\ell_t+O(\ell_t^{-2})$ and
$z_j-z_i=\ii(b_j-b_i)/\ell_t+O(\ell_t^{-2})$.
The phases from the two Vandermondes cancel, giving
\begin{equation}
\lim_{t\to\infty}\ell_t^{k(k-1)}W_k(\mathbf w,\mathbf z)
=\kappa_k(\Delta)\mathcal V_k(\mathbf a)
\mathcal V_k(\mathbf b).
\label{eq:pureWlimit}
\end{equation}
The absence of the inner pole changes the scaling
of the static correlation qualitatively. Instead of
the factor $\ell_t^k$ found at partial filling,
the coalescence of the spectral parameters produces
a suppression $\ell_t^{-k(k-1)}$ from the two
Vandermonde factors. Combining this with the
geometric contribution $\ell_t^{-k}$ in
\eqref{eq:edgegeneralsaddle}, we obtain
\begin{equation}
    C_{n,m}(x_t(s),t)
    =
    O(\ell_t^{-k^2}),
    \qquad k=n+m.
    \label{eq:purerarepowercounting}
\end{equation}
The quadratic hierarchy of scaling exponents thus
originates from the alternating structure of the
regular reservoir determinant at the cubic saddle.
To determine its coefficient, we use the position-sum
symmetrization of \eqref{eq:edgepositionslimit} and the
Airy representation \eqref{eq:edgeAirytransform}. Since
$\mathcal V_k(\mathbf a)=\det_{i,j}[a_i^{j-1}]$,
the required contour transforms are
\begin{equation}
\int_{a_0-\ii\infty}^{a_0+\ii\infty}
\frac{\dd a}{2\pi\ii}\,a^j e^{a^3/3-ua}
=(-1)^j\operatorname{Ai}^{(j)}(u),\qquad j\ge0.
\label{eq:pureAiryderivatives}
\end{equation}
The signs cancel between the bra and ket determinants.
Introduce the Airy-derivative Gram matrix
\begin{equation}
[M_k(s)]_{jr}=\int_s^\infty
\operatorname{Ai}^{(j)}(u)
\operatorname{Ai}^{(r)}(u)\,\dd u,
\qquad 0\le j,r<k.
\label{eq:pureconfluentconstants}
\end{equation}
The same Laplace representation of the position factors
as in Section~\ref{sec:edgecommon} now produces the square
of an Airy-derivative determinant. Integrating it with
Andr\'eief's identity gives, for fixed $n,m$ with $k=n+m$
\begin{equation}
\begin{aligned}
\lim_{t\to\infty}\ell_t^{k^2}C_{n,m}(x_t(s),t)&=\frac{\kappa_k(\Delta)}{n!m!}
\int_{[s,\infty)^k}\prod_{i=1}^k\dd u_i\,
\Bigl(\det_{1\le i,j\le k}
[\operatorname{Ai}^{(j-1)}(u_i)]\Bigr)^2\\
&\quad=\binom{k}{n}\kappa_k(\Delta)
\det M_k(s).
\end{aligned}
\label{eq:purefixedorderlimit}
\end{equation}
The fixed-order saddle deformation is discussed in
~\ref{app:asymptoticcontrols}. The factor
$\binom{k}{n}$ comes from the same
$1/(n!m!)$ position-list normalization as in
\eqref{eq:edgeFredholmResult}. Unlike the partial-filling
case, however, each additional particle now costs an
increasing power of $\ell_t^{-1}$.\\

\noindent 
The hierarchy \eqref{eq:purerarepowercounting}
makes the reconstruction of the probabilities
particularly simple. Already the first truncation
of the inclusion--exclusion expansion
\eqref{P_decomp_C} gives
\begin{equation*}
    \mathbb P_n=C_{n,0}-\mathcal E_{n,1},
    \qquad
    0\leq \mathcal E_{n,1}\leq C_{n,1}
    =O(\ell_t^{-(n+1)^2}).
\end{equation*}
Moreover, summing the squared norm of the
ordered-removal identity \eqref{eq:orderedremoval}
over the $n$ rightmost particle positions and
subsequently dropping the tail projector gives
\begin{equation}
    \mathbb P_n(x,t)
    \leq\mathcal Q_n(x,t)
    \leq C_{n,0}(x,t).
    \label{eq:cumulativebound}
\end{equation}
Consequently, using \eqref{eq:purefixedorderlimit}
and the positivity of $\kappa_n(\Delta)$, we obtain
for every fixed $n\geq1$
\begin{equation}
    \mathbb P_n(x_t(s),t)
    \sim
    \mathcal Q_n(x_t(s),t)
    \sim
    \ell_t^{-n^2}\kappa_n(\Delta)\det M_n(s).
    \label{eq:purerarehierarchy}
\end{equation}
Here the cumulative counting probabilities $\mathcal Q_n$
were defined in \eqref{eq:cumulativecount}.
The Gram determinant is strictly positive since the
Airy function and its first $n-1$ derivatives are
linearly independent on $[s,\infty)$.
In particular, the probabilities of finding at least one,
two, or three particles in the cubic edge scale as
$\ell_t^{-1}$, $\ell_t^{-4}$, and $\ell_t^{-9}$, respectively.
The coefficients $\kappa_n(\Delta)$ can be computed
from \eqref{eq:purekerneljetidentity}.\\

\noindent Since $N_{x_t(s)}\ge1$ precisely when
$X_1(t)\ge x_t(s)$, using
$\kappa_1(\Delta)=1/(4\Delta^2)$ in
\eqref{eq:purerarehierarchy} gives
\begin{equation}
\lim_{t\to\infty}\ell_t\Pr\!\left\{
\frac{X_1(t)-4t}{\ell_t}\ge s\right\}
=\frac{K_{\rm Ai}(s,s)}{4\Delta^2},
\qquad
K_{\rm Ai}(s,s)=\int_s^\infty\operatorname{Ai}(u)^2\,\dd u.
\label{eq:purerightmosttail}
\end{equation}
Thus the cubic edge is empty with probability tending
to one. Equation~\eqref{eq:purerightmosttail} describes
a rare-event tail rather than a normalized distribution.
Conditioning on the rightmost particle lying beyond a
fixed scaled position $s_0$ gives
\begin{equation}
\lim_{t\to\infty}\Pr\!\left\{
\frac{X_1(t)-4t}{\ell_t}\ge s\ \bigg|\
\frac{X_1(t)-4t}{\ell_t}\ge s_0\right\}
=\frac{K_{\rm Ai}(s,s)}{K_{\rm Ai}(s_0,s_0)},
\qquad s\ge s_0.
\label{eq:purerightmostconditional}
\end{equation}
The same calculation also determines the joint
positions of the rare particles. Restricting the
position sum in \eqref{eq:countprojector} to a
subregion of the ordered positions and applying
the first truncation of \eqref{P_decomp_C}, the
error remains bounded by the unrestricted
coefficient $C_{n,1}$. The leading asymptotics
are therefore obtained by restricting the
position integral in \eqref{eq:purefixedorderlimit}
to the corresponding subregion of scaled
coordinates.
Conditioned on exactly $n$ particles beyond
$x_t(s)$, their ordered scaled positions
$u_1>\cdots>u_n\geq s$ consequently have the
limiting joint density
\begin{equation}
\frac{\Bigl(\det_{1\le i,j\le n}
[\operatorname{Ai}^{(j-1)}(u_i)]\Bigr)^2}
{\det M_n(s)}.
\label{eq:pureconditionalpositions}
\end{equation}
Normalization follows from Andr\'eief's identity and
\eqref{eq:pureconfluentconstants}. In both conditional
laws the anisotropy-dependent prefactor cancels.\\

\noindent The rare-particle hierarchy can also be matched
to the large-$\kappa$ limit of the weak-interaction
crossover of Section~\ref{sec:weakcrossover}.
At $\nu=1$, the Fredholm coefficients of the
crossover kernel satisfy
\begin{equation}
    e_k(\mathsf K_{1,\kappa,s})
    \sim
    (4\kappa^2)^{-k^2}\det M_k(s),
    \qquad \kappa\to\infty,
    \label{eq:crossoverlargekappa}
\end{equation}
while the confluent amplitudes obey
\begin{equation}
    \kappa_k(\Delta)
    \sim
    (4\Delta^2)^{-k^2},
    \qquad \Delta\downarrow0.
    \label{eq:pureweakamplitudes}
\end{equation}
Both relations are derived in~\ref{app:asymptoticcontrols}.
Using $\kappa^2=\ell_t\Delta^2$, the two hierarchies
agree to leading order. This matching concerns
successive limits rather than a uniform expansion
at fixed anisotropy.
The rightmost particle also has a nontrivial
ballistic-scale distribution, which we consider next.

\subsection{Pure domain wall: ballistic counting statistics}
\label{sec:pureballistic}

The results of Section~\ref{sec:purerareproof}
show that, at the pure domain wall, the cubic
edge is empty with probability tending to one.
The cubic-scale rare-particle law therefore
does not describe the typical position of
the rightmost particle. To resolve its
distribution, we consider observation cuts
on ballistic rays, $x=\lfloor vt\rfloor$,
with fixed $0<v<4$.\\

\noindent The starting point remains the exact contour
representation \eqref{eq:Cnmcontour} and the
reservoir determinant \eqref{eq:W_determinant}.
Instead of expanding about the cubic saddle,
we now retain the momentum dependence of
the scalar propagator and the reservoir
correlation. We take $\Delta>0$ throughout.
Parametrize the physical
spectral circle by
\begin{equation}
z(q)=e^{-\ii q},\qquad w(q)=e^{\ii q},\qquad
\varepsilon(q):=E(z(q))=4\cos q-4\Delta,\qquad v(q)=4\sin q.
\label{eq:puremomentum}
\end{equation}
The maximal velocity $v=4$ occurs at $q=\pi/2$,
corresponding to the cubic saddles of
\eqref{eq:edgevariables}. We first evaluate the
static correlation on this physical momentum circle.
At $\nu=1$, the inner-pole contribution to
\eqref{eq:W_onepair} vanishes, leaving
$W_1=1/d_{\rm out}$. Thus the entries of the exact
determinant \eqref{eq:W_determinant} are given by
$L_\Delta=1/(p\,d_{\rm out})$, as in
\eqref{eq:purereducedkernel}.
For $z_i=e^{-\ii q_i}$, the scattering factors satisfy
\begin{equation}
p(z_i^{-1},z_j)=-\frac{f(z_j,z_i)}{z_i},
\qquad
f(z_i^{-1},z_j^{-1})
=\frac{f(z_j,z_i)}{z_i z_j}.
\label{eq:purephysicalidentities}
\end{equation}
Consequently, the factors involving distinct indices
cancel in the scattering prefactor
\begin{equation}
\frac{\displaystyle\prod_{i,j=1}^k p(z_i^{-1},z_j)}
{\displaystyle\prod_{i<j}f(z_i^{-1},z_j^{-1})f(z_i,z_j)}
=\prod_{i=1}^k b_\Delta(q_i),
\qquad b_\Delta(q)=2(\Delta-\cos q).
\label{eq:purephysicalprefactor}
\end{equation}
Absorbing these factors symmetrically into the
determinant entries, we introduce the momentum kernel
\begin{equation}
K_\Delta^{\rm bal}(q,q')=
\frac{\sqrt{b_\Delta(q)b_\Delta(q')}}
{p(e^{\ii q},e^{-\ii q'})
d_{\rm out}(e^{\ii q},e^{-\ii q'})}.
\label{eq:pureballistickernel}
\end{equation}
The exact reservoir correlation on the physical circle
then takes the determinantal form
\begin{equation}
W_k(\overline{\mathbf z},\mathbf z)
=\det_{1\le i,j\le k}K_\Delta^{\rm bal}(q_i,q_j),
\qquad z_i=e^{-\ii q_i}.
\label{eq:purediagonalgram}
\end{equation}
This is the ballistic analogue of the limiting reservoir
determinants in \eqref{eq:edgeWlimit} and
\eqref{eq:crossoverWlimit}. Here, however, the
determinantal structure holds exactly on the physical
momentum diagonal, rather than emerging only after
a cubic-saddle limit.
We restrict attention to a sufficiently small arc
around $q=\pi/2$, where $\Delta-\cos q>0$.
On this arc the kernel is regular and admits a positive
Gram representation. To see this, define
\begin{equation}
\begin{gathered}
\alpha(q)=\Delta-e^{-\ii q},\qquad
\beta(q)=2\Delta-e^{-\ii q},\\
\psi_\ell(r;q)=e^{-2\ii q}\sqrt{b_\Delta(q)}\,
e^{-r\alpha(q)}\beta(q)^{-\ell},
\qquad \ell\ge1.
\end{gathered}
\label{eq:pureGramvectors}
\end{equation}
Since $\Re\alpha(q)>0$ and $|\beta(q)|>1$,
the exponential integral and geometric series converge
\begin{equation}
K_\Delta^{\rm bal}(q,q')
=\sum_{\ell=1}^\infty\int_0^\infty
\psi_\ell(r;q)\overline{\psi_\ell(r;q')}\,\dd r.
\label{eq:purekernelGram}
\end{equation}

\noindent The same Gram representation also establishes
the strict positivity of the confluent amplitudes
\eqref{eq:purekerneljetidentity}. Setting
$q_*=\pi/2$, the change of variables
$w=e^{\ii q}$ and $z=e^{-\ii q'}$, together with
the factors $\sqrt{b_\Delta(q)b_\Delta(q')}$ in
\eqref{eq:pureballistickernel}, gives
\begin{equation}
    \kappa_k(\Delta)
    =
    \det_{0\leq j,r<k}
    \left[
        \left.
        \frac{\partial_q^j\partial_{q'}^r
        K_\Delta^{\rm bal}(q,q')}
        {j!\,r!}
        \right|_{q=q'=q_*}
    \right].
    \label{eq:pureamplitudeGram}
\end{equation}
Indeed, the transformations of the derivative
matrices are triangular, with
$\partial_qw|_{q_*}=\partial_{q'}z|_{q_*}=-1$
and $b_\Delta(q_*)=2\Delta$.
By \eqref{eq:purekernelGram}, the determinant
\eqref{eq:pureamplitudeGram} is a Gram determinant
of the first $k$ momentum derivatives of the
vectors $\psi_\ell(r;q)$. These derivatives
are linearly independent: already at $\ell=1$,
the derivative of order $j$ is the common
exponential $e^{-r\alpha(q_*)}$ multiplied by
a polynomial of degree $j$ in $r$, with nonzero
leading coefficient since $\alpha'(q_*)\ne0$. We then have
\begin{equation}
    \kappa_k(\Delta)>0,
    \qquad \Delta>0,\quad k\geq1.
\end{equation}
Thus $K_\Delta^{\rm bal}$ is positive and defines a
trace-class operator on compact subarcs of this region.
Its diagonal simplifies to
\begin{equation}
K_\Delta^{\rm bal}(q,q)
=\frac{1}{4\Delta(\Delta-\cos q)}.
\label{eq:pureballisticdiagonal}
\end{equation}
The same arc is the domain where the reservoir
vectors are normalizable. Let
$|\Omega\rangle=\bigotimes_{x<0}\ket \uparrow_x$
denote the fully occupied left reservoir, and define
$|\Omega_x\rangle=\sigma^-_{-x}|\Omega\rangle$
as the state with a single hole at site $-x$,
counted from the boundary. The triangular form of the folded
vertex $V_x$ \eqref{V_tri} then gives
\begin{equation}
G(z)|\Omega\rangle
=-\frac1{d(z)}\sum_{\ell\ge1}
\left(\frac{z}{d(z)}\right)^{\ell-1}
|\Omega_\ell\rangle.
\label{eq:pureoneholevector}
\end{equation}
Since the one-hole states are orthonormal, this
vector is normalizable when $|z/d(z)|<1$.
For $z=e^{-\ii q}$, its squared norm is $\|G(e^{-\ii q})|\Omega\rangle\|^2
=\frac{1}{|d(e^{-\ii q})|^2-1}
=\frac{1}{4\Delta(\Delta-\cos q)}$, in agreement with \eqref{eq:pureballisticdiagonal}. 
To evaluate the counting coefficients on ballistic
rays, it is convenient to return to the
operator-valued contour representation
\eqref{eq:wordcontour}. Introduce the reservoir
vector
\begin{equation}
    \Psi_k(\mathbf z)
    =
    G(z_k)\cdots G(z_1)|\Omega\rangle,
    \label{eq:ballisticsourcevector}
\end{equation}
whose scalar products are the static correlations
\begin{equation*}
    \langle\Psi_k(\overline{\mathbf w})|
    \Psi_k(\mathbf z)\rangle
    =
    W_k(\mathbf w,\mathbf z).
\end{equation*}
The corresponding propagated amplitude is
\begin{equation}
    \Phi_t(\mathbf p)
    =
    \oint_{\Gamma^k}
    \prod_{i=1}^k
    \left[
        \frac{\dd z_i}{2\pi\ii}\,
        z_i^{p_i}e^{-\ii tE(z_i)}
    \right]
    \Psi_k(\mathbf z).
    \label{eq:ballisticpropagatedvector}
\end{equation}
By \eqref{eq:Cnm} and \eqref{eq:wordcontour},
the counting coefficient is its squared norm
restricted to the ordered position lists,
\begin{equation}
    C_{n,m}(x,t)
    =
    \sum_{\substack{
        x\leq p_n<\cdots<p_1\\
        x\leq p_{n+1}\leq\cdots\leq p_k
    }}
    \|\Phi_t(\mathbf p)\|^2.
    \label{eq:ballisticprojectednorm}
\end{equation}
Thus the ballistic position restriction acts
on a $k$-coordinate amplitude with values in
the reservoir Hilbert space. Its propagation
is scalar in each of the $k$ position coordinates,
while the interacting correlations remain
encoded in $\Psi_k$.\\

\noindent For sufficiently small spectral parameters,
$\Psi_k$ is analytic as a reservoir-valued
function. It extends to neighborhoods of the
regular momentum arc by analytic continuation
of its scalar-product kernel
\eqref{eq:W_determinant}. Indeed, regularity of
this kernel in both sets of spectral parameters
bounds the norms of the Taylor coefficients of
$\Psi_k$ through the corresponding mixed
derivatives of $W_k$. Cauchy estimates then
give local convergence of the reservoir-valued
Taylor series.\\
At $\nu=1$, the mixed inner poles are absent,
so this continuation can be performed in the
pole-free region of~\ref{app:asymptoticcontrols},
including a sufficiently small neighborhood of
the physical momentum arc around $q=\pi/2$.
In particular, the norm of the continued
reservoir vector is finite and given by
\eqref{eq:purediagonalgram}.\\

\noindent 
We now evaluate the ballistic position restriction
in \eqref{eq:ballisticprojectednorm}. Let $J$ denote the regular part of the physical
momentum circle retained by the contour deformation
of~\ref{app:asymptoticcontrols}.
For rays above the sufficient velocity threshold
specified below, only the contribution from $J$
survives.
The corresponding momentum amplitude is
\begin{equation*}
    \widetilde\Psi_k(\mathbf q)
    =
    \prod_{i=1}^k
    \left[e^{-\ii q_i}\mathds{1}_{J}(q_i)\right]
    \Psi_k(e^{-\ii q_1},\ldots,e^{-\ii q_k}),
\end{equation*}
where the factors $e^{-\ii q_i}$ originate from
the contour measures and do not affect its
squared norm.
The scalar propagator in each momentum coordinate
is $U_t=e^{-\ii tE(q)}$. With the position
operator $X=-\ii\partial_q$, we have
\begin{equation}
    U_t^\dagger\frac Xt U_t
    =
    4\sin q+\frac Xt.
    \label{eq:purevelocityoperator}
\end{equation}
Hence the scaled position of each coordinate
converges, in the sense of its spectral
distribution, to the corresponding group
velocity $v(q)=4\sin q$.
Since the position operators on different
coordinates commute, the same limit applies
jointly to the $k$ coordinates of
\eqref{eq:ballisticprojectednorm}. The restriction
$p_i\geq\lfloor vt\rfloor$ becomes a restriction
to momenta in the interval
\begin{equation}
    I_v=
    \bigl(\arcsin(v/4),\,
    \pi-\arcsin(v/4)\bigr),
    \label{eq:purevelocitywindow}
\end{equation}
while the two position-list orderings become
the corresponding orderings of the group
velocities. The boundaries where two velocities
coincide have zero momentum measure.

The squared norm of the momentum amplitude
is the diagonal reservoir determinant
\eqref{eq:purediagonalgram}, which is invariant
under permutations of the momentum coordinates.
Consequently, integration over the ordered
velocity regions gives precisely the factors
$1/n!$ and $1/m!$ relative to integration over
the full domain $I_v^k$.
As shown in \ref{app:asymptoticcontrols},
the contour construction yields the sufficient
lower velocity threshold
\begin{equation}
v_*(\Delta)\leq
\begin{cases}
4\sqrt{1-\Delta^2},
&0<\Delta\leq1/\sqrt{2},\\[4pt]
\displaystyle
\frac{2(1-1/(4\Delta^2))}{\log(2\Delta)},
&\Delta>1/\sqrt{2}.
\end{cases}
\label{eq:pureballisticthreshold}
\end{equation}
We therefore obtain, for $v_*(\Delta)<v<4$,
\begin{equation}
\begin{aligned}
\lim_{t\to\infty}C_{n,m}(\lfloor vt\rfloor,t)
&=\frac1{n!m!}\int_{I_v^k}
\prod_{i=1}^k\frac{\dd q_i}{2\pi}\,
\det_{i,j}[K_\Delta^{\rm bal}(q_i,q_j)]\\
&=\binom{k}{n}e_k(\mathsf K_{\Delta,v}^{\rm bal}),
\end{aligned}
\label{eq:pureballisticC}
\end{equation}
where $\mathsf K_{\Delta,v}^{\rm bal}$ acts on
$L^2(I_v,\dd q/(2\pi))$ with kernel
\eqref{eq:pureballistickernel}. Since the operator
is positive and trace class, the asymptotics
\eqref{eq:pureballisticC} have the form
\eqref{eq:generalFredholmcoefficients}.
Applying \eqref{eq:generalFredholmcountlaw},
we obtain the limiting counting generating function
\begin{equation}
    \lim_{t\to\infty}
    \mathcal Z_1(\zeta|\lfloor vt\rfloor,t)
    =
    \det[\id+(\zeta-1)\mathsf K_{\Delta,v}^{\rm bal}],
    \qquad |\zeta|\leq1.
    \label{eq:pureballisticPGF}
\end{equation}
Setting $\zeta=0$ gives the empty-tail probability
and hence the distribution of the rightmost particle
on the ballistic scale,
\begin{equation}
    \lim_{t\to\infty}
    \Pr\{X_1(t)<\lfloor vt\rfloor\}
    =
    F_\Delta^{\rm bal}(v),
    \qquad
    F_\Delta^{\rm bal}(v)
    =
    \det[\id-\mathsf K_{\Delta,v}^{\rm bal}].
    \label{eq:pureballisticCDF}
\end{equation}
Unlike the cubic-edge rare-particle law
\eqref{eq:purerightmosttail}, the ballistic counting
law has a nontrivial limiting distribution without
additional rescaling of the probabilities.\\

\noindent Finally, we compare the ballistic rightmost-particle law
\eqref{eq:pureballisticPGF} with the rare-particle cubic-edge
asymptotics of Section~\ref{sec:purerareproof}.
The observation cuts $x=vt$ and $x=4t+s\ell_t$ coincide,
up to integer rounding, when $4-v=-2s/\ell_t^2$.
Thus the limit $v\uparrow4$ of the ballistic distribution
can be compared with the large-negative-$s$ tail of
the cubic-edge result.
As $v\uparrow4$, the momentum interval $I_v$ shrinks
towards $\pi/2$. Using the diagonal kernel
\eqref{eq:pureballisticdiagonal} and the Fredholm
expansion, we find
\begin{equation}
1-F_\Delta^{\rm bal}(v)\sim
\tr\mathsf K_{\Delta,v}^{\rm bal}
\sim\frac{1}{4\pi\Delta^2}
\arccos\!\left(\frac v4\right),
\qquad v\uparrow4.
\label{eq:pureballisticmatching}
\end{equation}
Since $4-v\sim2\arccos(v/4)^2$, the matching
relation gives
$1-F_\Delta^{\rm bal}(v)\sim\sqrt{-s}/(4\pi\Delta^2\ell_t)$.
This agrees with the large negative-$s$ behavior
$K_{\rm Ai}(s,s)\sim\sqrt{-s}/\pi$ of the cubic-edge
tail \eqref{eq:purerightmosttail}, so that the two formulas have matching
leading tails. The ballistic Fredholm law \eqref{eq:pureballisticPGF}
is established on the outer velocity interval
$v_*(\Delta)<v<4$, with the threshold $v_*(\Delta)$
in general reflecting the limitations of the contour
construction rather than a physical transition.
For $0<\Delta\leq1/\sqrt{2}$, however, this interval
exhausts the range of velocities on which the momentum
kernel defines a positive trace-class operator,
as can be seen from its diagonal \eqref{eq:pureballisticdiagonal}.

\section{Numerical tests of the edge laws}
\label{sec:numericaltests}

We numerically test the edge counting law at partial
filling, derived in Section~\ref{sec:mixededge}, and
the rare-particle hierarchy at the pure domain wall,
derived in Section~\ref{sec:purerareproof}.
For the numerical simulations, we employ an integrable
brickwork discretization of the XXZ dynamics
\eqref{eq:H_def2} with a finite time step $\tau$.\\

\noindent The circuit belongs to the six-vertex
integrable family and recovers the continuous-time
XXZ dynamics as $\tau\to0$. Although for simplicity
of presentation we have restricted the derivations
in Sections~\ref{sec:model}--\ref{sec:asymptotics}
to continuous time, the same microscopic techniques
yield analogous edge laws at finite $\tau$.
The functional form of the laws is unchanged, with
the anisotropy $\Delta$ replaced by that of the
underlying six-vertex model while the front velocity
and cubic scaling length determined by the
one-particle Floquet dispersion. We specify these
quantities below, allowing for a parameter-free
comparison with the analytical predictions.

\subsection{Discrete-time dynamics}
\label{sec:numconventions}

We consider a two-site gate defined directly
from the Hamiltonian density $h_{x,x+1}$
\eqref{eq:H_def2},
\begin{equation}
\textrm{U}_{x,x+1}(\tau)
=e^{\ii\tau h_{x,x+1}/2},
\label{eq:numgate}
\end{equation}
which, in the canonical basis
$\{|\uparrow\uparrow\rangle,
|\uparrow\downarrow\rangle,
|\downarrow\uparrow\rangle,
|\downarrow\downarrow\rangle\}$
reads
\begin{equation}
\textrm{U}{(\tau)}
=
\begin{pmatrix}
e^{\ii\tau\Delta/2}&0&0&0\\
0&e^{-\ii\tau\Delta/2}\cos \tau&\ii e^{-\ii\tau\Delta/2 }\sin \tau&0\\
0&\ii e^{-\ii\tau\Delta/2}\sin \tau&e^{-\ii\tau\Delta/2}\cos \tau&0\\
0&0&0&e^{\ii\tau\Delta/2}
\end{pmatrix}
\label{eq:numgatecomponents}
\end{equation}
The gate \eqref{eq:numgate} is unitary and conserves
the total third component of spin on the two sites,
$[\textrm{U}_{x,x+1},\sigma_x^3+\sigma_{x+1}^3]=0$.
On a periodic lattice of even length $L$, we define
the even and odd layers
\begin{equation}
    \textrm{U}_{\rm even}(\tau)
    =
    \prod_{x\in2\mathbb Z}\textrm{U}_{x,x+1}(\tau),
    \qquad
    \textrm{U}_{\rm odd}(\tau)
    =
    \prod_{x\in2\mathbb Z+1}\textrm{U}_{x,x+1}(\tau),
    \label{eq:numbrickwork}
\end{equation}
where spatial indices are understood modulo $L$.
One Floquet period consists of an even and an odd
layer, so that the propagator after $T$ periods is
\begin{equation}
    \textrm{U}_\tau(T)
    =
    [\textrm{U}_{\rm odd}(\tau)
    \textrm{U}_{\rm even}(\tau)]^T.
    \label{discrete_U}
\end{equation}
In accordance with the continuous-time convention
of Section~\ref{sec:model}, the Heisenberg evolution
of an operator is given by
$O(T)=\textrm{U}_\tau(T)O\textrm{U}_\tau^\dagger(T)$.
The continuous-time evolution is recovered in the
Trotter limit at fixed physical time $t=T\tau/2$,
\begin{equation}
    e^{\ii tH}
    =
    \lim_{T\to\infty}\textrm{U}_{2t/T}(T).
    \label{cont_time}
\end{equation}
In our simulations we always use $L > 4T$ to avoid finite-size effects. We use the same initial density matrix $\rho_\nu$ \eqref{eq:initial}, right-tail occupation $N_x$ \eqref{n_def} and counting probabilities $\mathbb P_n(x,T)$ \eqref{P_def} as in the continuous-time setting.

\paragraph{Vertex-model anisotropy.}
At finite $\tau$, the anisotropy of the six-vertex
model associated with the gate \eqref{eq:numgate}
differs from that of the Hamiltonian density
\eqref{eq:H_def2}. Indeed, the gate is proportional
to the braided $R$-matrix associated with
\eqref{eq:Rmatrix}, with vertex weights
\begin{equation}
a=e^{\ii\tau\Delta},\qquad
b=\ii\sin\tau,\qquad
c=\cos\tau,
\end{equation}
up to a common scalar factor. The corresponding
vertex-model anisotropy is therefore
\begin{equation}
\Delta_\tau
=\frac{a^2+b^2-c^2}{2ab}
=\frac{\sin(\tau\Delta)}{\sin\tau}.
\label{eq:numvertexanisotropy}
\end{equation}
The two anisotropies coincide in the continuous-time
limit, $\Delta_\tau\to\Delta$ as $\tau\to0$, and
at the isotropic point, $\Delta_\tau=\Delta=1$.
At finite $\tau$, however, the parameter of the
underlying six-vertex model is $\Delta_\tau$.
Consequently, in transferring the anisotropy-dependent
amplitudes of Section~\ref{sec:purerareproof} to the
discrete-time dynamics, we evaluate them at
$\Delta_\tau$ rather than $\Delta$.

\paragraph{Edge variables.}
The front velocity and cubic scaling length are
determined by the one-particle Floquet dispersion.
In the one-particle sector, the anisotropy contributes
only a momentum-independent phase to the propagator.
After removing this phase, the two Floquet eigenvalues
are $e^{\pm\ii\omega(q)}$, where
\begin{equation}
    \cos\omega(q)
    =
    \cos^2\tau-\sin^2\tau\cos(2q).
\end{equation}
For $0<\tau<\pi/2$, the dispersion branch
$\omega(q)=2\arcsin(\sin\tau\cos q)$ has the
expansion
\begin{equation}
    \omega(\pi/2+\delta)
    =
    -2\sin\tau\,\delta
    +\frac{\sin\tau\cos^2\tau}{3}\delta^3
    +O(\delta^5).
\end{equation}
The maximal one-particle velocity per Floquet period
and the cubic edge scale are therefore
\begin{equation}
    v_{\rm c}(\tau)=2\sin\tau,
    \qquad
    \ell_{T,\tau}^3=T\sin\tau\cos^2\tau,
    \qquad
    s=\frac{x-v_{\rm c}(\tau)T}{\ell_{T,\tau}}.
    \label{eq:numscales}
\end{equation}
The coordinate $s$ is the discrete-time analogue of the
continuous-time edge coordinate in \eqref{eq:edgescaling};
it is denoted by $\xi$ in the numerical figures.
Both the front velocity and the scaling length are
independent of the anisotropy, as in the continuous-time
calculation. In the Trotter limit \eqref{cont_time},
we recover $v_{\rm c}(\tau)T\to4t$ and $\ell_{T,\tau}^3\to2t$,
in agreement with \eqref{eq:edgescaling}.

\paragraph{Two-site spatial averaging.}
The alternating even and odd layers of the circuit
break invariance under translations by a single
lattice site, resulting in a two-site modulation
of the edge observables. To suppress this modulation,
we average measurements at neighboring cuts.
For a cut-dependent quantity $Q(x,T)$, we define
\begin{equation}
    \widehat Q(x+\tfrac12,T)
    =
    \frac{Q(x,T)+Q(x+1,T)}{2},
    \qquad
    s_{x+1/2}
    =
    \frac{x+\tfrac12-v_{\rm c}(\tau)T}{\ell_{T,\tau}}.
    \label{eq:numcellaverage}
\end{equation}
We apply this prescription to the counting
probabilities $\mathbb P_n$ and the cumulative
counting probabilities $\mathcal Q_n$. The averaging cancels
the leading staggered contribution without modifying
the asymptotic edge laws. In the numerical figures,
the spatial coordinate of an averaged quantity
refers to the midpoint of the two cuts.

\subsection{Tensor-network simulations}
\label{sec:nummethod}

We simulate the brickwork circuit \eqref{discrete_U}
using the ITensor library in Julia.
At partial filling, $0<\nu<1$, the initial state
$\rho_\nu$ is mixed. Rather than sampling an ensemble
of pure states, we evolve the density matrix directly,
representing it as a matrix-product state in the
vectorized local operator space
$\{|\sigma\rangle\langle\sigma'|\}$ of dimension four.
In the conventions of Section~\ref{sec:numconventions},
the time-evolved density matrix is
\begin{equation}
    \rho_\nu(T)
    =
    \textrm{U}_\tau^\dagger(T)
    \rho_\nu
    \textrm{U}_\tau(T).
\end{equation}
Accordingly, in the vectorized representation each
two-site gate acts as
$\textrm{U}_{x,x+1}^\dagger
\otimes\textrm{U}_{x,x+1}^{\mathsf T}$,
with the tensor factors referring to the ket and bra
degrees of freedom, respectively.
We exploit conservation of the difference between
the ket and bra particle numbers to obtain a
block-sparse tensor-network representation.

At the pure domain wall, $\nu=1$, we instead evolve
the wavefunction directly as a matrix-product state
with local dimension two, exploiting conservation
of the total particle number. We perform simulations
at bond dimensions $\chi=2^8,2^9,2^{10}$ to assess
convergence with respect to the truncation of the
matrix-product representation.\\

\noindent To reduce the computational cost, we restrict the
evolution to the light cones relevant for the edge
observables. Gates outside the forward light cone
of the initial interface leave the homogeneous
reservoir or vacuum unchanged, while gates outside
the backward light cone of the measured region
cannot influence its final state. Both sets of
gates can therefore be omitted exactly, see Fig.~\ref{fig:numspacetime}. We measure
the counting statistics in the front window
\begin{equation}
    x\ge x_{\min}=\lfloor v_{\rm c}(\tau)T-4\ell_{T,\tau}\rfloor.
    \label{eq:numwindow}
\end{equation}
In the density-matrix calculation, sites that can
no longer influence this window are traced out
during the evolution.
The full counting statistics are extracted from
the evolved density matrix by contracting the
generating function as
\begin{equation}
\mathcal Z_\nu(\zeta|x,T)
=\frac{\tr\left[
\rho_\nu(T)\,
\prod_{y\ge x}
(\mathds{1}-n_y+\zeta n_y)\right]}
{\tr\rho_\nu(T)}
=\sum_{n\ge0}\zeta^n\mathbb P_n(x,T).
\label{eq:numcountingpoly}
\end{equation}
The contraction is performed simultaneously for
all particle numbers so that a single
sweep yields $\mathbb P_n(x,T)$ for every cut
in the measured window. For the pure-state
calculations, the same probabilities are obtained
directly from the particle-number-resolved Schmidt
weights.

\subsection{Edge fluctuations at $\nu = 1/2$}
\label{sec:numhalf}

We first consider the expansion of a half-filled
reservoir, $\nu=1/2$, focusing on the distribution
of the rightmost particle $X_1(T)$. As discussed
in Section~\ref{sec:model}, its cumulative distribution
is given by the empty-tail probability
$\mathbb P_0(x,T)=\Pr\{X_1(T)<x\}$.\\

\noindent We introduce the family of distribution functions
\begin{equation}
    F_\theta(s)
    =
    \det\left[
        \id-\theta\mathsf K_{{\rm Ai},s}
    \right],
    \label{eq:numthinnedcdf}
\end{equation}
where $\mathsf K_{{\rm Ai},s}$ is the Airy integral operator
with kernel \eqref{eq:edgeAirykernel} and $\theta$ is the
thinning parameter. The interacting edge counting
law \eqref{eq:edgecountlaw} predicts
$\theta=\nu(1-\nu)$, whereas the free-fermion
result \eqref{eq:XXedgecountlaw} gives $\theta=\nu$.
The corresponding predictions at half filling
for the discrete-time dynamics are
\begin{equation}
    \lim_{T\to\infty}
    \mathbb P_0\left(
        \lfloor v_{\rm c}(\tau)T+s\ell_{T,\tau}\rfloor,T
    \right)
    =
    \begin{cases}
        F_{1/4}(s), & \Delta_\tau\ne0,\\
        F_{1/2}(s), & \Delta_\tau=0,
    \end{cases}
    \label{eq:numhalfprediction}
\end{equation}
with the edge variables given by \eqref{eq:numscales}.
Thus the two predictions differ solely in their
thinning parameter, despite the identical front
velocity and cubic scaling length.\\

\noindent Figure~\ref{fig:numhalf} compares the numerical
distributions with the predictions
\eqref{eq:numhalfprediction} for three anisotropies,
covering the easy-plane, isotropic and easy-axis
regimes. The theoretical distributions are evaluated
as Fredholm determinants using Gauss--Legendre
quadrature. No fitting parameters are involved:
the edge variables are fixed by \eqref{eq:numscales}
and the thinning parameters by the respective
analytical results.\\

\noindent For all three anisotropies, the distributions
approach the interacting prediction $F_{1/4}$
with increasing evolution time, rather than the
free-fermion prediction $F_{1/2}$. Finite-time
corrections are more pronounced at the smallest
anisotropy, consistent with the nonuniformity of
the asymptotics near the free-fermion point
discussed in Section~\ref{sec:weakcrossover}.
The results thus support both the independence
of the limiting distribution from the anisotropy
and the predicted interaction-induced change
of the thinning parameter.

\FloatBarrier
\subsection{Edge fluctuations of the pure domain wall}
\label{sec:numpure}

We now consider the expansion of the pure domain
wall, $\nu=1$, for which the probability of finding
particles in the cubic edge region vanishes at
large times. To resolve the remaining fluctuations,
we study the cumulative counting probabilities
$\mathcal Q_n(x,T)$ defined in
\eqref{eq:cumulativecount}.\\

\noindent According to the rare-particle hierarchy
\eqref{eq:purerarehierarchy}, these probabilities
scale as $\ell_{T,\tau}^{-n^2}$ in the cubic edge region.
The scaling exponents and functions are independent
of the anisotropy, which enters only through the
amplitudes $\kappa_n$. Using the first two amplitudes
\eqref{eq:purefirstamplitudes}, evaluated at the
vertex-model anisotropy \eqref{eq:numvertexanisotropy},
the corresponding predictions for the discrete-time
dynamics are
\begin{equation}
\begin{aligned}
    \frac{\ell_{T,\tau}}{\kappa_1(\Delta_\tau)}
    \mathcal Q_1(x,T)
    &\longrightarrow K_{\rm Ai}(s,s),\\
    \frac{\ell_{T,\tau}^4}{\kappa_2(\Delta_\tau)}
    \mathcal Q_2(x,T)
    &\longrightarrow \det M_2(s),
\end{aligned}
\label{eq:numpurepredictions}
\end{equation}
where $M_2$ is the Airy-derivative Gram matrix
defined in \eqref{eq:pureconfluentconstants}.
The leading finite-time prediction for the distribution
of the rightmost particle follows from
$\mathbb P_0=1-\mathcal Q_1$,
\begin{equation}
    \mathbb P_0(x,T)
    =
    1-\frac{K_{\rm Ai}(s,s)}
    {4\Delta_\tau^2\ell_{T,\tau}}
    +o(\ell_{T,\tau}^{-1}).
    \label{eq:numpurecdf}
\end{equation}
In contrast to the limiting distribution at partial
filling, this prediction depends explicitly on both
the evolution time and the anisotropy.\\

\noindent 
Figure~\ref{fig:numpure}(a) compares the distribution
of the rightmost particle at $T=512$ with the
leading-order prediction \eqref{eq:numpurecdf}.
Unlike the free-fermion domain wall, for which the
cubic-scale distribution converges to the GUE
Tracy--Widom distribution $F_1$, the interacting
domain wall has a cubic edge that becomes empty
with probability tending to one. The nontrivial
information is contained in the finite-time
deviations from unity.

To resolve these rare fluctuations, we rescale the
first two cumulative counting probabilities according
to \eqref{eq:numpurepredictions}, factoring out the
anisotropy-dependent amplitudes.
The resulting curves, shown in
Fig.~\ref{fig:numpure}(b) and (c), collapse onto the
respective anisotropy-independent scaling functions
with increasing evolution time.
This parameter-free collapse tests not only the
scaling exponents and functions, but also the predicted
anisotropy dependence of their amplitudes.
In particular, the amplitudes are evaluated at
$\Delta_\tau$, rather than at the anisotropy $\Delta$
of the Hamiltonian density.
The anomalous suppression of the two-particle
probability is particularly noteworthy. At fixed
scaled position $s$, the predictions imply
\begin{equation}
    \mathcal Q_1=O(T^{-1/3}),
    \qquad
    \mathcal Q_2=O(T^{-4/3}),
    \qquad
    \frac{\mathcal Q_2}{\mathcal Q_1^2}
    =O(T^{-2/3}).
\end{equation}
Thus the probability of observing two particles
is parametrically smaller than in a dilute
Poisson process with the same one-particle
probability. This suppression reflects the
correlations encoded in the confluent reservoir
determinant of Section~\ref{sec:purerareproof}.\\

\noindent Together, the numerical results support the first
two members of the rare-particle hierarchy
\eqref{eq:purerarehierarchy}, including their
universal scaling functions and anisotropy-dependent
amplitudes.
\FloatBarrier

\section{Discussion}
\label{sec:discussion}

We have developed a microscopic approach to the fluctuation statistics of the free expansion edge in the XXZ chain. The construction of extended annihilators and the exact evaluation of their reservoir correlations allowed us to derive the interaction-induced thinning of the Airy point process at partial filling, the rare-particle hierarchy and upper ballistic counting statistics at the pure domain wall, as well as the singular crossover between the free and interacting regimes. Our results open several directions for further investigation.

The first concerns the extension of the microscopic techniques developed here to more general initial conditions. While the presence of a vacuum on one side of the system plays an important role in our construction, it would be particularly interesting to establish whether its underlying algebraic structures persist in the absence of a vacuum. A natural setting in which to investigate this question is the joining of two Bernoulli reservoirs with nonzero particle densities. Such an extension could provide microscopic access to the fluctuation statistics of transport at finite particle density, including the anomalous spin-current fluctuations in the isotropic Heisenberg chain at infinite temperature discussed in the introduction.

A second direction concerns experimental tests of our predictions. Recent advances in quantum simulation have enabled experimental investigations of spin transport and its fluctuations in interacting quantum many-body systems, using ultracold atoms \cite{Jepsen2020,Wei2022,Wienand2024}, trapped ions \cite{Joshi2025} and superconducting quantum processors \cite{Keenan2023,Rosenberg2024,Lee2026}. Particularly relevant to the present work are the experimental realizations of the integrable Trotterized XXZ dynamics \cite{Keenan2023,Rosenberg2024}, with the latter experiment employing a brickwork circuit of tunable two-site gates to measure the full counting statistics of spin transport in a chain of 46 qubits. The predictions tested numerically in Section~\ref{sec:numhalf} are thus directly amenable to investigation on existing quantum hardware. A remarkable feature of the edge fluctuations at partial filling is that their asymptotic statistics change by an order-one amount upon introducing interactions, while remaining insensitive to the strength of the interactions. This pronounced distinction between the free and interacting fluctuation laws, together with the simplicity of the initial-state preparation and the extraction of counting statistics from individual measurements in the computational basis, suggests that the effect should be observable on currently accessible time scales. Tuning the interaction strength would further allow one to probe the singular crossover between the two fluctuation laws.

Finally, an important conceptual question concerns the stability of the derived edge fluctuations upon breaking integrability. Although integrability is central to our microscopic derivation, it is not clear whether it is essential to the emergence of the interacting thinned Airy process. The independence of the limiting statistics from the interaction strength, together with the vanishing particle density at the propagating edge, suggests that the detailed scattering properties of the particles might be irrelevant. It would be particularly interesting to establish whether the interaction-induced thinning of the Airy process persists under generic particle-number-conserving perturbations that break integrability. Such a result would identify a new universality class of dynamical edge fluctuations extending beyond integrable quantum many-body systems.
\paragraph{\textbf{Acknowledgments}}
We thank Amol Aggarwal, Enej Ilievski, Filippo Colomo,  Takato Yoshimura, Tomohiro Sasamoto and Vincent Pasquier for comments on the manuscript.
 We acknowledge support by the European Union’s Horizon Europe research and innovation programme under the Marie Sklodowska-Curie Grant Agreement 101268759 (FAQs). During the preparation of the manuscript, the author used GPT-6.2 Sol, GPT-6 Astra and Claude Opus 5.5 for help with derivations, numerical simulations and literature search. The author has reviewed, validated and critically assessed all AI-assisted outputs and takes full responsibility for the claims in the manuscript.


\appendix
\addtocontents{toc}{\protect\AppendixTOCFormat}

\section{Free fermions for $\Delta=0$}
\label{app:XX}

For $\Delta=0$, the extended annihilators reduce
to the right-oriented Jordan--Wigner fermions
\eqref{eq:JWfreeax},
\begin{equation}
c_x=\sigma_x^-\prod_{y>x}(1-2n_y),
\qquad n_x=c_x^\dagger c_x.
\end{equation}
The parity string extends towards the vacuum
and is well defined on configurations with
finitely many particles to the right of $x$.
The fermionic operators satisfy the canonical
anticommutation relations and map the Hamiltonian
\eqref{eq:H_def2} to the quadratic form
\begin{equation}
H=2\sum_{x\in\mathbb Z}
(c_x^\dagger c_{x+1}+c_{x+1}^\dagger c_x).
\end{equation}
The one-particle dispersion is $\varepsilon(q)=4\cos q$
(the $\Delta=0$ case of \eqref{eq:puremomentum})
and the fermionic annihilators evolve linearly,
\begin{equation}
c_y(t)=\sum_{z\in\mathbb Z}U_{y,z}(t)c_z,
\qquad
U_{y,z}(t)=
\int_{-\pi}^{\pi}\frac{\dd q}{2\pi}
e^{\ii q(y-z)-4\ii t\cos q}
=(-\ii)^{y-z}J_{y-z}(4t),
\label{eq:XXpropagator}
\end{equation}
where $J_m$ denotes the Bessel function of the first kind.
The initial state \eqref{eq:initial} is a fermionic
Gaussian state with the two-point function
\begin{equation}
\langle c_z^\dagger c_y\rangle_\nu
=\nu\delta_{y,z}\mathds{1}_{\{y<0\}}.
\end{equation}
Since the dynamics is quadratic, the time-evolved
state remains Gaussian and is fully characterized by
the correlation matrix
\begin{equation}
\begin{aligned}
\langle c_z^\dagger(t)c_y(t)\rangle_\nu
&=\nu\sum_{j<0}U_{y,j}(t)U_{z,j}(t)^*\\
&=\nu(-\ii)^{y-z}B_t(y,z),
\end{aligned}
\end{equation}
where we introduced the discrete Bessel kernel
\begin{equation}
B_t(y,z)=\sum_{j=1}^\infty
J_{y+j}(4t)J_{z+j}(4t).
\label{eq:XXBesselkernel}
\end{equation}

\paragraph{Counting statistics.}
Using $n_y^2=n_y$, we express the generating function
as a product of local counting operators,
\begin{equation}
\mathcal Z_\nu(\zeta|x,t)
=\left\langle\prod_{y\ge x}
[\mathds{1}+(\zeta-1)n_y(t)]\right\rangle_\nu.
\end{equation}
Expanding the product and applying Wick's theorem
to the resulting density correlations gives
\begin{equation}
\begin{aligned}
\mathcal Z_\nu(\zeta|x,t)
&=\sum_{m=0}^\infty\frac{(\zeta-1)^m}{m!}
\sum_{y_1,\ldots,y_m\ge x}
\det_{i,j}
[\langle c_{y_j}^\dagger(t)c_{y_i}(t)\rangle_\nu]\\
&=\sum_{m=0}^\infty\frac{[\nu(\zeta-1)]^m}{m!}
\sum_{y_1,\ldots,y_m\ge x}
\det_{i,j}[B_t(y_i,y_j)].
\end{aligned}
\end{equation}
Recognizing a Fredholm expansion, we obtain the
exact finite-time counting generating function
\begin{equation}
\mathcal Z_\nu(\zeta|x,t)
=\det[\mathds{1}+\nu(\zeta-1)\mathsf B_{t,x}].
\label{eq:XXcounting}
\end{equation}
Here $\mathsf B_{t,x}$ is the operator on
$\ell^2(\{x,x+1,\ldots\})$ with kernel $B_t(y,z)$.
The dependence on the reservoir filling enters
only through the prefactor $\nu$ of the kernel.

\paragraph{Edge asymptotics.}
We now consider the edge scaling \eqref{eq:edgescaling},
$\ell_t=(2t)^{1/3}$ and
$x_t(s)=\lfloor4t+s\ell_t\rfloor$.
To obtain the asymptotics of the Bessel kernel
\eqref{eq:XXBesselkernel}, we use the contour
representation
\begin{equation}
J_m(4t)=\oint\frac{\dd z}{2\pi\ii z}
z^{-m}e^{2t(z-z^{-1})}.
\end{equation}
For $m=x_t(u)$, the saddle becomes cubic at $z=1$.
Parametrizing its neighborhood by $z=e^{a/\ell_t}$
gives
\begin{equation}
2t(z-z^{-1})-m\log z
=\frac{a^3}{3}-ua+o(1).
\end{equation}
Using the Airy integral \eqref{eq:edgeAirytransform},
we consequently obtain
\begin{equation}
\lim_{t\to\infty}\ell_t J_{x_t(u)}(4t)
=\operatorname{Ai}(u).
\label{eq:XXBessellimit}
\end{equation}
The sum in \eqref{eq:XXBesselkernel}
passes to an integral upon rescaling $j=r\ell_t$,
yielding
\begin{equation}
\begin{aligned}
\lim_{t\to\infty}
\ell_t B_t(x_t(u),x_t(v))
&=\int_0^\infty\dd r\,
\operatorname{Ai}(u+r)\operatorname{Ai}(v+r)\\
&=K_{\rm Ai}(u,v).
\end{aligned}
\label{eq:XXAirylimit}
\end{equation}
Taking the scaling limit of the Fredholm determinant
\eqref{eq:XXcounting}, we finally obtain
\begin{equation}
\lim_{t\to\infty}\mathcal Z_\nu(\zeta|x_t(s),t)
=\det\left[\mathds{1}+\nu(\zeta-1)\mathsf K_{{\rm Ai},s}\right].
\label{eq:XXedgecountlaw}
\end{equation}
Thus, for any filling $0<\nu\leq1$, the edge counting
statistics are those of an Airy point process thinned
with retention probability $\nu$. This is to be contrasted
with the thinning parameter $\nu(1-\nu)$ of the interacting
chain \eqref{eq:edgecountlaw}.

In particular, the distribution of the rightmost
particle is obtained by setting $\zeta=0$,
\begin{equation}
\lim_{t\to\infty}\mathbb P_0(x_t(s),t)
=\det[\mathds{1}-\nu\mathsf K_{{\rm Ai},s}].
\end{equation}
For the pure domain wall, $\nu=1$, this reduces to
the GUE Tracy--Widom distribution, recovering the
free-fermion result of \cite{EislerRacz2013}.
\section{Determinantal resummation of the ordered-position sums}
\label{app:positiondet}

We derive the representation \eqref{eq:posCdouble}
of the counting coefficients $C_{n,m}$ by resumming
the ordered-position sums \eqref{eq:positionsum}.
The calculation relies on the alternating structure
of the reservoir correlation \eqref{eq:W_determinant}
and a Cauchy identity for Bethe wavefunctions.\\

\noindent We abbreviate the exchange factors by
\begin{equation}
D_k(\mathbf z)=\prod_{i<j}f(z_i,z_j),
\qquad
D_k^{\rm sym}(\mathbf z)=\prod_{i\ne j}f(z_i,z_j)
\end{equation}
and denote unnormalized antisymmetrization by
\begin{equation}
\operatorname{Alt}_{\mathbf z}F(\mathbf z)
=\sum_{\sigma\in S_k}\operatorname{sgn}(\sigma)
F(z_{\sigma(1)},\ldots,z_{\sigma(k)}).
\end{equation}
From \eqref{eq:W_determinant}, the product
$D_k(\mathbf w)D_k(\mathbf z)W_k(\mathbf w,\mathbf z)$
is alternating in both sets of spectral parameters.
Since the contour measures and propagation phases
in \eqref{eq:Cnmcontour} are separately symmetric,
only the double antisymmetrization of
\begin{equation}
\frac{\Sigma_{n,m}(0;\mathbf u)}
{D_k(\mathbf w)D_k(\mathbf z)},
\qquad u_i=w_i z_i,
\label{eq:posalternand}
\end{equation}
contributes to the integral. Here we have extracted
the symmetric factor $(\prod_i u_i)^x$ from
$\Sigma_{n,m}(x;\mathbf u)$.

\paragraph{Strictly ordered positions.}
We first consider $n=k$ and $m=0$.
Multiplying the double antisymmetrization of
\eqref{eq:posalternand} by
$D_k^{\rm sym}(\mathbf w)D_k^{\rm sym}(\mathbf z)$
gives
\begin{equation}
\sum_{0\leq x_1<\cdots<x_k}
\Phi_{\mathbf x}(\mathbf w)
\Phi_{\mathbf x}(\mathbf z),
\label{eq:posBethebilinear}
\end{equation}
where
\begin{equation}
\Phi_{\mathbf x}(\mathbf z)
=\operatorname{Alt}_{\mathbf z}
\left[D_k(\mathbf z)\prod_{i=1}^k z_i^{x_i}\right].
\end{equation}
We have reversed the original decreasing list
of positions in both branches, so the two
permutation signs cancel.
The sum \eqref{eq:posBethebilinear} is a Cauchy
identity for Bethe wavefunctions. To relate it to
the corresponding identity for ASEP eigenfunctions
\cite{Petrov2021}, we introduce the parametrization
\begin{equation}
2\Delta=\alpha+\alpha^{-1},
\qquad q_{\rm A}=\alpha^2,
\qquad
F(a)=\frac{1-\alpha a}{1-a/\alpha},
\end{equation}
and set $Z_j=F(1/z_j)$ and $W_i=F(w_i)$.
Writing $\mathcal V_k(\mathbf z)=\prod_{i<j}(z_j-z_i)$,
the right and left ASEP wavefunctions are related
to $\Phi_{\mathbf x}$ by
\begin{equation}
\begin{aligned}
\Psi_{\mathbf x}^{\rm r}(\mathbf Z)
&=\alpha^{k(k-1)/2-|\mathbf x|}
\frac{\Phi_{\mathbf x}(\mathbf z)}
{\mathcal V_k(\mathbf z)},\\
\Psi_{\mathbf x}^{\rm l}(\mathbf W)
&=\alpha^{k(k-1)/2+|\mathbf x|}
\frac{\Phi_{\mathbf x}(\mathbf w)}
{\mathcal V_k(\mathbf w)},
\end{aligned}
\end{equation}
where $|\mathbf x|=\sum_i x_i$. These relations
follow from the transformation of the two-body
scattering factors,
\begin{equation}
\frac{q_{\rm A}F(a)-F(b)}{F(a)-F(b)}
=
\frac{F(1/a)-q_{\rm A}F(1/b)}
{F(1/a)-F(1/b)}
=\frac{\alpha f(a,b)}{b-a}.
\end{equation}
The position-dependent powers of $\alpha$ cancel
in the product of the two wavefunctions.
Substituting this parametrization into the
Cauchy identity of Ref.~\cite{Petrov2021}
(Corollary~7.1), and using
\begin{equation}
\begin{aligned}
Z_j-W_i
&=-\frac{\alpha(\alpha^2-1)d_{\rm in}(w_i,z_j)}
{(\alpha-w_i)(\alpha z_j-1)},\\
Z_j-q_{\rm A}W_i
&=\frac{\alpha^2(\alpha^2-1)p(w_i,z_j)}
{(\alpha-w_i)(\alpha z_j-1)},
\end{aligned}
\end{equation}
we obtain
\begin{equation}
\begin{aligned}
&\sum_{0\leq x_1<\cdots<x_k}
\Phi_{\mathbf x}(\mathbf w)
\Phi_{\mathbf x}(\mathbf z)\\
&\qquad=
\prod_{i,j=1}^k p(w_i,z_j)
\det_{i,j}\left[
\frac{1}{d_{\rm in}(w_i,z_j)p(w_i,z_j)}
\right]
\equiv\mathcal J_{k,0}(\mathbf w,\mathbf z)
\end{aligned}
\label{eq:posJstrict}
\end{equation}
so that
\begin{equation}
\operatorname{Alt}_{\mathbf w}
\operatorname{Alt}_{\mathbf z}
\frac{\Sigma_{k,0}(0;\mathbf u)}
{D_k(\mathbf w)D_k(\mathbf z)}
=
\frac{\mathcal J_{k,0}(\mathbf w,\mathbf z)}
{D_k^{\rm sym}(\mathbf w)D_k^{\rm sym}(\mathbf z)}.
\label{eq:poscauchy}
\end{equation}
The identity holds initially in the domain of
convergence of the position sums and extends
by rational continuation.

\paragraph{Weakly ordered positions.}
The corresponding identity for weakly ordered
positions follows by inversion of the spectral
parameters. Denoting reversal of a list by
$\operatorname{rev}$ and putting $U=\prod_i u_i$,
the geometric position factor \eqref{eq:Sigma} satisfies
\begin{equation}
\Sigma_{k,0}(0;\operatorname{rev}(\mathbf u^{-1}))
=(-1)^k U\,\Sigma_{0,k}(0;\mathbf u),
\end{equation}
while the exchange factors transform as
\begin{equation}
D_k(\operatorname{rev}(\mathbf z^{-1}))
=\frac{D_k(\mathbf z)}{\prod_i z_i^{k-1}}.
\end{equation}
Introducing the dual mixed factor
\begin{equation}
p^\vee(w,z)=wz\,p(w^{-1},z^{-1})=2\Delta-w-z,
\end{equation}
we also have
$d_{\rm in}(w^{-1},z^{-1})
=-d_{\rm in}(w,z)/(wz)$.
Applying these transformations to
\eqref{eq:poscauchy}, both sides acquire the
same factor $(-1)^k U^k$, which cancels.
We thus obtain
\begin{equation}
\operatorname{Alt}_{\mathbf w}
\operatorname{Alt}_{\mathbf z}
\frac{\Sigma_{0,k}(0;\mathbf u)}
{D_k(\mathbf w)D_k(\mathbf z)}
=
\frac{\mathcal J_{0,k}(\mathbf w,\mathbf z)}
{D_k^{\rm sym}(\mathbf w)D_k^{\rm sym}(\mathbf z)},
\label{eq:poscauchyweak}
\end{equation}
where
\begin{equation}
\mathcal J_{0,k}(\mathbf w,\mathbf z)
=\prod_{i,j=1}^k p^\vee(w_i,z_j)
\det_{i,j}\left[
\frac{1}{d_{\rm in}(w_i,z_j)p^\vee(w_i,z_j)}
\right].
\label{eq:posJweak}
\end{equation}
The distinction between strict and weak ordering
is therefore entirely contained in the replacement
$p\mapsto p^\vee$.

\paragraph{Mixed ordering.}
For general $n,m$ with $k=n+m$, the geometric
factor separates into two blocks,
\begin{equation}
\Sigma_{n,m}(0;\mathbf u)
=\Sigma_{n,0}(0;u_1,\ldots,u_n)
\Sigma_{0,m}(0;u_{n+1},\ldots,u_k).
\end{equation}
We decompose each permutation in the double
antisymmetrization into a shuffle of the two blocks
followed by permutations within each block.
Let $I=\{i_1<\cdots<i_n\}$ and
$J=\{j_1<\cdots<j_n\}$ denote the subsets of
bra and ket variables assigned to the strictly
ordered block, and write
$\epsilon(I)=(-1)^{\sum_{a=1}^n(i_a-a)}$,
with an analogous definition for $\epsilon(J)$.
Applying \eqref{eq:poscauchy} and
\eqref{eq:poscauchyweak} within the respective
blocks yields
\begin{equation}
\operatorname{Alt}_{\mathbf w}
\operatorname{Alt}_{\mathbf z}
\frac{\Sigma_{n,m}(0;\mathbf u)}
{D_k(\mathbf w)D_k(\mathbf z)}
=
\frac{\mathcal J_{n,m}(\mathbf w,\mathbf z)}
{D_k^{\rm sym}(\mathbf w)D_k^{\rm sym}(\mathbf z)},
\label{eq:posmixedidentity}
\end{equation}
where
\begin{equation}
\begin{aligned}
\mathcal J_{n,m}(\mathbf w,\mathbf z)
={}&\sum_{\substack{I,J\subseteq\{1,\ldots,k\}\\
|I|=|J|=n}}
\epsilon(I)\epsilon(J)
\prod_{\substack{i\in I\\a\in I^c}}f(w_a,w_i)
\prod_{\substack{j\in J\\b\in J^c}}f(z_b,z_j)
\\
&\times
\mathcal J_{n,0}(\mathbf w_I,\mathbf z_J)
\mathcal J_{0,m}(\mathbf w_{I^c},\mathbf z_{J^c}).
\end{aligned}
\label{eq:posJmixed}
\end{equation}
The products of exchange factors account for
scattering between the two blocks.
Finally, replacing the geometric position factor in
\eqref{eq:Cnmcontour} by its double
antisymmetrization \eqref{eq:posmixedidentity}
introduces a normalization factor $(k!)^{-2}$.
Using
\begin{equation}
\frac{D_k(\mathbf z)}{D_k^{\rm sym}(\mathbf z)}
=\frac{1}{\prod_{i<j}f(z_j,z_i)}
\end{equation}
then gives the determinantal representation
\eqref{eq:posCdouble}.

\section{Commutativity of shifted spatial transfer maps}
\label{app:commuting_spatial_transfer}

We establish the commutativity relation
\eqref{eq:W_commuting} by relating the shifted spatial
transfer maps \eqref{eq:W_shiftedtransfer} to ordinary
six-vertex transfer matrices.

We work in the canonical basis of the auxiliary spins,
in which the analytically continued adjoint of the
folded vertex is represented by transposition.
Representing the linear map $\mathcal T(\upsilon)$ as a
matrix in the paired auxiliary indices of $X$,
Eq.~\eqref{T_def} gives
\begin{equation}
\mathcal T^{\mathsf T}(\upsilon)
=\operatorname{tr}_x\left[
\varrho_\nu
\mathcal U_x^{\mathsf T_x}(\varphi_{-\upsilon}(\mathbf w))
\mathcal U_x(\varphi_\upsilon(\mathbf z))
\right],
\label{eq:app_spatial_partial_transpose}
\end{equation}
where $\mathsf T_x$ denotes transposition on the
physical spin, while $\mathsf T$ on the left-hand
side denotes transposition of the matrix representing
the transfer map. The two products of folded vertices
on the right-hand side act on independent auxiliary
spaces.
The $R$-matrix \eqref{eq:Rmatrix} satisfies the
crossing relation
\begin{equation}
R_{\alpha x}^{\mathsf T_x}(\lambda,\eta)
=-\sigma_\alpha^2
R_{\alpha x}(-\lambda-\eta,\eta)
\sigma_\alpha^2.
\label{eq:R_crossing}
\end{equation}
Applying this relation to the two $R$-matrices
constituting the folded vertex \eqref{eq:V} gives
\begin{equation}
V_{\alpha\beta;x}^{\mathsf T_x}(\lambda)
=
\frac{
\sigma_\alpha^2\sigma_\beta^2
R_{\beta x}(-\lambda-\eta)
R_{\alpha x}(-\lambda-2\eta)
\sigma_\alpha^2\sigma_\beta^2
}{
\sinh\lambda\,\sinh(\lambda+2\eta)
}.
\label{eq:app_spatial_crossing}
\end{equation}
Note that transposition on the physical spin reverses
the order of the two $R$-matrices.
Writing $\lambda_{w_i}=\lambda(w_i)$ and
$\lambda_{z_i}=\lambda(z_i)$, the shifts
$\varphi_{\pm\upsilon}$ correspond to opposite shifts of
the rapidities by $\xi$, with
$\upsilon=\tanh\xi/\sinh\eta$, see
Eq.~\eqref{eq:W_spectralshift}.
Substituting the crossing relation
\eqref{eq:app_spatial_crossing} into
\eqref{eq:app_spatial_partial_transpose} then yields
\begin{equation}
\mathcal T^{\mathsf T}(\upsilon)
=\frac{J\,t_\nu(\xi)\,J}{\mathcal N(\xi)},
\label{eq:app_spatial_standard_transfer}
\end{equation}
where
\begin{equation}
J=\prod_{i=1}^k
\sigma_{\alpha_i^w}^2\sigma_{\beta_i^w}^2
\end{equation}
acts only on the auxiliary spins of the bra vertices,
and $\mathcal N(\xi)$ collects the scalar normalization
factors of the folded vertices,
\begin{equation}
\mathcal N(\xi)=
\prod_{i=1}^k\prod_{a\in\{0,2\}}
\sinh(\lambda_{w_i}-\xi+a\eta)
\sinh(\lambda_{z_i}+\xi+a\eta).
\end{equation}
The operator $t_\nu(\xi)$ is given by
\begin{equation}
t_\nu(\xi)=\operatorname{tr}_x[
\varrho_\nu\mathcal M_x(\xi)],
\label{eq:app_spatial_tnu}
\end{equation}
with the monodromy matrix
\begin{equation}
\begin{aligned}
\mathcal M_x(\xi)
={}&\left[
\prod_{i=1}^{k}
R_{\beta_i^w x}(\xi-\lambda_{w_i}-\eta)
R_{\alpha_i^w x}(\xi-\lambda_{w_i}-2\eta)
\right]\\
&\times\left[
\prod_{i=k}^{1}
R_{\alpha_i^z x}(\xi+\lambda_{z_i}+\eta)
R_{\beta_i^z x}(\xi+\lambda_{z_i})
\right].
\end{aligned}
\end{equation}
Here $(\alpha_i^w,\beta_i^w)$ and
$(\alpha_i^z,\beta_i^z)$ label the doubled auxiliary
spaces of the $i$-th bra and ket vertices, respectively.
Equation~\eqref{eq:app_spatial_tnu} is an inhomogeneous
six-vertex transfer matrix with a diagonal twist
$\varrho_\nu$. The physical spin $x$ now plays the
role of the auxiliary trace space, while the $4k$
spins of the folded vertices constitute its quantum
spaces. Successive applications of the Yang--Baxter
equation \eqref{eq:fundamentalYBforV} give
\begin{equation}
\begin{aligned}
R_{xx'}(\xi-\xi')
\mathcal M_x(\xi)\mathcal M_{x'}(\xi')
={}&
\mathcal M_{x'}(\xi')\mathcal M_x(\xi)
R_{xx'}(\xi-\xi').
\end{aligned}
\label{eq:app_spatial_RTT}
\end{equation}
By the ice rule, the product of the two reservoir
density matrices commutes with the intertwining
$R$-matrix,
\begin{equation}
[R_{xx'}(\xi-\xi'),
(\varrho_\nu)_x(\varrho_\nu)_{x'}]=0.
\end{equation}
Multiplying \eqref{eq:app_spatial_RTT} by the density
matrices, tracing over $x,x'$ and using cyclicity
of the trace therefore gives
\begin{equation}
[t_\nu(\xi),t_\nu(\xi')]=0.
\label{t_commute}
\end{equation}
Since $J^2=\mathds{1}$, $J$ is independent of the shift
and $\mathcal N(\xi)$ is a scalar,
Eq.~\eqref{eq:app_spatial_standard_transfer} implies
\begin{equation}
[\mathcal T(\upsilon),\mathcal T(\upsilon')]=0.
\end{equation}

\section{Asymptotic matching and contour deformation}
\label{app:asymptoticcontrols}

We supplement the asymptotic analysis of
Section~\ref{sec:asymptotics} by establishing the matching
of the different scaling regimes and specifying the
contours used in the saddle-point calculations.
Throughout, the order $k=n+m$ is held fixed.

\paragraph{Matching of the edge laws.}
At $\nu=1$, the crossover kernel
\eqref{eq:crossoverkernel} has weight $e^{-\lambda r}$,
where $\lambda=4\kappa^2$.
Introducing the Gram kernel
\begin{equation}
B_s(r,r')=\int_s^\infty\dd u\,
\operatorname{Ai}(u+r)\operatorname{Ai}(u+r'),
\end{equation}
we use Andr\'eief's identity to express the Fredholm
coefficients as
\begin{equation}
e_k(\mathsf K_{1,\kappa,s})
=\frac{1}{k!}\int_{[0,\infty)^k}
\prod_{i=1}^k e^{-\lambda r_i}\dd r_i\,
\det_{i,j}[B_s(r_i,r_j)].
\label{eq:appcrossovercoefficient}
\end{equation}
For $\lambda\to\infty$, the integral is dominated by
$r_i=O(\lambda^{-1})$. Expanding the Airy functions
about $r_i=0$, the leading nonvanishing term of the
determinant is
\begin{equation}
\det_{i,j}[B_s(r_i,r_j)]
\sim
\frac{\mathcal V_k(\mathbf r)^2}
{\prod_{j=0}^{k-1}(j!)^2}
\det M_k(s),
\end{equation}
where $ M_k(s)$ is defined in
\eqref{eq:pureconfluentconstants}. Using the
Laguerre integral
\begin{equation}
\frac{1}{k!}\int_{[0,\infty)^k}
\prod_{i=1}^k e^{-\lambda r_i}\dd r_i\,
\mathcal V_k(\mathbf r)^2
=\lambda^{-k^2}\prod_{j=0}^{k-1}(j!)^2,
\label{eq:appLaguerre}
\end{equation}
we recover \eqref{eq:crossoverlargekappa}.

To match this result with the fixed-anisotropy
asymptotics, we rescale the arguments of the kernel
$L_\Delta$ entering \eqref{eq:purekerneljetidentity}
as $w=\ii+4\Delta^2 a$ and $z=-\ii+4\Delta^2 b$.
For $\Delta\to0$,
\begin{equation}
8\Delta^3 L_\Delta(w,z)
\longrightarrow \frac{1}{1+\ii a-\ii b}.
\end{equation}
The confluent determinant of the limiting Cauchy
kernel gives
$\kappa_k(\Delta)\sim(4\Delta^2)^{-k^2}$.
Together with $\kappa^2=\ell_t\Delta^2$, this
establishes the matching with
\eqref{eq:purerarehierarchy}.\\

\noindent
Similarly, the ballistic asymptotics can be matched
to the rare-particle hierarchy as $v\uparrow4$.
Writing $a_v=\arccos(v/4)$, the momentum interval
$I_v$ shrinks towards $\pi/2$. Expanding the
momentum determinant \eqref{eq:purediagonalgram}
about this point gives
\begin{equation}
e_k(\mathsf K_{\Delta,v}^{\rm bal})
\sim \kappa_k(\Delta) A_k a_v^{k^2},
\qquad
A_k=\frac{1}{k!(2\pi)^k}
\int_{[-1,1]^k}\dd^k h\,
\mathcal V_k(\mathbf h)^2.
\label{eq:allqBallisticCoefficient}
\end{equation}
On the other hand, the oscillatory asymptotics of
the Airy derivatives give
\begin{equation}
S^{-(j+r+1)/2}[M_k(-S)]_{jr}
\longrightarrow
\frac{\ii^{j-r}}{2\pi}
\int_{-1}^1 h^{j+r}\dd h.
\end{equation}
Taking the determinant and applying Andr\'eief's
identity, we obtain
\begin{equation}
\det M_k(-S)\sim A_k S^{k^2/2},
\qquad S\to\infty.
\label{eq:allqAiryGramAsymptotic}
\end{equation}
Since $a_v\sim\sqrt{S}/\ell_t$ for
$v=4-2S/\ell_t^2$, the ballistic and cubic-edge
asymptotics agree at every fixed order $k$.
Both matching calculations concern successive limits
rather than uniform asymptotic expansions.

\paragraph{Contours for the cubic saddle.}
The contour deformation is performed on the rational
expression \eqref{eq:W_determinant} for the reservoir
correlation. To specify a domain free of interaction
poles, introduce the variable
\begin{equation}
\widetilde z=\frac{z}{1-2\Delta z}.
\end{equation}
The denominators appearing in $W_k$ factorize as
\begin{equation}
\begin{aligned}
d_{\rm out}(w,z)
&=(1-2\Delta w)(1-2\Delta z)
(1-\widetilde w\widetilde z),\\
f(w,z)&=(1-2\Delta w)(1+\widetilde w z).
\end{aligned}
\label{eq:edgepolefactorization}
\end{equation}
For fixed $\Delta>0$, we can therefore deform both
sets of contours in \eqref{eq:Cnmcontour} to the
complete oriented boundary of the domain
\begin{equation}
\begin{aligned}
\Omega_{\ell_t}
&=\left\{z:\ |z|<e^{-a_0/\ell_t},
\quad |\widetilde z|<r_{\rm aux}\right\},\\
&(1+4\Delta^2)^{-1/2}<r_{\rm aux}<1.
\end{aligned}
\label{eq:edgecontourdomain}
\end{equation}
The remaining poles, arising from $d_{\rm in}$
and the geometric position factor $\Sigma_{n,m}$, are
avoided since all spectral variables have modulus
smaller than one.
To see that this deformation isolates the cubic
saddles, write $z=re^{\ii\theta}$. The real part of
either propagation exponent at the fastest ray,
divided by $t$, is bounded by
\begin{equation}
\Phi_4(z)=4\log r+
2(r^{-1}-r)|\sin\theta|.
\end{equation}
On the boundary $|\widetilde z|=1$, one has
$|\sin\theta|\leq r$, and consequently
\begin{equation}
\Phi_4(z)\leq 4\log r+2(1-r^2)<0,
\qquad r<1.
\end{equation}
Choosing $r_{\rm aux}$ sufficiently close to one
thus ensures exponential damping on the inward
part of the contour. The outer circle is dominated
by the cubic saddles $w=\ii$ and $z=-\ii$, where
the rescaled phase \eqref{eq:edgephase} decays
as a Gaussian along the angular direction.

In the weak-interaction scaling
$\Delta_t=\kappa\ell_t^{-1/2}$, we use the moving
domain
\begin{equation}
\Omega_{\ell_t}^{\rm cross}
=\left\{z:\ |z|<e^{-a_0/\ell_t},
\quad
\left|\frac{z}{1-2\Delta_t z}\right|
<e^{-A/\ell_t}\right\},
\qquad 0<A<a_0.
\label{eq:crossovercontour}
\end{equation}
This choice avoids both mixed poles while retaining
the Airy neighborhoods of the cubic saddles.
On the additional boundary, parametrized by
$z=e^{-h+\ii\theta}$, the contour condition implies
\begin{equation}
\cos\theta
=\Delta_t e^{-h}
+\frac{e^h-e^{-h+2A/\ell_t}}{4\Delta_t}
\gtrsim \frac{h}{\Delta_t},
\end{equation}
where $h\geq a_0/\ell_t$. Consequently,
\begin{equation}
\Phi_4(z)=4(\sinh h\,|\sin\theta|-h)
\leq -c\frac{h^3}{\Delta_t^2}
\end{equation}
for sufficiently large $\ell_t$ and some $c>0$.
Since $t=\ell_t^3/2$, the inward contour is
exponentially damped in $\ell_t$, uniformly for
$\kappa$ in compact subsets of $(0,\infty)$.
The local Airy contours again have Gaussian decay.
At fixed order $k$, the rational reservoir factors
and the geometric denominators contribute at most
polynomial factors, with the Vandermonde zeros
retained in the pure-domain-wall scaling.
This justifies the saddle limits used in
Section~\ref{sec:asymptotics}.

\paragraph{Contours for ballistic rays.}
At $\nu=1$ the inner poles are absent, allowing us
to deform the contours to the complete boundary of
\begin{equation}
\Omega=\{z:\ |z|<1,\ |\widetilde z|<r_{\rm aux}\},
\end{equation}
with $r_{\rm aux}<1$ sufficiently close to unity.
Writing $z=e^{-h-\ii q}$, the real ray exponent
on the inward boundary is bounded by
\begin{equation}
\Phi_v\leq-vh+4\sinh h\,|\sin q|.
\end{equation}
On the limiting boundary $|\widetilde z|=1$,
we have $|e^{h+\ii q}-2\Delta|=1$, implying
\begin{equation}
|\sin q|\leq\min\{e^{-h},(2\Delta)^{-1}\}.
\end{equation}
For $\Delta>1/\sqrt{2}$, using the monotonicity
of $\sinh h/h$ and $(1-e^{-2h})/h$, we obtain
\begin{equation}
4\frac{\sinh h}{h}|\sin q|
\leq\frac{2(1-1/(4\Delta^2))}{\log(2\Delta)},
\end{equation}
where the upper bound follows by equating the
two bounds at $h=\log(2\Delta)$.

For $0<\Delta\leq1/\sqrt{2}$, the boundary condition
instead gives
\begin{equation}
\cos q=\Delta\cosh h+B_\Delta\sinh h,
\qquad B_\Delta=\frac1{2\Delta}-\Delta\geq0.
\end{equation}
Using $\Delta^2+B_\Delta^2>1/3$ and
$1-(h/\sinh h)^2\leq\sinh^2h/3$, we obtain
\begin{equation}
\sin^2q\leq(1-\Delta^2)\frac{h^2}{\sinh^2h},
\end{equation}
and hence $4(\sinh h/h)|\sin q|
\leq4\sqrt{1-\Delta^2}$.

For velocities strictly above the respective bounds,
the estimate $\Phi_v\leq-\epsilon h$, with
$\epsilon>0$, persists for $r_{\rm aux}$
sufficiently close to unity. The inward contour
contributions vanish also in the projected norm
\eqref{eq:ballisticprojectednorm}: summing over
$p\geq\lfloor vt\rfloor$ introduces a factor
$O(h^{-1/2})$ in the amplitude norm, which is
integrable against the damping $e^{-\epsilon th}$.
Using Plancherel's identity in the remaining
coordinates, only the physical momentum
contribution survives at each fixed order $k$.
This establishes \eqref{eq:pureballisticthreshold}.

\section{Comparison with Saenz--Tracy--Widom}
\label{app:comparison-stw}

Saenz, Tracy and Widom (STW) \cite{STW2022}
studied the distribution of the leftmost particle
in the XXZ chain using the coordinate Bethe ansatz.
Their initial state of $N$ particles occupying
$y_j=j$, $1\leq j\leq N$, corresponds upon
reflection to a finite truncation of the pure
domain wall considered here. Accounting for the
different normalization of the Hamiltonian, their
time variable $T$ and leftmost particle position
$X_1^{\rm STW}(T)$ correspond to $T=2t$ and
$-X_1(t)$, respectively.

\paragraph{Relation between the exact representations.}
Introducing the determinant expression
\begin{equation}
    \mathcal D_k[d](\mathbf w,\mathbf z)
    =
    \frac{
        \displaystyle\prod_{i,j=1}^k p(w_i,z_j)
    }{
        \displaystyle\prod_{i<j}
        f(w_i,w_j)f(z_i,z_j)
    }
    \det_{1\leq i,j\leq k}
    \left[
        \frac{1}{p(w_i,z_j)d(w_i,z_j)}
    \right],
\end{equation}
the rational factor of the integrand in
Eq.~(28) of \cite{STW2022} is precisely
$\mathcal D_N[\din]$, whereas our pure-domain-wall
reservoir correlation \eqref{eq:W_determinant}
is given by
\begin{equation}
    W_k(\mathbf w,\mathbf z)
    =
    \mathcal D_k[\dout](\mathbf w,\mathbf z),
    \qquad \nu=1.
\end{equation}
The two approaches thus involve closely related
Gaudin--Izergin--Korepin-type determinants. However,
the determinant of STW originates from summing
over the final particle positions and has
dimension $N$, whereas ours originates from
the contraction of the initial reservoir
and has dimension $k=n+m$, the order of the
counting expansion. This allows us to perform
the asymptotic analysis directly in the
thermodynamic limit at fixed order $k$.
The relation between the rational factors
does not imply an equivalence of the
corresponding contour integrals.

\paragraph{The cubic edge.}
The saddle-point analysis of Section~8 of
\cite{STW2022} identifies the cubic scaling
window $-2T-sT^{1/3}$, corresponding to
\eqref{eq:edgescaling} in our conventions.
The existence of a cubic saddle, however,
does not by itself determine the scale of
the fluctuations of the extreme particle.
In our representation this distinction
originates from the regularity of the
pure-domain-wall reservoir correlation at the
cubic saddle: the singular inner channel
of \eqref{eq:W_onepair} vanishes at $\nu=1$.
The rare-particle law \eqref{eq:purerightmosttail}
gives, in the conventions of STW,
\begin{equation}
    \mathbb P_{\rm DW}\left(
        \frac{X_1^{\rm STW}(T)+2T}{T^{1/3}}
        \geq-s
    \right)
    =
    1-\frac{K_{\rm Ai}(s,s)}{4\Delta^2T^{1/3}}
    +o(T^{-1/3}),
    \label{eq:stw-cubic-law}
\end{equation}
for fixed $\Delta\ne0$.
The same asymptotics hold for the finite
occupied interval in the joint limit
$1\ll T\ll N$: by locality, the influence
of the second interface on the empty-tail
probability is exponentially small in its
distance from the relevant spacetime region.

Equation~\eqref{eq:stw-cubic-law} contradicts
the expectation of fluctuations of order
$T^{1/3}$ about $-2T$ expressed in
Section~1.2 of \cite{STW2022}.
The Airy structure identified by STW
nevertheless survives, but describes rare
particles rather than a nontrivial limiting
distribution of the extreme particle.

\paragraph{The conjectural asymptotic series.}
The preceding result should be distinguished
from Conjecture~8.1 of \cite{STW2022}, which
identifies the limiting distribution with
the limit of the permutation and subset
sum in their Eq.~(100).
The conjecture leaves this sum unevaluated
at nonzero anisotropy.
According to \eqref{eq:stw-cubic-law},
its limit must equal unity if the conjecture
is valid for the pure domain wall.
Since the empty-subset contribution is
already unity, as established in Eq.~(107)
of \cite{STW2022}, the aggregate contribution
of all nonempty subsets must then vanish.
Our result does not directly evaluate this
series or establish the uniformity of the
saddle-point approximation underlying it.
The supplementary factorization assumption
in Eq.~(101) of \cite{STW2022},
\begin{equation}
    F(\sigma,S)
    =
    \prod_{j\in S^c}Q(\sigma(j),j),
    \label{eq:stw-factorization}
\end{equation}
does not, however, hold in general for
$\Delta\ne0$.
A counterexample is provided by $N=2$,
$y_j=j$ and $\sigma=(2,1)$.
Introducing
\[
    r(\xi)
    =
    \frac{\xi-(2\Delta+\ii)}
    {(1+2\ii\Delta)\xi-\ii},
\]
the singleton contributions in Eq.~(98)
of \cite{STW2022} are
\begin{align}
    F(\sigma,\{1\})
    &=
    \ii\oint_{\widehat\Gamma}
    \frac{\dd\xi}{2\pi\ii}\,r(\xi)
    =
    \frac{4\Delta^2}{(1+2\ii\Delta)^2},
    \\
    F(\sigma,\{2\})
    &=
    -\ii\oint_{\widehat\Gamma}
    \frac{\dd\xi}{2\pi\ii}\,
    \frac{r(\xi)^{-1}}{\xi^2}
    =
    \frac{4\Delta^2}{(1-2\ii\Delta)^2}.
\end{align}
Here the contour $\widehat\Gamma$ of STW
encloses the origin and the pole of $r$,
but excludes the pole of $r^{-1}$.
On the other hand, their Eq.~(106) gives
\begin{equation}
    F(\sigma,\varnothing)
    =
    \oint\frac{\dd a}{2\pi\ii}
    \oint\frac{\dd b}{2\pi\ii}\,
    \frac{1+ab-2\Delta a}{1+ab-2\Delta b}
    \frac{1}{a^2}
    =
    0,
\end{equation}
since the contours can be expanded to large
circles and the integrand decays as $a^{-2}$
at infinity. Consequently,
\begin{equation}
    F(\sigma,\{1\})F(\sigma,\{2\})
    =
    \frac{16\Delta^4}{(1+4\Delta^2)^2}
    \ne F(\sigma,\varnothing),
    \qquad \Delta>0,
\end{equation}
ruling out \eqref{eq:stw-factorization}.
This does not exclude other determinantal
reorganizations of the asymptotic series.

\paragraph{Ballistic fluctuations and the free-fermion limit.}
The ballistic counting law of
Section~\ref{sec:pureballistic} gives a
nontrivial limiting distribution on an
outer interval of velocities,
\begin{equation}
    \lim_{T\to\infty}
    \mathbb P_{\rm DW}\left(
        -\frac{X_1^{\rm STW}(T)}{T}<u
    \right)
    =
    F_\Delta^{\rm bal}(2u),
    \qquad
    \frac{v_*(\Delta)}{2}<u<2,
    \label{eq:stw-ballistic-law}
\end{equation}
where $F_\Delta^{\rm bal}$ is the Fredholm
determinant \eqref{eq:pureballisticCDF}.
Thus the extreme particle exhibits ballistic
fluctuations rather than concentration about
a single ballistic ray.

At $\Delta=0$, our results agree with STW:
the cubic-scale distribution is the GUE
Tracy--Widom distribution.
Writing $\mathcal P_\Delta(s,T)$ for the
probability in \eqref{eq:stw-cubic-law},
the two limits do not commute,
\begin{equation}
    \begin{aligned}
        \lim_{\Delta\to0}\lim_{T\to\infty}
        \mathcal P_\Delta(s,T)&=1,\\
        \lim_{T\to\infty}\lim_{\Delta\to0}
        \mathcal P_\Delta(s,T)&=F_1(s).
    \end{aligned}
\end{equation}
Here $F_1$ denotes the unthinned Airy distribution in
our notation \eqref{eq:numthinnedcdf} (conventionally $F_2$
in the Tracy--Widom symmetry-class notation).
Their noncommutativity is resolved by the
weak-interaction crossover of
Section~\ref{sec:weakcrossover}, according
to which
\begin{equation}
    \lim_{T\to\infty}
    \mathcal P_{\kappa T^{-1/6}}(s,T)
    =
    \det[\id-\mathsf K_{1,\kappa,s}].
\end{equation}
The weighted Airy kernel
\eqref{eq:crossoverkernel} interpolates
between the Tracy--Widom distribution and
the empty cubic edge, reflecting the
coalescence of the two reservoir poles
as the interactions are switched off.

\end{document}